\documentclass[a4paper,twoside,openany,12pt,english]{mythesis}
\usepackage[T1]{fontenc}
\usepackage{lmodern}
\usepackage{accsupp}
\usepackage[english]{babel}
\usepackage{graphicx,epsfig,amsmath,amssymb,color,subfig,microtype}
\usepackage[hidelinks,hypertexnames=false,bookmarksnumbered,
 pdftitle={Investigation of Electrical Breakdown in Plasma Focus Devices},
 pdfauthor={Vasil Georgiev Yordanov},
 pdfsubject={English translation of the original Bulgarian doctoral thesis, Sofia University, 2009}]{hyperref}

\usepackage{pict2e}
\newcommand{\FigureText}[7]{%
  \put(#1,-#2){\makebox(0,0){\colorbox{white}{\makebox(#3,#4){%
  \rotatebox[origin=c]{#6}{\sffamily\fontsize{#5}{#5}\selectfont
  \shortstack[c]{#7}}}}}}}
\newcommand{\EnglishFigure}[3]{%
  \begingroup\setlength{\fboxsep}{0pt}\setlength{\unitlength}{1pt}%
  \resizebox{#1}{!}{\csname figtext-#3\endcsname{#2}}%
  \endgroup}
\expandafter\def\csname figtext-pf_model_device\endcsname#1{%
  \begin{picture}(500,242)(0,-242)%
  \put(0,0){\makebox(0,0)[lt]{\BeginAccSupp{ActualText={}}#1\EndAccSupp{}}}%
  \FigureText{279.0}{12.0}{68}{24}{18}{0}{Cathode}%
  \FigureText{276.0}{65.0}{96}{26}{18}{0}{Insulator}%
  \FigureText{278.5}{130.5}{59}{25}{18}{0}{Anode}%
  \FigureText{285.0}{189.5}{90}{23}{18}{0}{Insulator}%
  \FigureText{118.0}{217.0}{136}{46}{19}{0}{Side view}%
  \FigureText{407.0}{220.5}{134}{41}{19}{0}{Front view}%
  \end{picture}}

\expandafter\def\csname figtext-experiment-pf-like-device-el_circuit\endcsname#1{%
  \begin{picture}(550,326)(0,-326)%
  \put(0,0){\makebox(0,0)[lt]{\BeginAccSupp{ActualText={}}#1\EndAccSupp{}}}%
  \FigureText{47.5}{53.5}{95}{39}{16}{0}{Trigger\\pulse}%
  \FigureText{508.5}{37.5}{83}{45}{17}{0}{Current\\probe}%
  \FigureText{58.0}{213.0}{116}{68}{16}{0}{High voltage\\$-10$ to $-20$ kV}%
  \FigureText{378.0}{305.0}{146}{40}{17}{0}{High-voltage\\probe}%
  \end{picture}}

\expandafter\def\csname figtext-synchronization\endcsname#1{%
  \begin{picture}(500,195)(0,-195)%
  \put(0,0){\makebox(0,0)[lt]{\BeginAccSupp{ActualText={}}#1\EndAccSupp{}}}%
  \FigureText{58.0}{26.5}{112}{49}{18}{0}{High-voltage\\probe}%
  \FigureText{203.0}{30.0}{150}{42}{20}{0}{Current probe}%
  \FigureText{405.5}{30.0}{181}{40}{20}{0}{Optical camera}%
  \FigureText{122.0}{170.5}{152}{43}{19}{0}{Oscilloscope}%
  \FigureText{383.5}{170.0}{205}{42}{20}{0}{Pulse generator}%
  \end{picture}}

\expandafter\def\csname figtext-voltage_current\endcsname#1{%
  \begin{picture}(500,341)(0,-341)%
  \put(0,0){\makebox(0,0)[lt]{\BeginAccSupp{ActualText={}}#1\EndAccSupp{}}}%
  \FigureText{21.0}{151.0}{42}{160}{15}{90}{Current (A)\\Voltage (kV)}%
  \FigureText{325.0}{12.0}{248}{24}{15}{0}{Optical measurement}%
  \FigureText{453.5}{42.5}{89}{17}{15}{0}{Current}%
  \FigureText{453.5}{59.0}{89}{16}{15}{0}{Voltage}%
  \FigureText{267.5}{331.5}{125}{19}{15}{0}{Time (ns)}%
  \end{picture}}

\expandafter\def\csname figtext-breakdown_time\endcsname#1{%
  \begin{picture}(500,392)(0,-392)%
  \put(0,0){\makebox(0,0)[lt]{\BeginAccSupp{ActualText={}}#1\EndAccSupp{}}}%
  \FigureText{13.0}{185.0}{26}{202}{18}{90}{Breakdown time (ns)}%
  \FigureText{275.5}{379.5}{263}{25}{18}{0}{Repetition period (s)}%
  \end{picture}}

\expandafter\def\csname figtext-capacitance\endcsname#1{%
  \begin{picture}(500,360)(0,-360)%
  \put(0,0){\makebox(0,0)[lt]{\BeginAccSupp{ActualText={}}#1\EndAccSupp{}}}%
  \FigureText{20.0}{160.0}{40}{140}{16}{90}{Current (A)\\Voltage (kV)}%
  \FigureText{324.0}{11.0}{250}{22}{15}{0}{Optical measurement}%
  \FigureText{489.0}{163.0}{22}{140}{16}{90}{Capacitance (pF)}%
  \FigureText{118.5}{70.0}{109}{24}{16}{0}{Voltage}%
  \FigureText{357.5}{165.0}{93}{26}{16}{0}{Capacitance}%
  \FigureText{117.5}{260.5}{69}{23}{16}{0}{Current}%
  \FigureText{259.5}{348.5}{133}{23}{16}{0}{Time (ns)}%
  \end{picture}}

\expandafter\def\csname figtext-pf_device_operation\endcsname#1{%
  \begin{picture}(550,251)(0,-251)%
  \put(0,0){\makebox(0,0)[lt]{\BeginAccSupp{ActualText={}}#1\EndAccSupp{}}}%
  \FigureText{177.0}{24.0}{112}{48}{13}{0}{Breakdown and\\current sheath\\formation}%
  \FigureText{300.5}{24.0}{119}{48}{13}{0}{Current sheath\\acceleration}%
  \FigureText{421.0}{24.0}{110}{48}{13}{0}{Radial\\compression}%
  \FigureText{78.0}{77.5}{50}{19}{12}{0}{Cathode}%
  \FigureText{75.5}{101.0}{67}{18}{12}{0}{Insulator}%
  \FigureText{55.0}{126.0}{110}{30}{12}{0}{Inner electrode\\(usually anode)}%
  \FigureText{77.5}{149.5}{69}{15}{12}{0}{Spark gap}%
  \FigureText{15.5}{165.5}{31}{15}{12}{0}{HV}%
  \FigureText{301.0}{146.0}{72}{24}{11}{0}{Electron\\beam}%
  \FigureText{500.5}{106.5}{99}{31}{12}{0}{Electromagnetic\\radiation}%
  \FigureText{524.0}{147.5}{52}{31}{12}{0}{Ion beam}%
  \FigureText{500.0}{194.0}{100}{20}{12}{0}{D--D neutrons}%
  \end{picture}}

\expandafter\def\csname figtext-mc-algorithm\endcsname#1{%
  \begin{picture}(550,548)(0,-548)%
  \put(0,0){\makebox(0,0)[lt]{\BeginAccSupp{ActualText={}}#1\EndAccSupp{}}}%
  \FigureText{223.5}{28.0}{63}{20}{16}{0}{Start}%
  \FigureText{433.5}{55.0}{167}{106}{16}{0}{Sample free path\\$\lambda$ and initialize\\distance traveled\\to $s=0$}%
  \FigureText{439.0}{175.0}{170}{58}{16}{0}{Advance by $\Delta t$ and\\update distance $s$}%
  \FigureText{445.5}{277.5}{80}{54}{12}{0}{In vessel?}%
  \FigureText{375.5}{266.5}{23}{17}{14}{0}{No}%
  \FigureText{466.0}{321.0}{26}{20}{14}{0}{Yes}%
  \FigureText{511.0}{358.5}{24}{19}{14}{0}{No}%
  \FigureText{464.5}{443.5}{27}{21}{14}{0}{Yes}%
  \FigureText{262.5}{284.0}{153}{62}{15}{0}{Calculate the wall\\interaction}%
  \FigureText{447.0}{504.0}{176}{38}{15}{0}{Sample interaction\\type $\zeta$}%
  \FigureText{259.5}{501.0}{106}{82}{13}{0}{Particle\\lost?}%
  \FigureText{182.5}{486.5}{39}{21}{14}{0}{No}%
  \FigureText{279.5}{438.5}{29}{19}{14}{0}{Yes}%
  \FigureText{261.0}{382.0}{62}{24}{16}{0}{End}%
  \FigureText{100.0}{505.0}{111}{85}{13}{0}{New\\particles?}%
  \FigureText{130.0}{440.0}{28}{20}{14}{0}{Yes}%
  \FigureText{22.0}{485.5}{30}{23}{14}{0}{No}%
  \FigureText{93.0}{388.0}{122}{40}{15}{0}{Create new\\particles}%
  \FigureText{110.0}{104.5}{172}{77}{15}{0}{Compute scattering\\angles $(\theta,\psi)$ and\\particle speeds}%
\linethickness{0.95pt}\Line(228,-371)(294,-371)%
  \polygon(404,-277)(446,-247)(488,-277)(446,-307)%
  \polygon(206,-502)(260,-460)(315,-502)(260,-546)%
  \polygon(43,-504)(100,-461)(158,-504)(100,-547)%
  
  \end{picture}}

\expandafter\def\csname figtext-mc-pic\endcsname#1{%
  \begin{picture}(550,212)(0,-212)%
  \put(0,0){\makebox(0,0)[lt]{\BeginAccSupp{ActualText={}}#1\EndAccSupp{}}}%
  \FigureText{164.0}{22.0}{176}{40}{13}{0}{Integrate motion and\\advance particles}%
  \FigureText{361.5}{29.5}{169}{45}{13}{0}{Wall interactions\\(emission, absorption,\\etc.)}%
  \FigureText{474.0}{108.0}{148}{42}{12}{0}{Monte Carlo collisions\\with buffer gas\\particles}%
  \FigureText{355.5}{173.5}{105}{15}{12}{0}{Interpolate}%
  \FigureText{156.0}{176.5}{156}{31}{13}{0}{Solve field equations\\on the mesh}%
  \FigureText{51.0}{98.5}{98}{13}{12}{0}{Interpolate}%
  \end{picture}}

\expandafter\def\csname figtext-pic\endcsname#1{%
  \begin{picture}(500,295)(0,-295)%
  \put(0,0){\makebox(0,0)[lt]{\BeginAccSupp{ActualText={}}#1\EndAccSupp{}}}%
  \FigureText{247.0}{37.0}{276}{70}{21}{0}{Integrate equations of\\motion and advance particles}%
  \FigureText{83.0}{146.0}{158}{22}{20}{0}{Interpolate}%
  \FigureText{418.0}{146.0}{158}{22}{20}{0}{Interpolate}%
  \FigureText{247.0}{241.5}{274}{45}{20}{0}{Solve the field equations\\on the mesh}%
  \end{picture}}

\expandafter\def\csname figtext-node_search\endcsname#1{%
  \begin{picture}(385,551)(0,-551)%
  \put(0,0){\makebox(0,0)[lt]{\BeginAccSupp{ActualText={}}#1\EndAccSupp{}}}%
  \FigureText{68.0}{17.0}{132}{34}{10}{0}{Start at the first vertex\\of the initial triangle}%
  \FigureText{164.0}{12.5}{58}{25}{10}{0}{Initial\\triangle}%
  \FigureText{259.0}{24.0}{80}{18}{10}{0}{Current node}%
  \FigureText{131.0}{208.0}{102}{34}{10}{0}{Neighbor closest\\to the particle}%
  \FigureText{206.0}{193.0}{44}{14}{10}{0}{Particle}%
  \FigureText{313.5}{209.0}{105}{34}{10}{0}{Neighbor closest\\to the particle}%
  \FigureText{43.5}{214.0}{73}{16}{10}{0}{Current node}%
  \FigureText{231.5}{216.0}{61}{18}{10}{0}{Current node}%
  \FigureText{157.0}{391.5}{96}{39}{10}{0}{Neighbor closest\\to the particle}%
  \FigureText{332.0}{391.0}{100}{38}{10}{0}{The current node\\is the closest}%
  \FigureText{75.5}{401.5}{69}{15}{10}{0}{Current node}%
  \FigureText{250.0}{401.5}{64}{17}{10}{0}{Current node}%
  \end{picture}}

\expandafter\def\csname figtext-side_search\endcsname#1{%
  \begin{picture}(407,611)(0,-611)%
  \put(0,0){\makebox(0,0)[lt]{\BeginAccSupp{ActualText={}}#1\EndAccSupp{}}}%
  \FigureText{83.5}{18.0}{155}{36}{11}{0}{Start at the node\\nearest the particle}%
  \FigureText{162.5}{40.5}{59}{13}{11}{0}{Particle}%
  \FigureText{235.5}{30.5}{65}{21}{10}{0}{Current node}%
  \FigureText{338.0}{23.0}{136}{46}{11}{0}{Choose the nearest\\incident edge}%
  \FigureText{44.0}{231.5}{80}{39}{10}{0}{Current node\\and edge}%
  \FigureText{146.0}{225.0}{120}{48}{11}{0}{Move to the other\\end of the edge}%
  \FigureText{266.0}{226.0}{118}{48}{11}{0}{Choose the nearest\\incident edge}%
  \FigureText{365.5}{225.5}{81}{39}{10}{0}{Current edge\\and node}%
  \FigureText{60.0}{431.5}{120}{49}{11}{0}{Move to the other\\end of the edge}%
  \FigureText{158.5}{431.0}{75}{20}{10}{0}{Current edge}%
  \FigureText{164.5}{454.5}{63}{19}{10}{0}{Current node}%
  \FigureText{243.0}{452.5}{64}{17}{10}{0}{Current node}%
  \FigureText{336.0}{431.0}{142}{60}{11}{0}{The edge is unchanged.\\It is the nearest edge\\to the particle.}%
  \end{picture}}

\expandafter\def\csname figtext-tsrch_profile_tn1\endcsname#1{%
  \begin{picture}(500,396)(0,-396)%
  \put(0,0){\makebox(0,0)[lt]{\BeginAccSupp{ActualText={}}#1\EndAccSupp{}}}%
  \FigureText{15.0}{192.0}{30}{384}{20}{90}{Time for $10^6$ particles (s)}%
  \FigureText{278.5}{382.0}{227}{28}{20}{0}{Displacement (cm)}%
  \FigureText{236.5}{35.0}{163}{18}{17}{0}{1366 triangles}%
  \FigureText{236.5}{56.0}{163}{18}{17}{0}{8500 triangles}%
  \FigureText{236.5}{76.0}{163}{18}{17}{0}{34006 triangles}%
  \FigureText{236.5}{96.0}{163}{18}{17}{0}{61552 triangles}%
  \FigureText{236.5}{117.0}{163}{18}{17}{0}{137352 triangles}%
  \end{picture}}

\expandafter\def\csname figtext-tsrch_profile_low_tn1\endcsname#1{%
  \begin{picture}(500,396)(0,-396)%
  \put(0,0){\makebox(0,0)[lt]{\BeginAccSupp{ActualText={}}#1\EndAccSupp{}}}%
  \FigureText{15.0}{192.0}{30}{384}{20}{90}{Time for $10^6$ particles (s)}%
  \FigureText{278.5}{382.0}{227}{28}{20}{0}{Displacement (cm)}%
  \FigureText{219.5}{21.0}{163}{18}{17}{0}{1366 triangles}%
  \FigureText{219.5}{41.0}{163}{18}{17}{0}{8500 triangles}%
  \FigureText{219.5}{62.0}{163}{18}{17}{0}{34006 triangles}%
  \FigureText{219.5}{82.0}{163}{18}{17}{0}{61552 triangles}%
  \FigureText{219.5}{103.0}{163}{18}{17}{0}{137352 triangles}%
  \end{picture}}

\expandafter\def\csname figtext-tsrch_profile_nnt\endcsname#1{%
  \begin{picture}(500,395)(0,-395)%
  \put(0,0){\makebox(0,0)[lt]{\BeginAccSupp{ActualText={}}#1\EndAccSupp{}}}%
  \FigureText{15.0}{191.5}{30}{383}{20}{90}{Time for $10^6$ particles (s)}%
  \FigureText{278.5}{381.0}{227}{28}{20}{0}{Displacement (cm)}%
  \FigureText{232.5}{21.0}{163}{18}{17}{0}{1366 triangles}%
  \FigureText{232.5}{42.0}{163}{18}{17}{0}{8500 triangles}%
  \FigureText{232.5}{64.0}{163}{18}{17}{0}{34006 triangles}%
  \FigureText{232.5}{85.0}{163}{18}{17}{0}{61552 triangles}%
  \FigureText{232.5}{106.0}{163}{18}{17}{0}{137352 triangles}%
  \end{picture}}

\expandafter\def\csname figtext-tsrch_profile_nnt_low\endcsname#1{%
  \begin{picture}(500,385)(0,-385)%
  \put(0,0){\makebox(0,0)[lt]{\BeginAccSupp{ActualText={}}#1\EndAccSupp{}}}%
  \FigureText{15.0}{186.5}{30}{373}{20}{90}{Time for $10^6$ particles (s)}%
  \FigureText{278.5}{371.0}{227}{28}{20}{0}{Displacement (cm)}%
  \FigureText{230.5}{21.0}{163}{18}{17}{0}{1366 triangles}%
  \FigureText{230.5}{42.0}{163}{18}{17}{0}{8500 triangles}%
  \FigureText{230.5}{62.0}{163}{18}{17}{0}{34006 triangles}%
  \FigureText{230.5}{83.0}{163}{18}{17}{0}{61552 triangles}%
  \FigureText{230.5}{103.0}{163}{18}{17}{0}{137352 triangles}%
  \end{picture}}

\expandafter\def\csname figtext-typical_displacement\endcsname#1{%
  \begin{picture}(500,343)(0,-343)%
  \put(0,0){\makebox(0,0)[lt]{\BeginAccSupp{ActualText={}}#1\EndAccSupp{}}}%
  \FigureText{23.0}{156.0}{46}{260}{18}{90}{Characteristic length (cm)}%
  \FigureText{289.5}{332.0}{209}{22}{18}{0}{Number of triangles}%
  \FigureText{350.5}{39.5}{239}{17}{15}{0}{Characteristic displacement}%
  \FigureText{350.5}{57.5}{239}{15}{15}{0}{Characteristic triangle length}%
  \end{picture}}

\expandafter\def\csname figtext-srch_struct_profile\endcsname#1{%
  \begin{picture}(500,352)(0,-352)%
  \put(0,0){\makebox(0,0)[lt]{\BeginAccSupp{ActualText={}}#1\EndAccSupp{}}}%
  \FigureText{12.5}{159.0}{25}{242}{18}{90}{Computing time (ms)}%
  \FigureText{278.0}{338.0}{236}{28}{19}{0}{Number of triangles}%
  \FigureText{234.0}{41.0}{124}{36}{16}{0}{TN1 algorithm\\NNT algorithm}%
  \end{picture}}

\expandafter\def\csname figtext-mesh_refinement\endcsname#1{%
  \begin{picture}(500,197)(0,-197)%
  \put(0,0){\makebox(0,0)[lt]{\BeginAccSupp{ActualText={}}#1\EndAccSupp{}}}%
  \FigureText{164.0}{23.0}{186}{44}{14}{0}{Integrate motion and\\advance particles}%
  \FigureText{55.5}{96.5}{107}{15}{13}{0}{Interpolate}%
  \FigureText{282.0}{97.5}{106}{15}{13}{0}{Interpolate}%
  \FigureText{165.0}{162.0}{184}{32}{14}{0}{Solve field equations\\on the mesh}%
  \FigureText{442.5}{97.0}{109}{30}{14}{0}{Adapt the\\mesh}%
  \end{picture}}

\expandafter\def\csname figtext-pf-coaxial-electrodes\endcsname#1{%
  \begin{picture}(500,182)(0,-182)%
  \put(0,0){\makebox(0,0)[lt]{\BeginAccSupp{ActualText={}}#1\EndAccSupp{}}}%
  \FigureText{157.5}{22.5}{53}{21}{14}{0}{Cathode}%
  \FigureText{150.0}{136.0}{72}{20}{14}{0}{Dielectric}%
  \FigureText{302.0}{139.5}{40}{19}{14}{0}{Anode}%
  \end{picture}}

\expandafter\def\csname figtext-h2_cross_section\endcsname#1{%
  \begin{picture}(500,283)(0,-283)%
  \put(0,0){\makebox(0,0)[lt]{\BeginAccSupp{ActualText={}}#1\EndAccSupp{}}}%
  \FigureText{9.0}{132.5}{18}{187}{11}{90}{Integral cross section ($10^{-20}$ m$^2$)}%
  \FigureText{201.5}{275.5}{131}{15}{11}{0}{Energy (eV)}%
  \FigureText{448.0}{6.5}{104}{13}{10}{0}{Elastic scattering}%
  \FigureText{448.0}{19.5}{104}{13}{10}{0}{Ionization}%
  \FigureText{448.0}{35.0}{104}{18}{10}{0}{Exc. $X^1\Sigma_g^+(v{=}1)$}%
  \FigureText{448.0}{52.5}{104}{17}{10}{0}{Exc. $X^1\Sigma_g^+(v{=}2)$}%
  \FigureText{448.0}{70.5}{104}{19}{10}{0}{Exc. $X^1\Sigma_g^+(v{=}3)$}%
  \FigureText{448.0}{89.5}{104}{19}{10}{0}{Exc. $X^1\Sigma_g^+(J{=}2)$}%
  \FigureText{448.0}{107.5}{104}{17}{10}{0}{Exc. $X^1\Sigma_g^+(J{=}3)$}%
  \FigureText{448.0}{125.0}{104}{18}{10}{0}{Exc. $a^3\Sigma_g^+(v{=}0)$}%
  \FigureText{448.0}{143.5}{104}{19}{10}{0}{Exc. $B^1\Sigma_u^+(v{=}0)$}%
  \FigureText{448.0}{162.0}{104}{18}{10}{0}{Exc. $b^3\Sigma_u^+(v{=}0)$}%
  \FigureText{448.0}{180.5}{104}{19}{10}{0}{Exc. $C^1\Pi_u^+(v{=}0)$}%
  \FigureText{448.0}{199.0}{104}{18}{10}{0}{Exc. $c^3\Pi_u^+(v{=}0)$}%
  \FigureText{448.0}{217.0}{104}{18}{10}{0}{Exc. $d^3\Pi_u^+(v{=}0)$}%
  \FigureText{448.0}{239.0}{104}{26}{10}{0}{Dissociative exc.\\$n=2$}%
  \FigureText{448.0}{266.5}{104}{29}{10}{0}{Rydberg excitation}%
  \end{picture}}

\expandafter\def\csname figtext-electrons-number\endcsname#1{%
  \begin{picture}(500,390)(0,-390)%
  \put(0,0){\makebox(0,0)[lt]{\BeginAccSupp{ActualText={}}#1\EndAccSupp{}}}%
  \FigureText{12.5}{174.0}{25}{272}{19}{90}{Number of electrons}%
  \FigureText{279.0}{378.0}{212}{24}{20}{0}{Time (ns)}%
  \end{picture}}

\expandafter\def\csname figtext-avg-electron-energy\endcsname#1{%
  \begin{picture}(500,381)(0,-381)%
  \put(0,0){\makebox(0,0)[lt]{\BeginAccSupp{ActualText={}}#1\EndAccSupp{}}}%
  \FigureText{12.5}{174.0}{25}{272}{19}{90}{Mean energy (eV)}%
  \FigureText{279.0}{369.0}{212}{24}{20}{0}{Time (ns)}%
  \end{picture}}

\expandafter\def\csname figtext-integral_eedf3_7\endcsname#1{%
  \begin{picture}(500,366)(0,-366)%
  \put(0,0){\makebox(0,0)[lt]{\BeginAccSupp{ActualText={}}#1\EndAccSupp{}}}%
  \FigureText{12.5}{174.0}{25}{272}{19}{90}{Integrated EEDF}%
  \FigureText{279.0}{354.0}{212}{24}{20}{0}{Energy (eV)}%
  \end{picture}}

\expandafter\def\csname figtext-integral_eedf10_20\endcsname#1{%
  \begin{picture}(500,367)(0,-367)%
  \put(0,0){\makebox(0,0)[lt]{\BeginAccSupp{ActualText={}}#1\EndAccSupp{}}}%
  \FigureText{12.5}{174.0}{25}{272}{19}{90}{Integrated EEDF}%
  \FigureText{279.0}{355.0}{212}{24}{20}{0}{Energy (eV)}%
  \end{picture}}

\expandafter\def\csname figtext-EEDF\endcsname#1{%
  \begin{picture}(500,393)(0,-393)%
  \put(0,0){\makebox(0,0)[lt]{\BeginAccSupp{ActualText={}}#1\EndAccSupp{}}}%
  \FigureText{12.5}{174.0}{25}{272}{19}{90}{Radially integrated EEDF}%
  \FigureText{279.0}{381.0}{212}{24}{20}{0}{Energy (eV)}%
  \end{picture}}

\expandafter\def\csname figtext-pf-model-device-geom\endcsname#1{%
  \begin{picture}(500,196)(0,-196)%
  \put(0,0){\makebox(0,0)[lt]{\BeginAccSupp{ActualText={}}#1\EndAccSupp{}}}%
  \FigureText{223.5}{28.5}{67}{21}{16}{0}{Cathode}%
  \FigureText{217.0}{183.0}{98}{24}{16}{0}{Dielectric}%
  \FigureText{370.0}{183.5}{50}{23}{16}{0}{Anode}%
  \end{picture}}

\expandafter\def\csname figtext-Ar_cross_section\endcsname#1{%
  \begin{picture}(500,283)(0,-283)%
  \put(0,0){\makebox(0,0)[lt]{\BeginAccSupp{ActualText={}}#1\EndAccSupp{}}}%
  \FigureText{9.0}{123.0}{18}{180}{11}{90}{Integral cross section ($10^{-20}$ m$^2$)}%
  \FigureText{208.5}{274.5}{131}{17}{12}{0}{Energy (eV)}%
  \FigureText{455.5}{25.5}{89}{15}{11}{0}{Elastic scattering}%
  \FigureText{455.5}{39.5}{89}{13}{11}{0}{Ionization}%
  \FigureText{455.5}{55.0}{89}{16}{11}{0}{Exc. $4s\,{}^3P_2$}%
  \FigureText{455.5}{73.5}{89}{17}{11}{0}{Exc. $4s\,{}^3P_1$}%
  \FigureText{455.5}{93.0}{89}{18}{11}{0}{Exc. $4s\,{}^3P_0$}%
  \FigureText{455.5}{112.0}{89}{18}{11}{0}{Exc. $4s\,{}^1P_1$}%
  \FigureText{455.5}{133.0}{89}{22}{11}{0}{Exc. $3p^5 4p$ block}%
  \end{picture}}

\expandafter\def\csname figtext-breakdown_reason\endcsname#1{%
  \begin{picture}(348,500)(0,-500)%
  \put(0,0){\makebox(0,0)[lt]{\BeginAccSupp{ActualText={}}#1\EndAccSupp{}}}%
  \FigureText{14.0}{49.5}{20}{15}{11}{0}{(a)}%
  \FigureText{14.0}{129.5}{20}{15}{11}{0}{(b)}%
  \FigureText{14.0}{205.5}{20}{15}{11}{0}{(c)}%
  \FigureText{14.0}{286.5}{20}{15}{11}{0}{(d)}%
  \FigureText{14.0}{366.5}{20}{15}{11}{0}{(e)}%
  \FigureText{14.0}{443.5}{20}{15}{11}{0}{(f)}%
  \end{picture}}

\expandafter\def\csname figtext-el_number\endcsname#1{%
  \begin{picture}(500,380)(0,-380)%
  \put(0,0){\makebox(0,0)[lt]{\BeginAccSupp{ActualText={}}#1\EndAccSupp{}}}%
  \FigureText{12.5}{174.0}{25}{272}{19}{90}{Number of electrons}%
  \FigureText{279.0}{368.0}{212}{24}{20}{0}{Time (ns)}%
  \end{picture}}

\expandafter\def\csname figtext-el_energy\endcsname#1{%
  \begin{picture}(500,388)(0,-388)%
  \put(0,0){\makebox(0,0)[lt]{\BeginAccSupp{ActualText={}}#1\EndAccSupp{}}}%
  \FigureText{12.5}{174.0}{25}{272}{19}{90}{Mean energy (eV)}%
  \FigureText{279.0}{376.0}{212}{24}{20}{0}{Time (ns)}%
  \end{picture}}

\expandafter\def\csname figtext-pot_el_density\endcsname#1{%
  \begin{picture}(500,389)(0,-389)%
  \put(0,0){\makebox(0,0)[lt]{\BeginAccSupp{ActualText={}}#1\EndAccSupp{}}}%
  \FigureText{131.0}{381.0}{46}{16}{12}{0}{(a)}%
  \FigureText{357.5}{381.0}{41}{16}{12}{0}{(b)}%
  \end{picture}}

\expandafter\def\csname figtext-el_density_field\endcsname#1{%
  \begin{picture}(500,392)(0,-392)%
  \put(0,0){\makebox(0,0)[lt]{\BeginAccSupp{ActualText={}}#1\EndAccSupp{}}}%
  \FigureText{18.0}{87.5}{36}{159}{13}{90}{Electron density\\($10^{11}$ cm$^{-3}$)}%
  \FigureText{15.0}{265.0}{30}{164}{14}{90}{Electric field (kV/cm)}%
  \end{picture}}

\begin{document}
\begin{titlepage}
\centering
\linespread{1.1}\selectfont
\includegraphics[width=5pc]{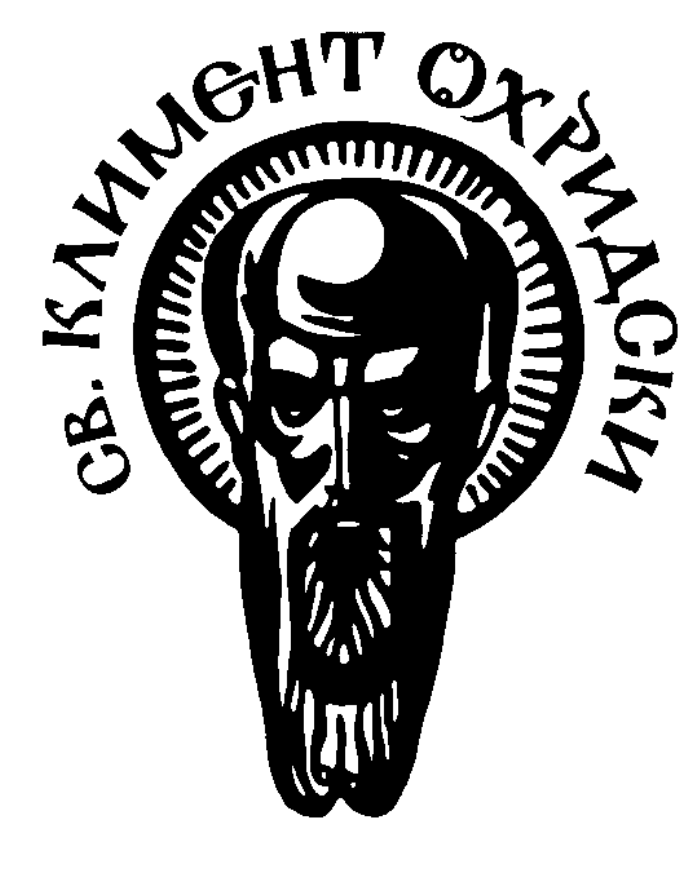}\par
\bigskip
{\large\bfseries SOFIA UNIVERSITY “ST. KLIMENT OHRIDSKI”\par
\medskip FACULTY OF PHYSICS\par}
\vfill
{\Large\bfseries Vasil Georgiev Yordanov\par}
\vfill
{\huge\bfseries Investigation of Electrical Breakdown\\[5pt]
in Plasma Focus Devices\par}
\bigskip
{\large 01.03.16 \quad Physics of Plasma and Gas Discharges\par}
\vfill
{\Large\bfseries DOCTORAL THESIS\par}
\medskip
Submitted for the degree of Doctor of Philosophy\par
\vfill
{\large Research supervisor\par
\medskip Prof. Aleksandar Blagoev, D.Sc.\par}
\vfill
{\large Sofia, 2009\par}
\vspace{12mm}
\rule{.55\linewidth}{.4pt}\par
\smallskip
{\small\itshape Translated from the original Bulgarian.\par}
\end{titlepage}

\pagenumbering{roman}
\chapter*{Acknowledgments}
I am deeply grateful to my supervisor, Prof.~Aleksandar Blagoev, D.Sc., for introducing
me to this fascinating and timely field of research, for our discussions of the results
presented here, and for his valuable advice as I wrote this thesis.

I would also like to thank
\begin{itemize}
\item Irena Ivanova-Stanik and Dr.~Marek Scholz for our fruitful collaboration and
for sharing their experimental data,
\item Prof.~Joost van der Mullen and Dr.~Jan van Dijk for our collaboration on modeling,
\item Prof.~Eddie van Veldhuizen and Sander Nijdam for giving me the opportunity to
conduct experiments with the model device in their group's laboratory,
\item Assoc.~Prof.~Asen Pashov for the valuable discussions and advice that helped me write this thesis,
\item Assoc.~Prof.~Todor Mishonov, D.Sc., for ideas that helped me develop the MC-FEM-PIC code, and
\item Ilko Rusinov for many valuable discussions.
\end{itemize}
I thank my family for their unconditional support.

\tableofcontents
\clearpage
\pagenumbering{arabic}
\chapter{Introduction}
Plasma focus (PF) devices are pulsed, high-temperature systems that produce a Z-pinch
discharge. Invented by N.~V. Filippov in the USSR~\cite{Filippov1962,Petrov1960} and
J.~W. Mather in the USA~\cite{Mather1964,Mather1965}, these devices achieved record
neutron yields in the 1960s through the fusion of pairs of deuterons. Although controlled
thermonuclear fusion is unattainable in these devices, work continues on optimizing
their output of neutrons and other forms of radiation~\cite{Gribkov2007a,Gribkov2007b}.

Plasma focus devices are relatively inexpensive, compact sources of dense, high-temperature
plasma. They produce neutrons~\cite{Springham2000}, electron and ion beams, soft and
hard X-rays~\cite{Bogolyubov1998}, and powerful electromagnetic pulses. Alongside
fundamental research, considerable effort now goes into exploring applications such
as
\begin{itemize}
\item lithography for microelectronics~\cite{Bogolyubov1998},
\item low-cost production of short-lived medical isotopes such as $^{18}$F and $^{15}$O~\cite{Fabbri1007},
\item testing materials by exposure to PF radiation and developing new diagnostic techniques for fusion research,
\item materials modification~\cite{rawat2004},
\item surface micromachining, and
\item contactless detection of nuclear materials for security screening.
\end{itemize}
Recently developed miniature devices~\cite{hasan2006,verma2008} have also attracted
considerable interest. They store a few tens of joules and can operate at repetition
rates of several hertz.

\begin{figure}[ht]
\begin{center}
\EnglishFigure{34pc}{\includegraphics[width=550pt]{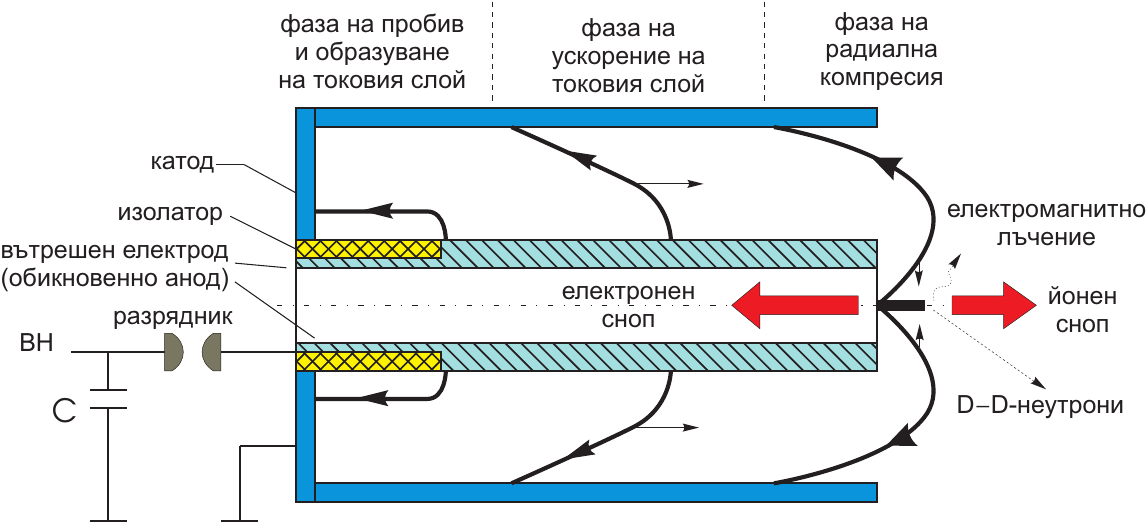}}{pf_device_operation}
\end{center}
\caption{Schematic of a plasma focus device.}
\label{fig:pf_schematic_view}
\end{figure}

A plasma focus consists of two coaxial cylindrical electrodes, closed and electrically
insulated from one another at one end and open at the other (Figure~\ref{fig:pf_schematic_view}).
The electrodes are housed in a vacuum chamber filled with the working gas at a pressure
of 0.5 to 15~mbar. A fast switch (spark gap) connects the inner electrode (anode)
to capacitor banks charged to a high voltage. The outer electrode (cathode) is grounded.

When the high-voltage switch closes, the capacitors release their stored energy through
the device in a few microseconds. The discharge proceeds in three phases in different
parts of the device (Figure~\ref{fig:pf_schematic_view}). First, breakdown occurs
along the cylindrical insulator. The Lorentz force lifts the conducting plasma layer
off the dielectric, initiating the second phase, in which the current sheath accelerates
toward the open end. When the sheath reaches that end, the third phase, radial compression,
begins. A dense, magnetized column of high-temperature plasma forms, known as the
pinch.

The principal phases of the plasma focus discharge are closely coupled. The structure
of the current sheath formed during breakdown is known to have a strong influence
on the subsequent electromagnetic acceleration and compression of the plasma.

A central task in plasma focus research is to maximize the yield of a particular type
of radiation. Parameters available for optimization include the geometry and materials
of the electrodes and intervening insulator, the voltage, the working gas and the
operating pressure. The mechanism and conditions of breakdown and the formation of
a uniform current sheath on the dielectric separating the anode and cathode are also
crucial to plasma acceleration and efficient compression~\cite{bruzzone1993,feugeas1989,kies1986}.

Most published experiments on the initial phase of the discharge have sought to determine
empirically which breakdown conditions and electrode geometry give the highest radiation
yield. To date, none of the published theoretical or experimental studies of plasma
focus breakdown has provided a complete understanding of the mechanism by which it
begins.

This thesis presents a fundamental investigation of plasma focus breakdown using a
stochastic model and numerical code developed specifically for this purpose. The initial
phase of breakdown was successfully simulated for the first time. The simulations
showed that the discharge is highly transient and far from thermodynamic equilibrium.
They allowed us to trace the breakdown mechanism in detail in a particular device
and demonstrated the importance of the photoelectric effect early in the discharge.

Initially, no direct experimental test of the model was available. We could judge
its validity only from qualitative observations in plasma focus experiments. A direct
test was therefore needed. Conventional PF designs usually prevent access to the region
of greatest interest, immediately above the insulator, where breakdown begins. We
therefore decided to build a device that would provide optical access to this region
while maintaining breakdown conditions similar to those in a plasma focus. The device
was designed in Sofia and built in collaboration with Professor van Veldhuizen's group
studying elementary processes in gas discharges at Eindhoven University of Technology.
We compared measurements from this device with the simulations. The agreement was
good, and the discrepancies pointed to ways of improving the model and the code.

Combining the finite element and particle-in-cell methods proved particularly effective
for the complex kinetic problem of breakdown. The unstructured meshes used in the
finite element method made it straightforward to adapt the mesh to the space charge
distribution. This prevented numerical instability in the particle-in-cell method
arising from spurious fields introduced by spatial discretization.

In addition to its value for fundamental research, the numerical code offers a practical
way to optimize new devices and save experimental time.

The findings on breakdown also apply to other devices that use breakdown along a dielectric
surface for preionization, including excimer lasers~\cite{borisov1999} and gas discharge
lamps~\cite{Brok2003}.

\chapter{Review of Studies of Breakdown in Plasma Focus Devices}
\section{Experimental studies}

Experiments in many laboratories have yielded valuable information about breakdown
and current sheath formation in plasma focus devices~\cite{sadowski1991,bruzzone1993,bernard1998}.
Many sought to maximize radiation yield by varying the initial gas pressure, capacitor
charging voltage, insulator type and electrode configuration, or by changing how the
discharge was initiated. This chapter reviews these experiments.

\subsubsection{Pressure dependence}

Almost all plasma focus experiments involve optimizing the working gas pressure~\cite{bruzzone1993,zakaullah1995}.
For certain configurations and materials, the breakdown delay decreases as the initial
gas pressure increases~\cite{donges1980}.

Radiation yields generally peak at pressures of a few millibars. At these pressures,
breakdown usually develops along the dielectric surface. At excessive pressures a
radial filamentary discharge may also form between the coaxial electrodes~\cite{Borowiecki1985,donges1980,krompholz1980},
impeding subsequent acceleration of the current sheath. If the initial pressure is
too low for a given electrode and insulator configuration, the discharge may fill
the entire interelectrode volume~\cite{Borowiecki1985,donges1980,krompholz1980}.

\subsubsection{Effect of the insulator material}

Since the earliest plasma focus studies, researchers have considered the material
of the insulator separating the electrodes important for optimum performance.

Tests with Pyrex, pure Al$_2$O$_3$, PTFE and PVC show that the insulator material
strongly affects breakdown and current sheath formation~\cite{donges1980}.

Another study examined how the dielectric material affects neutron emission in a small
plasma focus~\cite{Beg1992}. Neutron yield increased linearly with $p \cdot \epsilon_r$,
where $p$ is the initial gas pressure and $\epsilon_r$ is the relative permittivity
of the dielectric. The authors suggested that a special high-permittivity insulator
could increase neutron yield severalfold.

\subsubsection{Effect of electrode geometry}

The parameters of the power supply circuit determine the dimensions of the plasma
focus electrode system, but still allow many electrode and insulator configurations.
Numerous laboratories have studied these configurations to optimize their devices.
Appropriate electrode separation and choice of dielectric length and thickness can
extend the operating pressure range.

Experiments on PF-20 examined how the protrusion of the outer electrode affects breakdown
and current sheath formation~\cite{nowikowski1979}. These studies too were indirect,
since the discharge was not observed during breakdown. Neutron yield was highest when
the annular outer electrode lay very close to the dielectric surface and the exposed
anode had the same outer radius as the dielectric. Experiments on smaller devices
with a sharp outer electrode edge near the dielectric confirmed these findings~\cite{krompholz1980,Lu2001}.
A sharp edge can even double the radiation yield during the pinch phase~\cite{Mannucci2009}.

Numerous tests on a larger device (PF-150) also explored different electrode and insulator
designs~\cite{Czekaj1985}. Replacing the solid outer electrode with closely spaced
metal rods had little effect on initial breakdown or on the discharge as a whole,
provided there were enough rods. These experiments also showed that dielectric length
is critical to optimum operation.

\subsubsection{Condition of the insulator surface}

Many plasma focus experiments show that after a used insulator is replaced, several
discharges are needed before breakdown and ionization stabilize and become reasonably
reproducible. Even with optimized electrode and dielectric geometry, preliminary discharges
must condition the insulator surface to facilitate discharge through the device.

These preliminary discharges are thought to remove adsorbed gases and other gaseous
contaminants from the insulator~\cite{gribkov1990,kies1986}. No detailed study of
contaminant release has yet been made.

Microscopy of the dielectric surface~\cite{kies1986,feugeas1989} shows that tiny copper
crystals coat the insulator during the first discharges. Depositing a thin copper
film on a glass insulator~\cite{kies1986} can reduce the number of discharges needed
to reach optimum operation. More extensive metal coverage of the dielectric due to
electrode sputtering, however, reduces neutron yield~\cite{Zakaullah1993}.

\subsubsection{Electrode polarity}

Normally, the inner electrode is the anode and the outer electrode is the cathode.
According to Paschen's law~\cite{Chatterton1978}, the static breakdown voltage for
any PF electrode system operating in deuterium at 1 to 10~mbar is below 1~kV. This
is an order of magnitude below typical capacitor charging voltages in existing systems.
Breakdown therefore always occurs at high overvoltage.

Many experiments have shown that a negative inner electrode impedes breakdown and
current sheath formation~\cite{herold1989,Bernard1975,Mather1966,filippov1971}. This
is attributed to the nonuniform electric field between the electrodes and the fact
that the discharge starts in regions of steep potential gradient.

\subsubsection{Preionization}

To facilitate breakdown and initial ionization, experimenters have introduced additional
ionization (preionization) between the electrodes above the insulator. Sources have
included UV radiation, intense laser pulses and charged particle beams~\cite{kies1986,Jerzykiewcz1987}.
Although many laboratories have conducted such tests, few results have been published.

Some tests~\cite{Magg1987,Jerzykiewcz1987} used an auxiliary circuit with a small
capacitor connected in parallel with the main capacitor bank. Discharging the small
capacitor provided preionization before each shot. The experimenters measured neutron
yield at various charging voltages of the small capacitor without directly observing
breakdown. The preionization experiments yielded three observations.
\begin{itemize}
\item A preliminary discharge shortens the time required for the current sheath to form and lift off the insulator.
\item A preliminary discharge allows plasma focus devices to operate at lower pressures.
\item Preionization permits operation at higher energies, although the increase in
neutron yield is smaller than expected.
\end{itemize}

Some experimenters have considered using a high-power laser to initiate breakdown,
but no practical implementation of this method has been reported.

X-ray pulses have also been tested for preionization. They shorten the breakdown delay,
but the resulting current sheath is nonuniform and device efficiency is low~\cite{kies1986}.

Overall, preionization tests have produced little improvement in yield. The method
remains of interest and warrants more detailed study.

\subsubsection{Pulsed gas injection}

Another way to influence early breakdown and maximize radiation yield is to inject
a pulse of gas near the dielectric surface. The aim is to raise the pressure locally
around the dielectric during breakdown. Only a few such experiments have been conducted~\cite{degnan1987,Magg1987}.
They concentrated on optimizing X-ray and neutron yields by varying injection parameters
and techniques, with little detailed study of breakdown and initial ionization.

\section{Theoretical studies}

Attempts to simulate breakdown began 30 years ago with one-dimensional models~\cite{kolesnikov1968}.
These gave a poor description of breakdown. Later, two-dimensional two-fluid~\cite{potter1971,maxon1978}
and even three-fluid~\cite{bazdenkov1975} magnetohydrodynamic models were developed
to simulate the entire PF discharge through the final pinch phase. However, these
models assume a thin, fully ionized plasma layer as an initial condition. They therefore
omit the initial breakdown phase in which this layer forms.

A two-dimensional treatment of initial current sheath formation was proposed in~\cite{denus1991}.
It used the electron and positive ion continuity equations, Poisson's equation, drift
velocity equations and approximate expressions for the ionization coefficient. The
resulting differential equations were solved numerically by finite differences for
a small 12~kJ plasma focus with an initial electrode voltage rise rate of $(\mathrm{d}U/\mathrm{d}t)_0=10^{11}$~V\,s$^{-1}$.
Later work~\cite{scholz2000,scholz2000b,IvanovaStanik2004} extended this approach
to describe breakdown in greater detail. All these models assumed an initial electron
density of 10$^4$--10$^5$~cm$^{-3}$ throughout the volume and a Maxwellian electron
energy distribution throughout the discharge. They also used a single fixed, uniform
mesh, unsuitable for the steep local gradients in charged particle density produced
by intense ionization within the vessel. Consequently, they do not describe the breakdown
phase satisfactorily.

Microscopic and kinetic treatments offer alternatives to hydrodynamic modeling of
electrical breakdown in gases. Neither has yet been applied to plasma focus breakdown.

The kinetic approach describes a gas discharge by solving the Boltzmann equation~\cite{goland1977}.
In practice, few problems permit a solution without simplifying the equation. A high
degree of geometric symmetry allows certain simplifications. The complex geometry
of the plasma focus precludes them, making direct solution of the kinetic equation
difficult.

The stochastic microscopic approach models the gas discharge by following a subset
of the gas particles~\cite{Hockney1988,birdsall1991}, solving their equations of motion
and simulating collisions with other gas particles by the Monte Carlo method. One
of the first stochastic studies of electron avalanche development appeared 30 years
ago~\cite{kline1972}. Later, Kunhardt~\cite{kunhardt1986,kunhardt1988} studied electron
avalanche growth and successfully simulated the transition from avalanche to streamer.
These results, however, were obtained for plane electrodes in nitrogen at atmospheric
pressure.

Tracking every trajectory is impractical in most discharges. We follow a smaller,
representative sample. This procedure effectively solves the Boltzmann equation~\cite{Longo2000}.
Early in breakdown we track every charged particle, obtaining more detail than the
Boltzmann equation provides. The method is easy to implement and requires few
simplifying assumptions, but computing times are long.

Hybrid models~\cite{boeuf1991,kushner2004} combine fluid and stochastic descriptions
of gas discharges, particularly the transition from neutral to ionized gas.
They are much faster than stochastic models and resolve kinetic details beyond
the reach of fluid models. Each type of discharge requires a specific coupling
of the two components, making implementation difficult or even impossible.

\section{Findings from the literature and thesis objectives}

Most experiments sought to maximize compression at the pinch by optimizing the
parameters governing current sheath formation on the dielectric. Direct
phenomenological studies of how the sheath originates and develops are lacking.
Existing fluid models have inherent limitations that prevent them from describing
breakdown adequately.

Of the three modeling approaches reviewed, the stochastic approach is best suited
to early breakdown. This thesis aims to develop a stochastic model and computer code
to simulate plasma focus breakdown and clarify the mechanisms by which the current
sheath forms.

\chapter{The MC-FEM-PIC Code}
\label{chap:mc-fem-pic}
This chapter describes the MC-FEM-PIC code developed to simulate breakdown in plasma
focus devices. Subsequent chapters present simulation results for a particular PF
geometry and working gas and for a model device built specifically to study breakdown.

The model describes breakdown microscopically by coupling a two-dimensional electrostatic
particle-in-cell (PIC) code to a Monte Carlo module. The PIC code follows each charged
particle in the mean field of the other particles and the externally applied electrostatic
field. The Monte Carlo module simulates collisions between charged particles and neutral
background gas particles stochastically.

PIC methods are computationally demanding. With poor statistics, space charge fluctuations
can introduce substantial noise into the electric field. Since charged particle energy
depends quadratically on the electric field, spurious field fluctuations heat the
plasma. Reducing this “numerical heating” requires sufficiently many particles per
cell. Stability also requires a cell size smaller than the Debye length and a time
step shorter than the reciprocal of the plasma frequency~\cite{Hockney1988}.

PIC methods are particularly sensitive to spatial discretization and the distribution
of space charge. A nonuniform mesh adapted to the charge distribution greatly improves
accuracy and stability. The discharge studied here is transient, and the spatial distribution
of charge changes rapidly with time. Adapting a structured mesh to such a discharge
is difficult. The finite element method and its associated unstructured mesh proved
particularly useful here. Unstructured meshes lend themselves naturally to adaptation,
allowing fine control over the number of particles per cell.

\section{Software implementation}

\begin{figure}[htp]
\centering
\includegraphics[width=36pc]{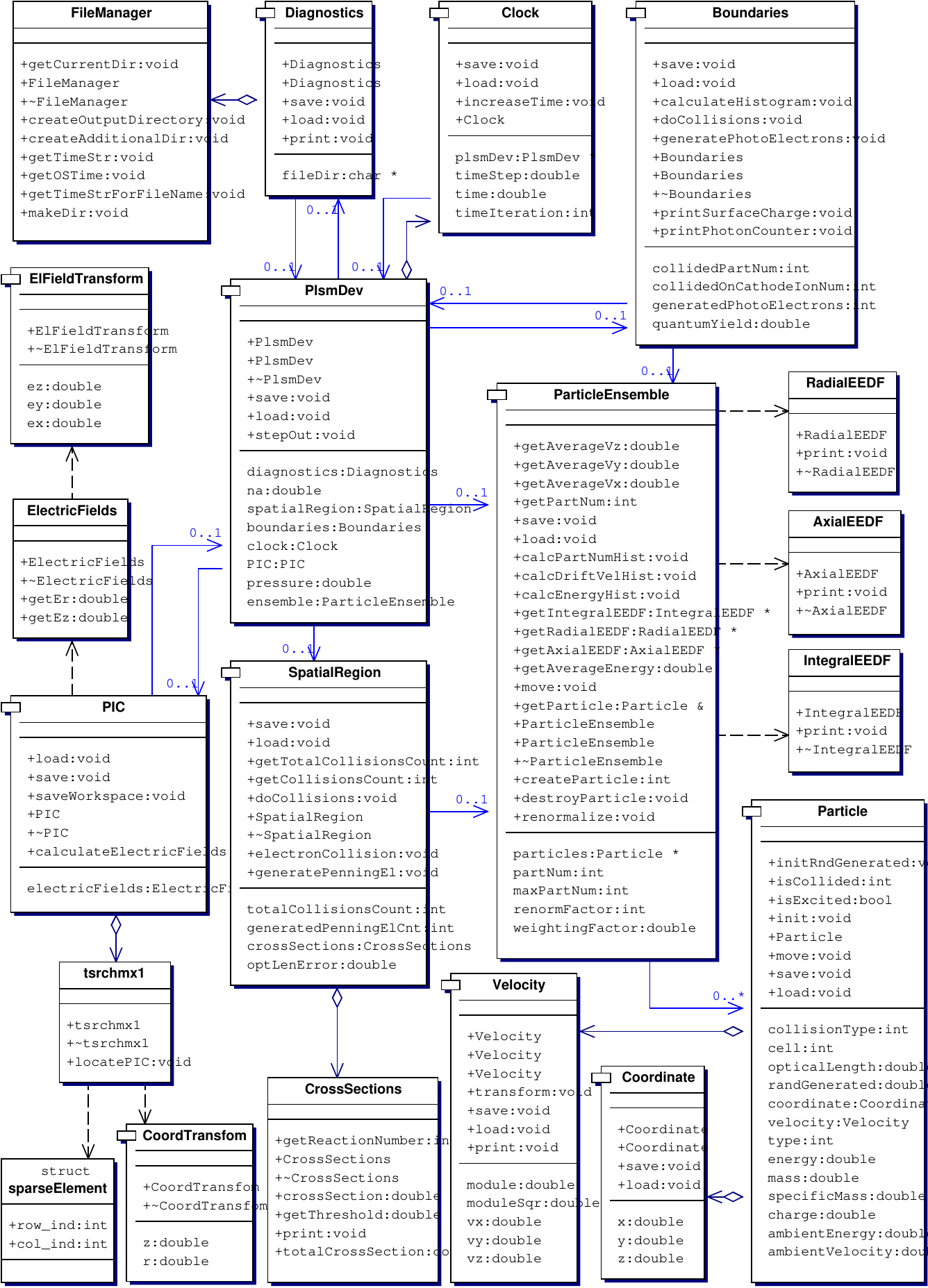}
\caption{Class diagram of the MC-FEM-PIC code.}
\label{fig:class_diaram}
\end{figure}

The numerical method was implemented in the high-level language C++. Traditionally,
methods of this kind have been written entirely in procedural languages such as Pascal,
C and Fortran~77, with little attention to software design. C++ supports object-oriented
programming. Its central features, abstract data types, inheritance and polymorphism,
complicate the semantics of the language, but pointer-based addressing preserves computational
speed. This work makes extensive use of data abstraction. Abstract data types generalize
the data structures of procedural languages by giving these structures, called classes,
additional functionality. Methods are program units through which messages are sent
to objects, the individual instances of classes. Figure~\ref{fig:class_diaram} shows
a simplified class diagram\footnote{A class diagram is a static diagram of the structure
of the code.} of the program. The roles of selected objects are explained as the numerical
method is developed below. The object-oriented implementation made the code more modular
and hence easier to maintain and debug. The open-source version control system Subversion\footnote{\url{http://subversion.tigris.org/}}
greatly simplified the development and maintenance of different versions.

MATLAB~7.0 provided a ready-made module for computing the electric field by the finite
element method. The C++ code communicates with MATLAB through its Engine interface
(Appendix~\ref{apdx:matlab_engine}).

\section{Unstructured meshes}
\label{sec:unstructured_meshes}

The complex dynamics of the surface streamer during plasma focus breakdown motivated
the use of unstructured meshes. These can discretize domains of arbitrary shape and
readily adapt to the spatial distribution of any quantity defined over the domain.

The two-dimensional unstructured meshes used in MC-FEM-PIC consist of triangles. We
generated them with the following MATLAB~7.0 functions.
{\small\begin{verbatim}
[p,e,t]=initmesh(g);
[p,e,t]=refinemesh(g,p,e,t);.
\end{verbatim}
}
Here \verb=g= specifies the name of the M-file\footnote{An M-file is a text file containing
either a script that executes a sequence of MATLAB commands or a MATLAB function that
takes input arguments and returns a result.} defining the geometry of the domain to
be discretized.

MATLAB represents two-dimensional domains by sets of nonoverlapping parameterized
edges. A domain can comprise several subdomains that share only boundary edges. Subdomains
simplify the definition of the full domain and distinguish regions of the physical
system with particular properties.

The following code calls these functions when constructing the PIC object (see the
class diagram in Figure~\ref{fig:class_diaram}) through the Engine interface (Appendix~\ref{apdx:matlab_engine}).
{\small\begin{verbatim}
engEvalString(ep, "g='pfg';");
engEvalString(ep, "[p,e,t]=initmesh(g);");
engEvalString(ep, "[p,e,t]=refinemesh(g,p,e,t);");.
\end{verbatim}
}

The matrices \verb=p,e,t= represent the resulting triangular mesh. They describe its
vertices \verb=p=, edges \verb=e= and triangles \verb=t= as follows.
\begin{enumerate}
\item The first and second rows of \verb=p= contain the $x$ and $y$ coordinates of
the mesh vertices. Its dimensions are $2 \times N_\mathrm{p}$, where $N_\mathrm{p}$
is the number of vertices.
\item The first two rows of \verb=e= contain the indices in \verb=p= of the starting
and ending points of each edge. Rows three and four give the initial and final values
of the parameter of the curve describing the edge. Row five gives the edge number.
Rows six and seven identify the subdomains to the left and right, respectively. The
matrix has dimensions $7 \times N_\mathrm{e}$, where $N_\mathrm{e}$ is the number
of mesh edges on subdomain boundaries.
\item The first three rows of \verb=t= contain the indices in \verb=p= of the vertices
of each triangle in counterclockwise order. The fourth row identifies the subdomain
containing the triangle. The matrix has dimensions $4 \times N_\mathrm{t}$, where
$N_\mathrm{t}$ is the number of triangles.
\end{enumerate}

Other programs that solve partial differential equations by the finite element method
also make widespread use of this representation of a triangular mesh~\cite{george1998,nag_mesh}.

Our discussion of the particle-in-cell method on unstructured meshes will use the
concepts of a dual mesh and a Voronoi diagram. Consider a set of points $S$ in the
plane. For each point in $S$, its Voronoi cell consists of all points closer to it
than to any other point in $S$. The boundaries of all the cells together form the
\textit{Voronoi diagram}. We call the Voronoi diagram of the nodes of an unstructured
mesh its \textit{dual mesh}.

\section{The particle-in-cell method}
\label{sec:pic}

The particle-in-cell (PIC) method describes the microscopic motion of a system of
particles in an applied electromagnetic field by solving their equations of motion
numerically. It accounts for interactions through the macroscopic electromagnetic
fields generated by the particles. Analytical solutions of the field equations are
rarely possible because the source term depends on the coordinates of every particle.
The equations are therefore solved numerically at a discrete set of points spanning
the domain. This requires interpolating particle charges onto mesh nodes and, conversely,
interpolating the computed nodal fields back to particle positions. Various numerical
schemes are also used to solve the particle equations of motion.

\begin{figure}[htp]
\centering
\EnglishFigure{28pc}{\includegraphics[width=500pt]{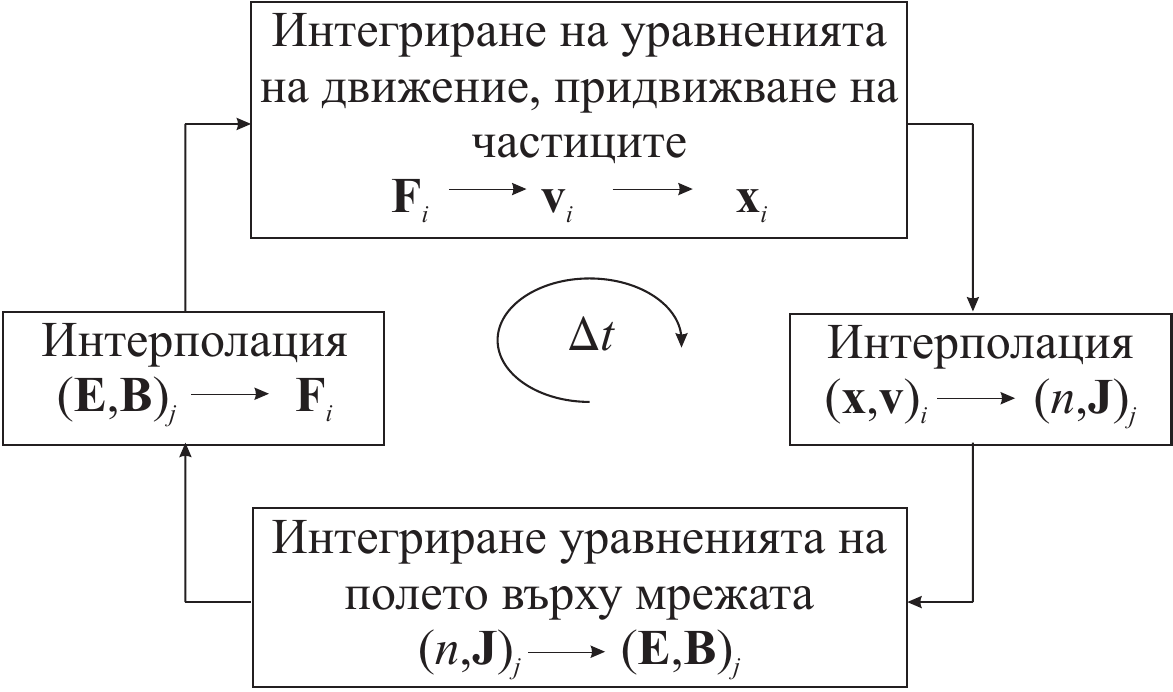}}{pic}
\caption{General flowchart of an electrostatic PIC code. The index $i = 1, \ldots, N_\mathrm{p}$
denotes particles and $j$ denotes mesh nodes.}
\label{fig:pic}
\end{figure}

Figure~\ref{fig:pic} shows the general flowchart of the PIC method~\cite{birdsall1991}.
This thesis neglects the influence of the magnetic field on particle motion.

Each PIC cycle advances the solution by one time step in four operations.
\begin{itemize}
\item Integrate the particle equations of motion.
\item Interpolate particle charges onto mesh nodes.
\item Integrate the field equations.
\item Interpolate the fields to the particle positions.
\end{itemize}

\subsection{Integration of the equations of motion}

A particle of charge $q$ moves under the applied electromagnetic field and the mean
electromagnetic field ($\mathbf{E}$ and $\mathbf{B}$) of the other particles according
to
\begin{equation*}
\frac{d \mathbf{p}}{\mathrm{d}t} = \mathbf{F}.
\end{equation*}
Here $\mathbf{p}$ is the particle momentum and $\mathbf F = q (\mathbf E + \mathbf v \times \mathbf B)$
is the Lorentz force. The MC-FEM-PIC model neglects the magnetic term because the
currents during breakdown are small. Hence $\mathbf F = q \mathbf E$. In the nonrelativistic
case the mass is independent of velocity, and the equation of motion becomes
\begin{equation}\label{eq:equation_of_motion}
\begin{aligned}
m \frac{\mathrm{d} \mathbf{v}}{\mathrm{d}t} & = q \mathbf{E} \\
\mathbf{v} & = \frac{\mathrm{d} \mathbf{x}}{\mathrm{d}t}.
\end{aligned}
\end{equation}

We integrate this equation using the leapfrog method, a fast second-order scheme with
minimal memory requirements. The leapfrog scheme replaces equations~\eqref{eq:equation_of_motion}
with the difference equations
\begin{equation}\label{eq:leap_frog}
\begin{aligned}
m \frac{\mathbf{v}_{t+\Delta t/2}-\mathbf{v}_{t-\Delta t/2}}
 {\Delta t} & = q \mathbf{E}_{t} \\
\frac{\mathbf{x}_{t+\Delta t}-\mathbf{x}_{t}}{\Delta t} & 
 = \mathbf{v}_{t+\Delta t/2}.
\end{aligned}
\end{equation}

\begin{figure}[htp]
\centering
\includegraphics[width=28pc]{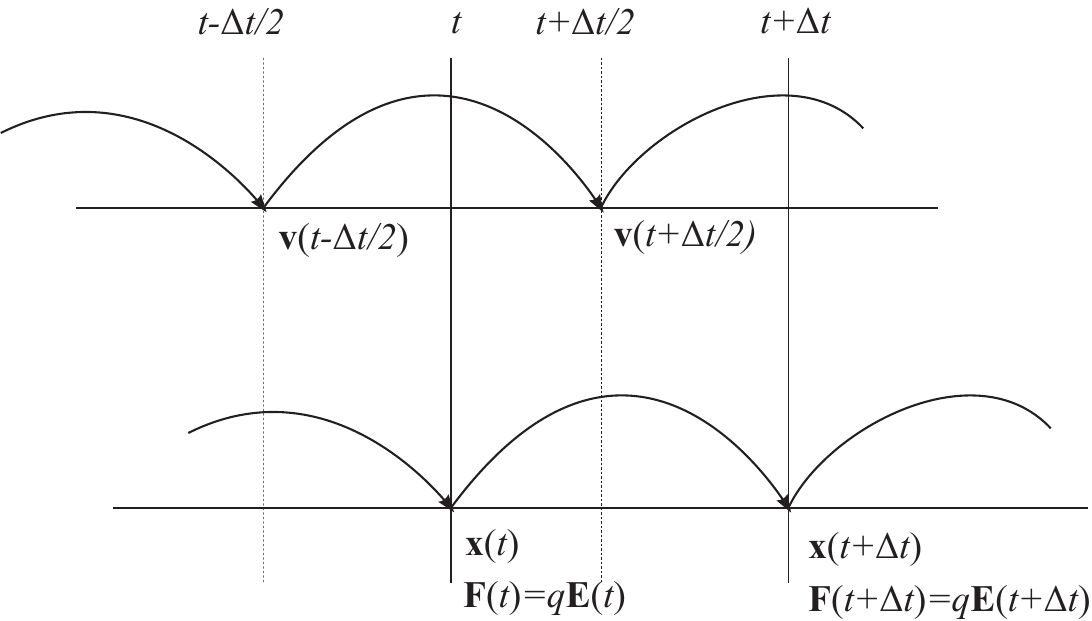}
\caption{Leapfrog integration of a particle's equation of motion.}
\label{fig:leap_frog}
\end{figure}

Integration starts from known values of $\mathbf x(t)$ and $\mathbf v (t-\Delta t /2)$.
Solving system~\eqref{eq:leap_frog} gives $\mathbf x(t+\Delta t)$ and $\mathbf v (t+\Delta t/2)$
(Figure~\ref{fig:leap_frog}).
The initial condition for the differential equation~\eqref{eq:equation_of_motion}
at $t=0$ is $(\mathbf x(0), \mathbf v (0))$. The difference equation~\eqref{eq:leap_frog}
requires the initial position and velocity at $t=0$ and $t=-\Delta t/2$, respectively,
giving the pair $(\mathbf x(0), \mathbf v(-\Delta t/2))$. We therefore extrapolate
$\mathbf v(-\Delta t/2)$ from the field ($\mathbf E(0)$) and velocity ($\mathbf v(0)$)
at $t=0$. A similar extrapolation is needed whenever $\mathbf x(t)$ and $\mathbf v (t)$
are required at the same instant.

\subsection{Interpolation of particle charge onto mesh nodes}
\label{sec:part_interpolation}

The PIC method solves the electromagnetic field equations numerically by discretizing
the spatial domain, field sources and field equations. The sources are discretized
by interpolating each particle's charge onto nearby mesh nodes. This interpolation
is also called weighting.

Reference~\cite{birdsall1991} describes the various weighting procedures. The conventional names are
\begin{itemize}
\item \textbf{NGP} (nearest-grid-point), for zeroth-order weighting,
\item \textbf{CIC} (cloud-in-cell), for first-order weighting, and
\item \textbf{PIC} (particle-in-cell), also for first-order weighting.
\end{itemize}

Higher-order interpolation smooths charge densities and reduces field fluctuations,
lowering noise relative to lower-order schemes. One drawback is that neighboring nodes
must be accessed twice per particle per time step. Whatever the order, it must be
the same for charge density and field interpolation. This prevents spurious self-forces
that would cause particles to accelerate themselves. The accuracy and stability of
PIC methods have been studied only for meshes fixed in time~\cite{birdsall1991}.

An unstructured mesh facilitated mesh adaptation in this work. We used zeroth-order
interpolation because higher-order schemes are slow on such meshes. In the conventional
scheme, the charge density at a node equals the total particle charge in the dual
cell containing that node divided by the cell area. We modified this scheme because
equation~\eqref{eq:fem_rhs_discr} in Appendix~\ref{apdx:fem} requires only the particle
charge in each element of the unstructured mesh to compute the field. Nodal charge
densities are unnecessary. We therefore count particles directly in the cells of the
unstructured mesh. This avoids storing the dual mesh and simplifies the counting algorithms.
The result is stored in a vector \verb=pic= with one entry per element. The value
\verb=pic(i)= gives the difference between the electron and ion counts in element
\verb=i=. The C++ code transfers this vector to the MATLAB workspace through the Engine
interface.
 
For any weighting order, both structured and unstructured meshes require the basic
operation of finding the index $j$ of the cell containing a given particle.

\subsubsection{Locating a particle on a structured mesh}

\begin{figure}[htp]
\centering
\includegraphics[width=20pc]{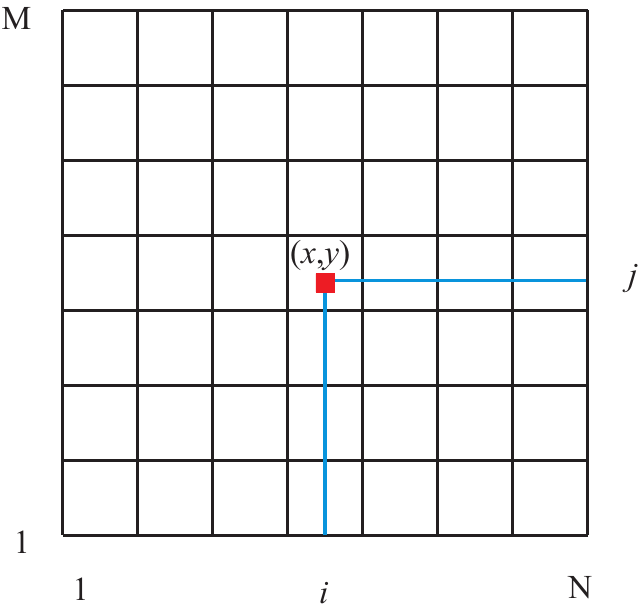}
\caption{Determination of the cell coordinates $(i,j)$ of a particle on a structured mesh.}
\label{fig:regular_mesh}
\end{figure}

Locating a particle is much simpler on a structured mesh. Consider a rectangular domain
of dimensions $L_x, L_y$ with a uniform $M \times N$ mesh and a particle at $(x,y)$
(Figure~\ref{fig:regular_mesh}). The coordinates $(i,j)$ of the cell containing the
particle are given by
\begin{equation*}
i = \frac{M}{L_x} x, j = \frac{N}{L_y} y.
\end{equation*}

\subsubsection{Locating a particle on an unstructured mesh}

Weighting is straightforward on structured meshes. On an unstructured mesh it poses
a challenging problem in computational geometry, namely how to find the index $j$
of the cell containing a given particle quickly.

MC-FEM-PIC uses the following procedure.

\begin{figure}[htp]
\centering
\EnglishFigure{30pc}{\includegraphics[width=385pt]{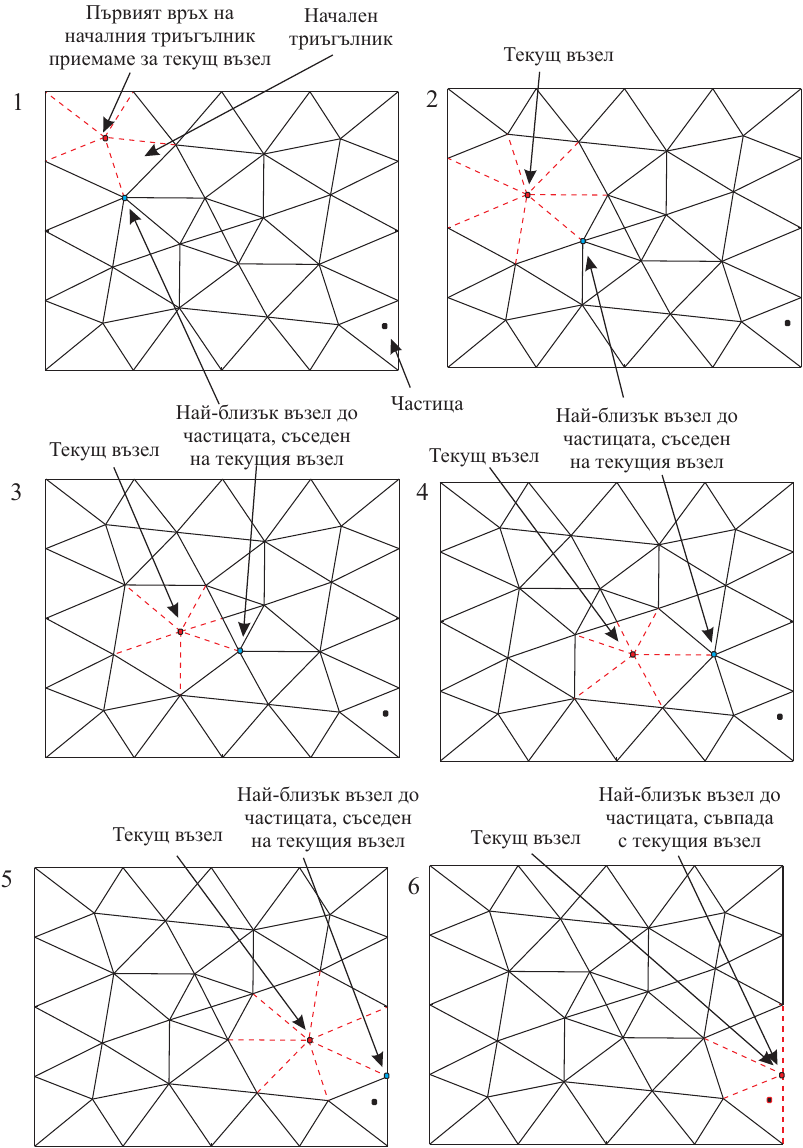}}{node_search}
\caption{Nearest-node search. Dashed edges indicate the set of endpoints examined for the nearest node.}
\label{fig:node_search}
\end{figure}

\begin{figure}[htp]
\centering
\EnglishFigure{29pc}{\includegraphics[width=407pt]{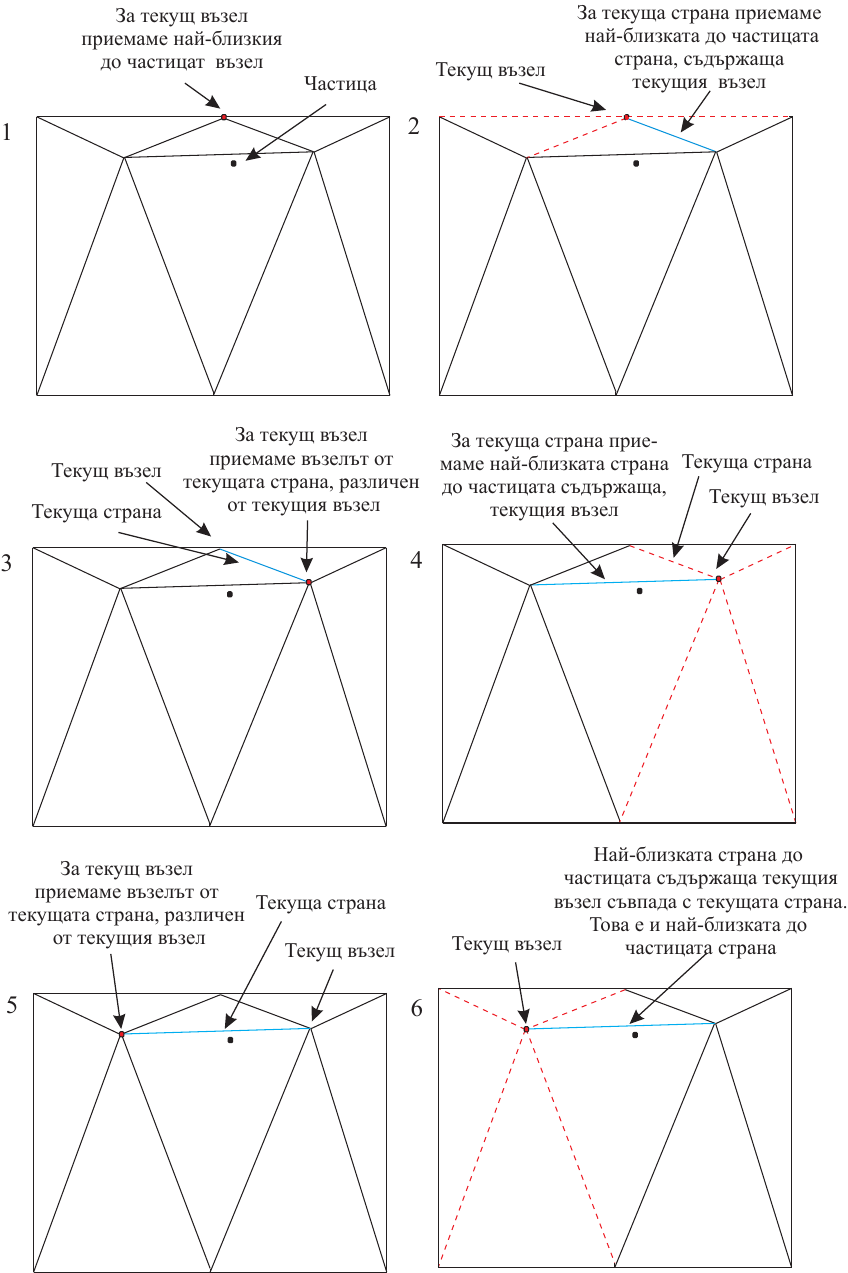}}{side_search}
\caption{Nearest-edge search. Dashed lines indicate the candidate edges.}
\label{fig:side_search}
\end{figure}

\begin{enumerate}
\item Check whether the particle lies in the triangle where the search begins.
\item Find the nearest node, starting at the first vertex of the initial triangle.
The algorithm proceeds as follows (Figure~\ref{fig:node_search}).
  \begin{enumerate}
\item Set the current node to the first vertex of the initial triangle.
\item\label{it:nearest_node} Among the current node and its neighbors, find the node closest to the particle.
\item If the current node is closest, stop and return it.
\item Otherwise, make the closest neighbor the current node and return to step~\ref{it:nearest_node}.
  \end{enumerate}
\item Find the edge nearest to the particle, starting from the nearest node. This
step is necessary because the closest edge need not contain the closest node. The
algorithm proceeds as follows (Figure~\ref{fig:side_search}).
  \begin{enumerate}
\item Set the current node to the node closest to the particle (step 1 in the figure).
\item\label{it:nearest_side_containing_current_node} Among the edges incident on the
current node, find the one closest to the particle (steps 2, 4 and 6).
\item If the current edge is the edge found in step~\ref{it:nearest_side_containing_current_node},
stop and return the current edge (step 6 in the figure).
\item Make the edge found in step~\ref{it:nearest_side_containing_current_node} the
current edge (steps 2 and 4 in the figure).
\item Move to the other endpoint of the current edge and return to step~\ref{it:nearest_side_containing_current_node}
(steps 3 and 5 in the figure).
\end{enumerate}
\item Starting from the nearest edge, locate the triangle containing the particle as follows.
  \begin{enumerate}
\item Test which of the two triangles\footnote{If the nearest edge lies on the domain
boundary, only one triangle in the domain contains it.} sharing the nearest edge contains
the particle. Return that triangle.
  \end{enumerate}
\end{enumerate}


The algorithm uses three elementary searches.
\begin{itemize}
\item \textbf{NS} (node search) finds all neighbors of a given mesh node.
\item \textbf{SS} (side search) finds all edges incident on a given node.
\item \textbf{TS} (triangle search) finds all triangles sharing a given edge.
\end{itemize}
Efficient searches require a suitable data structure built in advance. We propose
two matrices, each supporting a different search procedure.

We call the first matrix TN1 (node--triangle--one). Its dimensions are $N_\mathrm{t} \times N_\mathrm{p}$,
where $N_\mathrm{p}$ and $N_\mathrm{t}$ are the numbers of mesh nodes and triangles,
respectively. For every triangle $i$ and each of its vertices with mesh node number
$j$, the entry in row $i$ and column $j$ is one. There are $3 \times N_\mathrm{t}$
nonzero entries because each vertex of each triangle is recorded exactly once.

\begin{figure}[htp]
\centering
\includegraphics[width=18pc]{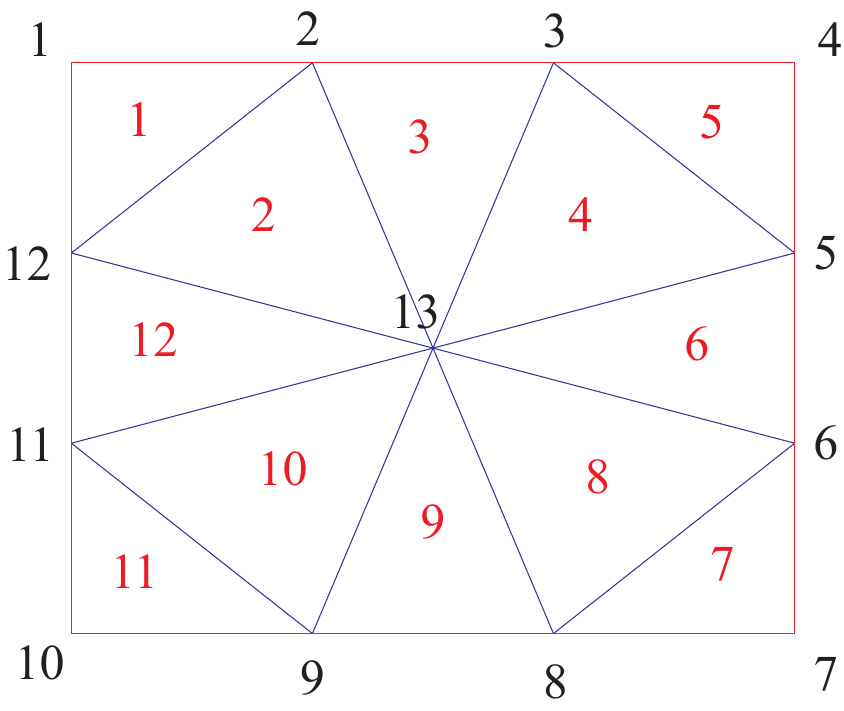}
\caption{Unstructured mesh with numbered nodes and triangles.}
\label{fig:numbered_mesh}
\end{figure}

For the mesh in Figure~\ref{fig:numbered_mesh}, the TN1 matrix is given in~\eqref{eq:tn1_matrix}.

\begin{equation}\label{eq:tn1_matrix}
\left[
\begin{array}{ccccccccccccc}
 1 & 1 & 0 & 0 & 0 & 0 & 0 & 0 & 0 & 0 & 0 & 1 & 0 \\ %
 0 & 1 & 0 & 0 & 0 & 0 & 0 & 0 & 0 & 0 & 0 & 1 & 1 \\ %
 0 & 1 & 1 & 0 & 0 & 0 & 0 & 0 & 0 & 0 & 0 & 0 & 1 \\ %
 0 & 0 & 1 & 0 & 1 & 0 & 0 & 0 & 0 & 0 & 0 & 0 & 1 \\ %
 0 & 0 & 1 & 1 & 1 & 0 & 0 & 0 & 0 & 0 & 0 & 0 & 0 \\ %
 0 & 0 & 0 & 0 & 1 & 1 & 0 & 0 & 0 & 0 & 0 & 0 & 1 \\ %
 0 & 0 & 0 & 0 & 0 & 1 & 1 & 1 & 0 & 0 & 0 & 0 & 0 \\ %
 0 & 0 & 0 & 0 & 0 & 1 & 0 & 1 & 0 & 0 & 0 & 0 & 1 \\ %
 0 & 0 & 0 & 0 & 0 & 0 & 0 & 1 & 1 & 0 & 0 & 0 & 1 \\ %
 0 & 0 & 0 & 0 & 0 & 0 & 0 & 0 & 1 & 0 & 0 & 1 & 1 \\ %
 0 & 0 & 0 & 0 & 0 & 0 & 0 & 0 & 1 & 1 & 1 & 0 & 0 \\ %
 0 & 0 & 0 & 0 & 0 & 0 & 0 & 0 & 0 & 0 & 1 & 1 & 1 \\ %
\end{array}
\right]_{N_\mathrm{t} \times N_\mathrm{p}}
\end{equation}

The second matrix, NNT (node--node--neighboring triangles), has dimensions $N_\mathrm{p} \times N_\mathrm{p}$.
The number of nonzero entries depends on the mesh and equals twice the number of edges.
Euler's formula relating edges, vertices and triangles gives $2(N_\mathrm{p} + N_\mathrm{t} - \chi)$
nonzero entries, where $\chi$ is the Euler characteristic of the domain. For a simply
connected planar domain this characteristic is one.

Each node $i$ and each of its neighbors $j$ correspond to a nonzero entry in row $i$
and column $j$. For a boundary edge the entry identifies the triangle having both
nodes as vertices. If at least one node is interior, the entry contains the indices
of both triangles sharing the edge.

For the mesh in Figure~\ref{fig:numbered_mesh}, the NNT matrix is given in~\eqref{eq:nnt_matrix}.

\begin{equation}\label{eq:nnt_matrix}
\left[
\begin{array}{ccccccccccccc}
 0 & 1   & 0  & 0 & 0  & 0  & 0 & 0  & 0    & 0  & 0    & 1   & 0     \\ %
 1 & 0   & 3  & 0 & 0  & 0  & 0 & 0  & 0    & 0  & 0    & 1;2 & 2;3   \\ %
 0 & 3   & 0  & 5 & 4;5& 0  & 0 & 0  & 0    & 0  & 0    & 0   & 3;4   \\ %
 0 & 0   & 5  & 0 & 5  & 0  & 0 & 0  & 0    & 0  & 0    & 0   & 0     \\ %
 0 & 0   & 4;5& 5 & 0  & 6  & 0 & 0  & 0    & 0  & 0    & 0   & 4;6   \\ %
 0 & 0   & 0  & 0 & 6  & 0  & 7 & 7;8& 0    & 0  & 0    & 0   & 6;8   \\ %
 0 & 0   & 0  & 0 & 0  & 7  & 0 & 7  & 0    & 0  & 0    & 0   & 0     \\ %
 0 & 0   & 0  & 0 & 0  & 7;8& 7 & 0  & 9    & 0  & 0    & 0   & 8;9   \\ %
 0 & 0   & 0  & 0 & 0  & 0  & 0 & 9  & 0    & 11 & 10;11& 0   & 9;10  \\ %
 0 & 0   & 0  & 0 & 0  & 0  & 0 & 0  & 11   & 0  & 11   & 0   & 0     \\ %
 0 & 0   & 0  & 0 & 0  & 0  & 0 & 0  & 10;11& 11 & 0    & 12  & 10;12 \\ %
 1 & 1;2 & 0  & 0 & 0  & 0  & 0 & 0  & 0    & 1  & 12   & 0   & 2;12  \\ %
 0 & 2;3 & 3;4& 0 & 4;6& 6;8& 0 & 8;9& 9;10 & 0  & 10;12& 2;12& 0     \\ %
\end{array}
\right]_{N_\mathrm{p} \times N_\mathrm{p}}
\end{equation}

The fill ratios of TN1 and NNT, defined as the fraction of all entries that are nonzero,
are $3 N_\mathrm{t}/(N_\mathrm{p} N_\mathrm{t}) = 3 / N_\mathrm{p}$ and $2(N_\mathrm{p} + N_\mathrm{t} - \chi)/(N_\mathrm{p} N_\mathrm{p})$,
respectively. Typically $N_\mathrm{p} \gg 1$ and $N_\mathrm{t} \gg 1$, so both matrices
have very low fill ratios. Such matrices are called sparse. MC-FEM-PIC stores them
in CSC format (Appendix~\ref{apdx:sparse_matrix}). Both matrices deliberately use
node numbers as column indices because column access is much faster in CSC format
(Appendix~\ref{apdx:sparse_matrix}).

With TN1, the three searches work as follows.
\begin{itemize}
\item \textbf{NS}. To find the neighbors of node $i$, first find all triangles containing
node $i$. Their indices are the row numbers of the nonzero entries in column $i$ of
TN1. All vertices of these triangles other than node $i$ are the required neighbors.
\item \textbf{SS}. To find edges incident on node $i$, select the edges of these triangles that contain node $i$.
\item \textbf{TS}. To find triangles sharing the edge with endpoints $i$ and $j$,
find all triangles containing one endpoint, say $i$, and retain those that also contain
vertex $j$.
\end{itemize}

With NNT, the searches work as follows.
\begin{itemize}
\item \textbf{NS}. The neighbors of node $i$ are the row indices of the nonzero entries in column $i$ of NNT.
\item \textbf{SS}. The edges incident on node $i$ connect node $i$ to each of its neighbors.
\item \textbf{TS}. To find triangles sharing the edge between $i$ and $j$, use the
endpoint indices $i$ and $j$. The nonzero entry in column $i$ and row $j$ of NNT gives
the triangle indices.
\end{itemize}

\subsubsection{Performance and optimization of the search algorithms}
\label{sec:srch_alg_profile}

Unstructured meshes readily adapt to the domain geometry and field source density.
Their only drawback for PIC is that interpolating particle charges onto mesh nodes
(or elements) is much slower than on structured meshes.

An important optimization of TN1 and NNT developed here exploits their use in PIC.
Charge interpolation, and hence the TN1 or NNT search, follows integration of the
particle equations of motion. After moving the particles, we store the indices of
their containing elements. At the next PIC iteration these elements serve as starting
points for the new searches. The smaller the displacement, the fewer mesh elements
the search must visit.

We benchmarked TN1 and NNT using the following procedure.
\begin{itemize}
\item Distribute $10^6$ particles uniformly at random in a square of side 2~cm.
\item Generate a mesh with a specified number of elements.
\item Construct the TN1 or NNT matrix for that mesh.
\item Starting from the first mesh element, find the index of the element containing each particle.
\item Move each particle a specified distance in a random direction from its initial position.
\item Measure the time required to locate all particles again.
\end{itemize}

\begin{figure}[ht]
  \centering
  \subfloat[]{
    \label{fig:tsrch_profile_tn1}
    \EnglishFigure{0.48\textwidth}{\includegraphics[width=500pt]{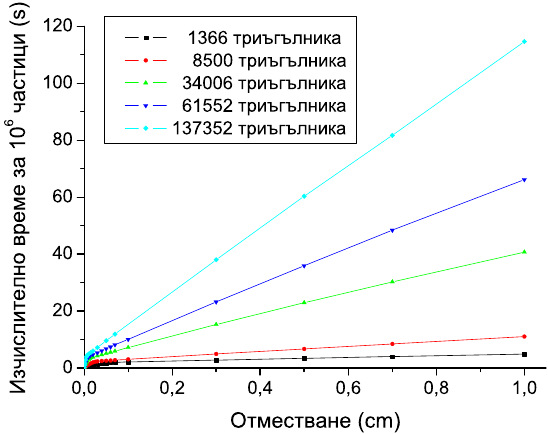}}{tsrch_profile_tn1}
  }
  \subfloat[]{
    \label{fig:tsrch_profile_low_tn1}
    \EnglishFigure{0.48\textwidth}{\includegraphics[width=500pt]{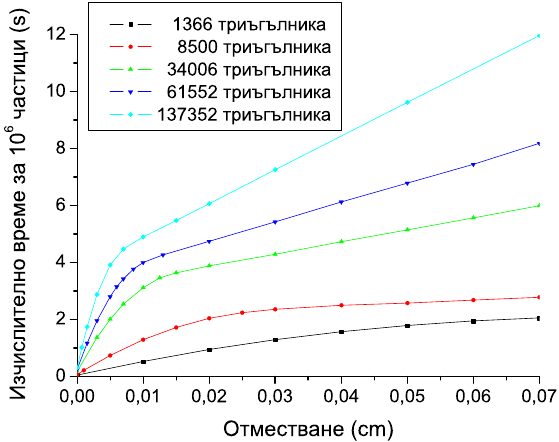}}{tsrch_profile_low_tn1}
  }
\caption{Performance profile of the TN1 algorithm.}
  \label{fig:tsrch_profile_tn1_common}
\end{figure}

\begin{figure}[ht]
  \centering
  \subfloat[]{
    \label{fig:tsrch_profile_nnt}
    \EnglishFigure{0.48\textwidth}{\includegraphics[width=500pt]{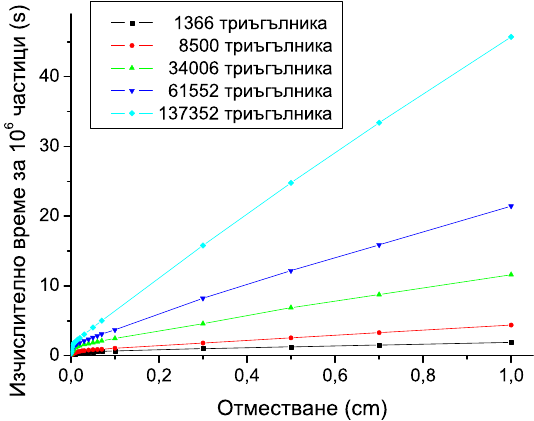}}{tsrch_profile_nnt}
  }
  \subfloat[]{
    \label{fig:tsrch_profile_low_nnt}
    \EnglishFigure{0.48\textwidth}{\includegraphics[width=500pt]{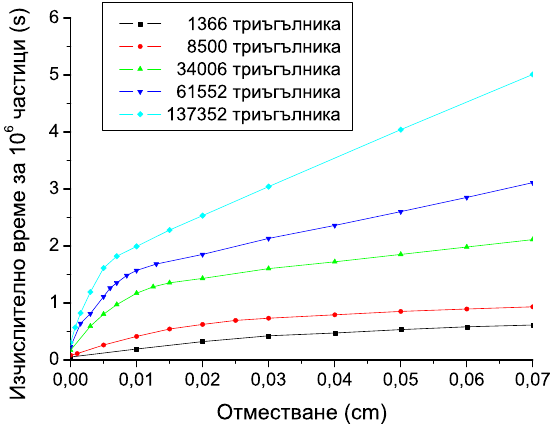}}{tsrch_profile_nnt_low}
  }
\caption{Performance profile of the NNT algorithm.}
  \label{fig:tsrch_profile_nnt_common}
\end{figure}

Figures~\ref{fig:tsrch_profile_tn1_common} and~\ref{fig:tsrch_profile_nnt_common}
show the time required to locate $10^6$ particles on an unstructured mesh as a function
of displacement for TN1 and NNT, respectively.

At small displacements (Figures~\ref{fig:tsrch_profile_low_tn1} and~\ref{fig:tsrch_profile_low_nnt}),
the slope of each performance curve changes. We call the displacement at this point
the characteristic displacement. Computing time varies linearly with displacement
both below and above this value, with a different slope in each range.

\begin{figure}[htp]
\centering
\EnglishFigure{24pc}{\includegraphics[width=500pt]{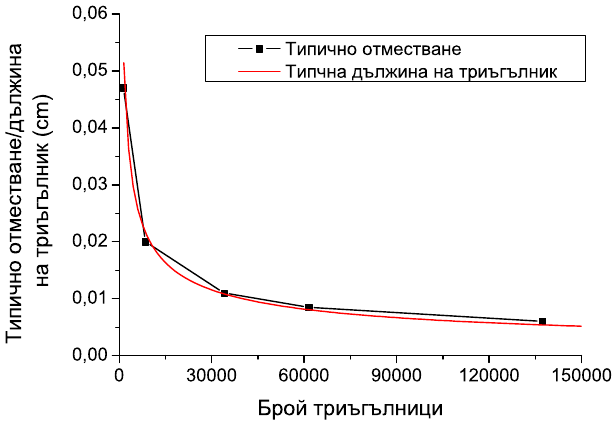}}{typical_displacement}
\caption{Characteristic displacement from the TN1 and NNT performance curves compared
with the characteristic triangle length.}
\label{fig:typical_displacement}
\end{figure}

We define the \textit{characteristic triangle length} as the square root of the mean
triangle area, $L=\sqrt{S/N}$. Figure~\ref{fig:typical_displacement} plots this length
and the characteristic displacement against the number of triangles. It shows that
the displacement at which algorithm performance changes sharply is related to the
characteristic triangle length.

The slope changes at the characteristic displacement because at small displacements
nearest-neighbor operations and tests for whether a triangle contains a particle predominate
over nearest-node searches.

\begin{figure}[htp]
\centering
\EnglishFigure{24pc}{\includegraphics[width=500pt]{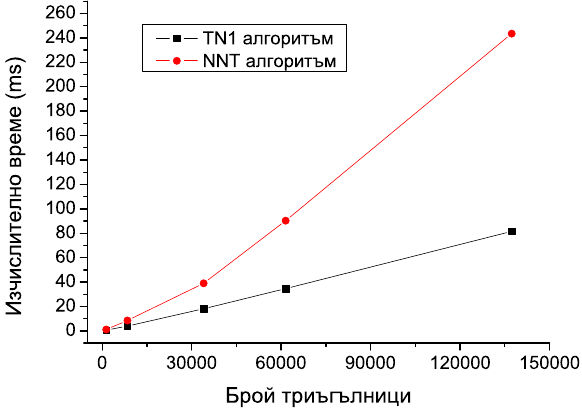}}{srch_struct_profile}
\caption{Time to construct TN1 and NNT as a function of the number of mesh elements.}
\label{fig:srch_struct_profile}
\end{figure}

Figures~\ref{fig:tsrch_profile_tn1_common}, \ref{fig:tsrch_profile_nnt_common} and~\ref{fig:srch_struct_profile}
show that, for displacements comparable to the characteristic triangle length, constructing
either matrix takes only a few thousandths of the time needed to locate $10^6$ particles.
Constructing TN1 takes about one third as long as constructing NNT (Figure~\ref{fig:srch_struct_profile}).
For displacements much smaller than the characteristic triangle length, this lower
construction cost can make TN1 faster overall.

The choice therefore depends on the simulation conditions, specifically the mean distance
traveled by particles before their charge is interpolated onto mesh nodes or elements.

\subsection{Solution of the electric field equations}
\label{ch:efield_integration}

When the currents during breakdown and the rate of change of the electromagnetic field
are negligible, the magnetic field generated by the discharge can also be neglected.
Maxwell's equations for magnetic flux density ($\mathbf B$) and electric displacement
($\mathbf D$) then reduce to Poisson's equation for the electric potential $\phi$.
Substitution of the definition of scalar potential ($\mathbf E = - \nabla \phi$) into
Gauss's law ($\nabla \cdot \mathbf D = \rho$) gives
\begin{equation}
\label{eq:poisson}
\nabla \cdot (\varepsilon \nabla \phi(\mathbf x,t )) 
 = \rho(\mathbf x, t)
\end{equation}
Here $\rho$ is the volume charge density and $\varepsilon$ is the permittivity of the medium.

The electrostatic boundary conditions follow from the integral form of Gauss's law.
Across a charged surface $S$ the normal component of electric displacement undergoes
a finite jump proportional to the surface charge density ($\sigma$),
\begin{equation}
\label{eq:pic_mc_bcond}
D^{''}_\mathrm{n} - D^{'}_\mathrm{n} = \frac{1}{\varepsilon_0} \sigma,
\end{equation}
where $D^{''}_\mathrm{n}$ and $D^{'}_\mathrm{n}$ are the projections of $\mathbf D$
onto $\hat{n}$ (the normal at a point on $S$) on the front and back of $S$, respectively.
The tangential components of the electrostatic field are continuous in space, so
\begin{equation}
D^{''}_\mathrm{t} - D^{'}_\mathrm{t} = 0.
\end{equation}

As discussed in Section~\ref{sec:unstructured_meshes}, MATLAB~7.0 discretizes the
spatial domain with an unstructured mesh. Its \verb=pde= toolbox uses this mesh to
solve Poisson's equation by the finite element method (Appendix~\ref{apdx:fem}). The
\verb=PIC= object (Figure~\ref{fig:class_diaram}) calls the MATLAB solver through
the Engine interface (Appendix~\ref{apdx:matlab_engine}) using the following C++ code.
{\small\begin{verbatim}
engEvalString(ep, "[u]=pfpoisson('pfb',p,e,t,pic,surf_pic,time);");.
\end{verbatim}
}
Before this call, the field sources \verb=pic= and \verb=surf_pic= are initialized
in the MATLAB workspace as described in Sections~\ref{sec:part_interpolation} and~\ref{sec:mc_pic_wall_interaction},
respectively. The vertex, edge and triangle matrices \verb=p=, \verb=e= and \verb=t=
are already in the workspace from mesh generation.

The function \verb=pfpoisson= returns the electric potential \verb=u= as a vector
in the MATLAB workspace with one entry per mesh node. In MATLAB notation, \verb=u(i)=
is the potential at node \verb=i=.

\subsection{Interpolation of fields to particle positions}

As discussed in Section~\ref{sec:part_interpolation}, using the same interpolation
order for charge density and fields prevents spurious self-acceleration. MC-FEM-PIC
uses zeroth-order interpolation both for depositing charge in cells and for evaluating
fields at particle positions. Each particle experiences the field at the center of
its cell.

The \verb=ElectricFields= and \verb=PIC= objects perform this interpolation using the following code.
{\small\begin{verbatim}
engEvalString(ep, "[Ex,Ey] = pdegrad(p,t,u);");
engEvalString(ep, "Ex = -Ex; Ey = -Ey;");
mxArray* Ex_arr = engGetVariable(ep,"Ex");
mxArray* Ey_arr = engGetVariable(ep,"Ey");
double* Ex = mxGetPr(Ex_arr); 
double* Ey = mxGetPr(Ey_arr);.
\end{verbatim}
}
Here \verb=p= and \verb=t= are the node and triangle matrices, and \verb=u= is the
computed potential. All three are in the MATLAB workspace. The standard MATLAB \verb=pde=
toolbox function \verb=pdegrad= returns the gradient of \verb=u= at each triangle
center. The resulting electric field components are also stored in the workspace.
The C++ code obtains pointers \verb=Ex= and \verb=Ey= to these components. Treating
the pointers as one-dimensional arrays gives direct access to the field components
in triangle \verb=i=.
{\small\begin{verbatim}
double Ex_i = Ex[i-1];
double Ey_i = Ey[i-1];.
\end{verbatim}
}

\subsection{Mesh adaptation}
\label{sec:adaptive_mesh}

An adaptive mesh is crucial to the numerical stability of PIC. One contribution of
this work is a new approach to the PIC stability problem that combines two established
methods, PIC and FEM.

\begin{figure}[htp]
\centering
\EnglishFigure{34pc}{\includegraphics[width=500pt]{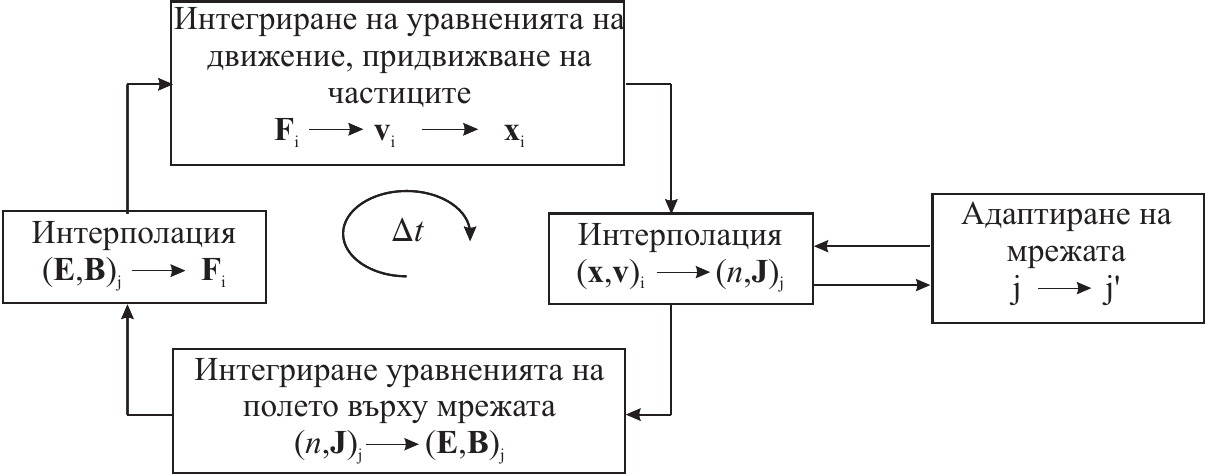}}{mesh_refinement}
\caption{Extended PIC flowchart including the mesh refinement module.}
\label{fig:mesh_refinement}
\end{figure}

MC-FEM-PIC adapts the mesh during charge interpolation onto mesh nodes (cells), as
shown in Figure~\ref{fig:mesh_refinement}. This extends the standard PIC scheme in
Figure~\ref{fig:pic}.

Several mesh adaptation algorithms are possible. The most general requires refinement
and coarsening procedures, criteria for selecting elements for each operation and
procedures for improving mesh quality.\footnote{Mesh quality depends on the quality
of the triangular elements. The quality of a triangle is defined by $q=4\sqrt{3}a/(h_1^2+h_2^2+h_3^2)$,
where $a$ is its area and $h_1, h_2$ and $h_3$ are its side lengths. Quality is acceptable
if $q>0.6$. We have $q=1$ when $h_1=h_2=h_3$.} The discretization error in a finite
element solution of a partial differential equation depends on mesh quality. Refinement
and coarsening should therefore degrade it as little as possible.

We implemented a simpler, albeit slower, algorithm that minimizes degradation of mesh
quality. It uses only mesh initialization and refinement according to specified adaptation
criteria.

The algorithm proceeds as follows.
\begin{enumerate}
\item Initialize a coarse mesh.
\item\label{enum:ref_second_step} Select for refinement all triangles containing more
than a preset number of particles.
\item If no element meets this criterion, stop.
\item Bisect every edge of the selected triangles (\textit{regular refinement}) or
only their longest edges (\textit{longest-edge refinement}).
\item Bisect the longest edge of each triangle with a refined edge.
\item Repeat the preceding step until no further edges require bisection.
\item Insert new nodes on all bisected edges and replace each subdivided entry of
matrix \verb=e= with two new entries.
\item Form the new triangles. If all three edges are bisected, join their midpoints.
If two edges are bisected, join the midpoint of the longest edge to the opposite vertex
and to the other midpoint. If only the longest edge is bisected, join its midpoint
to the opposite vertex.
\item Stop if the number of refinement cycles exceeds a preset limit.
\item Otherwise, return to step~\ref{enum:ref_second_step}.
\end{enumerate}

\section{The Monte Carlo method}
\label{sec:mc}

The PIC method solves the equations of motion of particles in an applied electromagnetic
field. It accounts for their mutual interactions through the mean field generated
by their charges. PIC alone thus gives a useful microscopic description when no particles
outside the system are present. In a weakly ionized plasma, the kinetics must also
account for interactions with the neutral buffer gas. MC-FEM-PIC treats these interactions
by the Monte Carlo method.

\subsubsection{Historical background}

No universally accepted definition of Monte Carlo methods exists. Broadly, they are
numerical methods for solving mathematical problems by simulating random variables.\footnote{Most
people readily accept the existence of random variables because everyday experience
gives them some notion of chance. Philosophers ask whether random phenomena exist
objectively or whether apparent randomness reflects our inability to identify the
causes of a phenomenon and describe the relationships and conditions leading to each
possible outcome. Most philosophers and mathematicians accept that random variables
exist objectively. Even deterministic events are often treated as random when the
relationships between their determining conditions are so complex or obscure that
tracing them is practically impossible or yields unusable results.} Monte Carlo methods
can solve mathematical problems of any kind~\cite{Sobol1973}, including those with
no intrinsic probabilistic origin. The name comes from Monte Carlo in the Principality
of Monaco, famous for casinos that use one of the simplest random number generators,
the roulette wheel.

The birth of the method is conventionally dated to 1949, when the first paper entitled
“The Monte Carlo Method” appeared~\cite{metropolis1949}. Its origins are usually associated
with J.~von Neumann, S.~Ulam, N.~Metropolis, Kahn and E.~Fermi, all of whom worked
at Los Alamos, USA, in the 1940s. The method itself was known much earlier. Rapid
advances in computing fostered its development. Monte Carlo algorithms are relatively
easy to program and can solve many problems beyond the reach of classical numerical
methods. As computers continue to develop, we expect the method and its range of applications
to expand.

\subsubsection{Principle of the method}

A key strategy is to reduce the problem to evaluating the expectation of a suitably
chosen random variable. To estimate a scalar $a$, for example, we construct a random
variable $\xi$ such that $\langle \xi \rangle=a$. We then generate $N$ independent
values $\xi_1,...,\xi_N$ and estimate $a$ by

\begin{equation}
a=(1/N)(\xi_1+\cdots+\xi_N).
\end{equation}

Infinitely many random variables $\xi$ satisfy $\langle \xi \rangle = a$. Monte Carlo
theory therefore addresses two questions.

\begin{enumerate}
\item How should one choose $\xi$ for a given problem?
\item How can one generate values of $\xi_1+\xi_2+\cdots$ for an arbitrary random variable?
\end{enumerate}

A distinct class of Monte Carlo methods reproduces the full model of the process under
study. These are known as physical or simulation methods.

\subsubsection{Application to the present model}

\begin{figure}[htp]
\centering
\EnglishFigure{32pc}{\includegraphics[width=550pt]{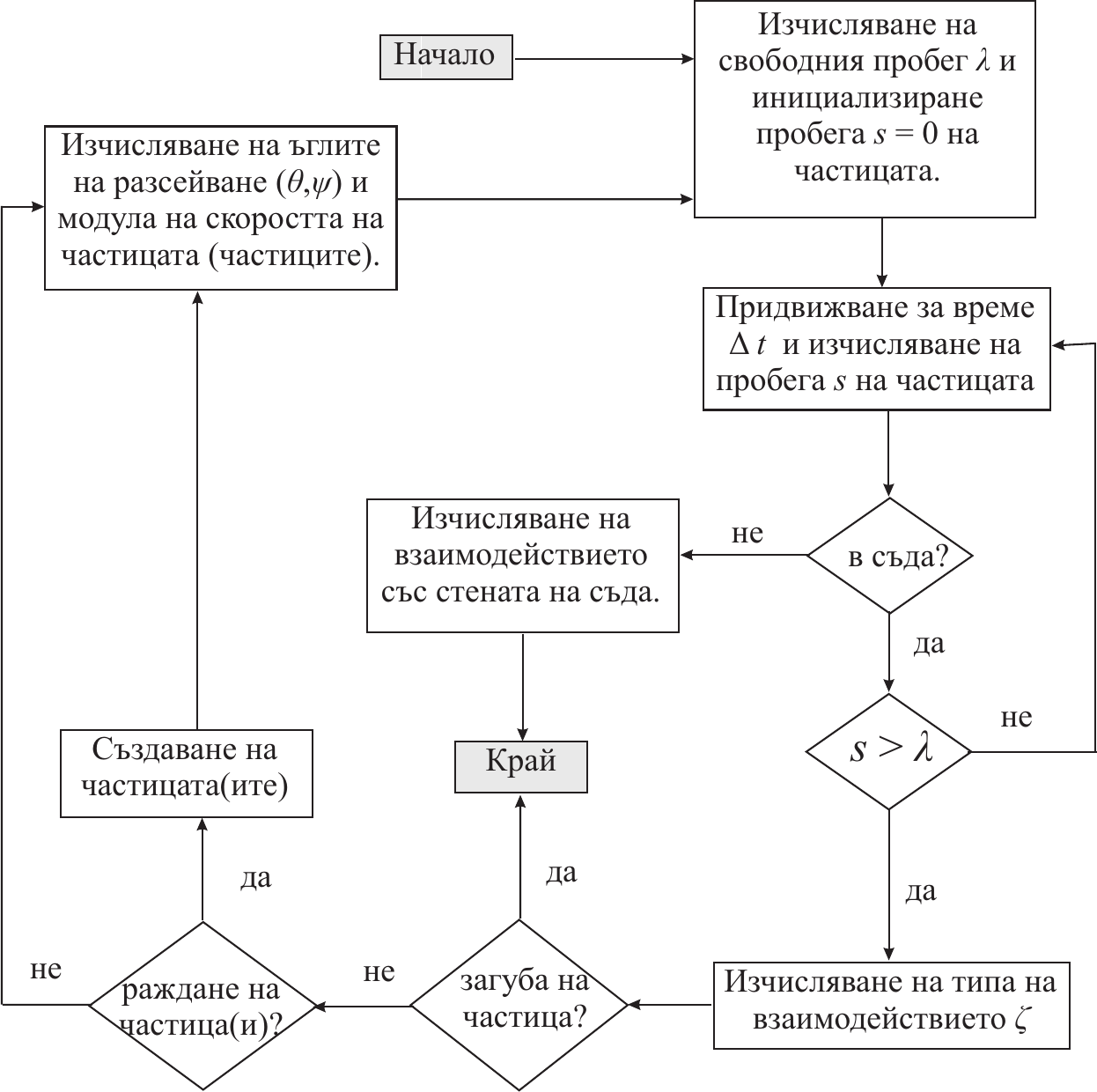}}{mc-algorithm}
\caption{Monte Carlo algorithm for the motion of a particle and its interactions with buffer gas particles.}
\label{fig:mc_algorithm}
\end{figure}

Direct Monte Carlo simulation provides a natural description of microscopic interactions
between moving particles and the buffer gas. We sample three random variables.
\begin{itemize}
\item The free path of a particle.
\item The type of interaction with a buffer gas particle at the end of the free path.
\item The change in the velocity vector following the interaction.
\end{itemize}
We use these variables to simulate interactions with the buffer gas according to the
scheme in Figure~\ref{fig:mc_algorithm}.

Combining PIC and Monte Carlo gives a microscopic description of a system of plasma
particles interacting with external fields, the fields induced by their own charge
and the background gas. This self-consistent model describes charged particle kinetics
with relatively few assumptions, concerning the cross sections for interactions with
neutral atoms or molecules and the applied fields. The following sections describe
how MC-FEM-PIC models the random variables listed above.

\subsection{Scattering cross section}
\label{sec:diff_cross_section}

In plasma physics the differential scattering cross section describes quantitatively
how a particle interacts with other plasma particles~\cite{McDaniel1964}. It is closely
related to the distribution functions of the random variables used in the Monte Carlo
model.

\begin{figure}[htp]
\centering
\includegraphics[width=18pc]{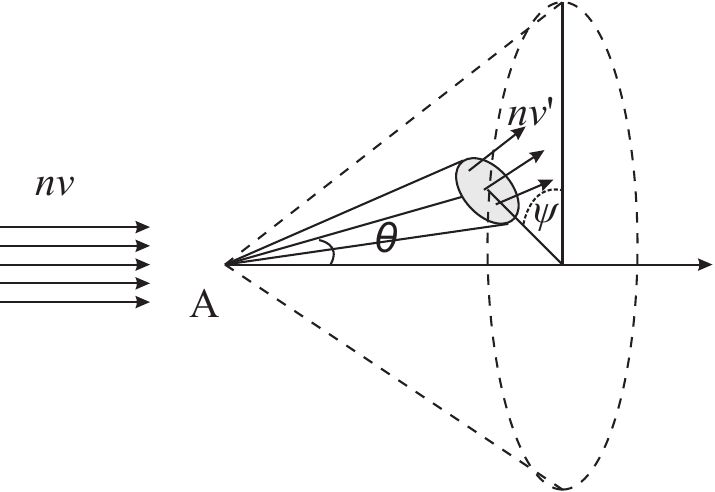}
\caption{Scattering of a particle beam by a target.}
\label{fig:scattering}
\end{figure}

Consider a beam of particles of velocity $v$ and density $n$ incident on a scattering
center A (Figure~\ref{fig:scattering}). We seek the mean number $\mathrm{d}N'$ of
particles scattered per unit time into an infinitesimal solid angle $\mathrm{d}\Omega$
about the direction specified by angles $\theta$ and $\psi$, i.e., into $\mathrm{d}\Omega=\sin \theta \mathrm{d} \theta \mathrm{d} \psi$
(Figure~\ref{fig:scattering}).

The scattering probability is proportional to $\mathrm{d} \Omega$. The number of scattered
particles is also proportional to the incident flux density, the number crossing a
unit area per unit time. Thus the number scattered per unit time into solid angle
$\mathrm{d} \Omega$ is
\begin{equation}
\label{eq:diff_cross_section_def}
\mathrm{d} N' = \frac{\mathrm{d} \sigma}{\mathrm{d} \Omega} n v \mathrm{d} 
\Omega.
\end{equation}
The proportionality factor $\mathrm{d} \sigma / \mathrm{d} \Omega$ has dimensions
of area and characterizes the probability of scattering an incident particle in a
specified direction. It is called the differential scattering cross section.

By definition, the \textit{differential scattering cross section} is the mean number
of particles scattered per unit time into solid angle $\mathrm{d} \Omega$ per unit
incident flux density.

The name reflects the physical meaning of $\mathrm{d} \sigma / \mathrm{d} \Omega$.
According to~\eqref{eq:diff_cross_section_def}, $(\mathrm{d} \sigma / \mathrm{d} \Omega) \mathrm{d} \Omega$
gives the area of a surface element perpendicular to the incident beam. A particle
striking this element is scattered into solid angle $\mathrm{d} \Omega$, with $\mathrm{d}s = (\mathrm{d} \sigma / \mathrm{d} \Omega) \mathrm{d} \Omega = (\mathrm{d} \sigma / \mathrm{d} \Omega) \sin \theta \mathrm{d} \theta \mathrm{d} \psi$.
This definition closely follows the experimental methods used to measure differential
cross sections in atomic physics. The quantity $\mathrm{d} \sigma / \mathrm{d} \Omega$
depends on the atomic composition of the target and incident beam, the incident energy
$\varepsilon$ and the scattering solid angle $\Omega$.

Integrating the differential cross section over all solid angles gives the \textit{integral
scattering cross section},
\begin{equation}
\label{eq:total_cross_section}
\sigma(\varepsilon) = \int_{4 \pi} \frac{\mathrm{d}\sigma}{\mathrm{d} \Omega}
(\varepsilon, \Omega) \mathrm{d}\Omega 
= \int_{0}^{\pi} \mathrm{d}\psi \int_{0}^{2 \pi} \frac{\mathrm{d}\sigma}
{\mathrm{d} \Omega} (\varepsilon, \theta, \psi) \sin \theta \mathrm{d}\theta,
\end{equation}
which represents the effective area presented by the target perpendicular to the incident beam.

The \verb=CrossSections= object in MC-FEM-PIC contains a database of integral cross
sections and selected differential cross sections.

\subsubsection{Transformation from the center-of-mass frame to the laboratory frame}

The scattering angle $\theta$ in the center-of-mass (CM) frame differs from the angle
$\theta_0$ in the laboratory frame. The relation between them is~\cite{Delcroix1965}
\begin{equation}
I(\varepsilon, \theta_0) \sin \theta_0 \mathrm{d} \theta_0 = 
I(\varepsilon, \theta) \sin \theta \mathrm{d} \theta.
\end{equation}

The differential cross sections used here are given in the CM frame. Since collisions
are also simulated in this frame, we do not use the above transformation.

\subsection{Modeling the free path}
\label{sec:modeling_free_flight}

Consider a particle moving along the $Ox$ axis from position $x=0$. Its free path
is the distance traveled before colliding with a buffer gas particle. We denote this
random variable by $\xi$ and seek its distribution function $F_{\xi}(x)=P\left\{\xi < x\right\}$.

\begin{figure}[htp]
\centering
\includegraphics[width=12pc]{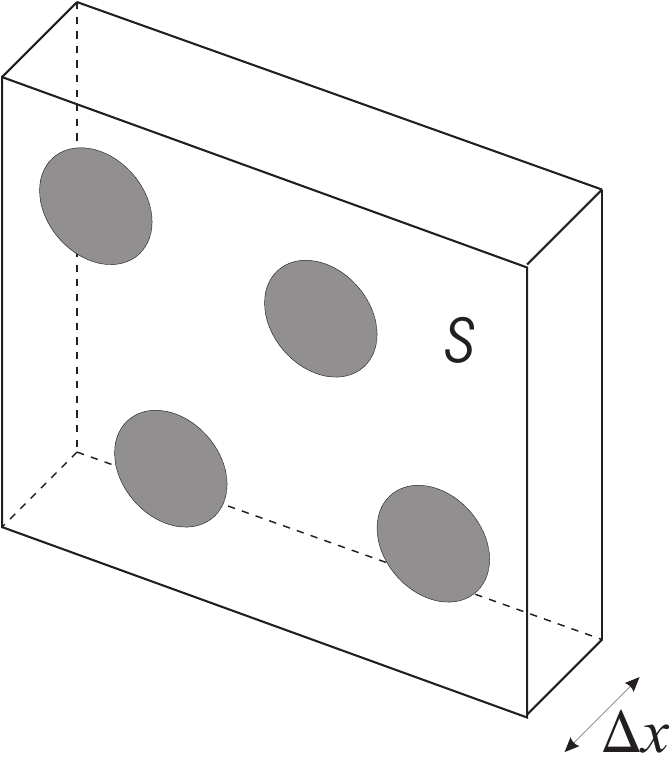}
\caption{Volume element containing buffer gas particles. Dark circles represent the
effective areas occupied by the particles.}
\label{fig:cross_section}
\end{figure}

First consider the probability $\Delta W$ that the particle undergoes its first interaction
in the interval $(x,x+\Delta x)$. To relate this probability to the integral scattering
cross section $\sigma$, consider the small rectangular volume in Figure~\ref{fig:cross_section}.

The face perpendicular to the velocity has area $S$ and the volume element has length
$\Delta x$. For a buffer gas number density $n$, the volume contains $n S \Delta x$
particles on average. With a scattering cross section $\sigma$, the total area available
for collisions with any gas particle in this volume is $\sigma n S \Delta x$. We take
the length sufficiently small that overlap of the projected areas is negligible. The
collision probability $\Delta W$ is then the ratio of the total effective area to
the area of the entrance face,
\begin{equation}
\label{eq:delta_W}
\Delta W = \frac{\sigma n S \Delta x}{S} = n \sigma 
\Delta x.
\end{equation}

To relate $F_{\xi}(x)$ to $\Delta W$, consider a particle traveling a distance $x$
without a collision and then colliding in the interval $(x,x+\Delta x)$. These events
are independent, so their joint probability is the product of $1-F_{\xi}(x)$ and $\Delta W$.
By definition of the free path distribution function, the same probability is $F_{\xi}(x+\Delta x) - F_{\xi}(x)$.
Hence
\begin{equation}
F_{\xi}(x+\Delta x) - F_{\xi}(x) = [1 - F_{\xi}(x)] \Delta W = [1-F_{\xi}(x)] 
n \sigma \Delta x.
\end{equation}
Dividing by $\Delta x$ and taking the limit $\Delta x \longrightarrow 0$ gives the differential equation
\begin{equation}
\frac{\mathrm{d} F_{\xi}} {\mathrm{d}x} = [1 - F_{\xi}(x)] n \sigma.
\end{equation}
Solving with the initial condition $F_{\xi}(0)=0$ yields
\begin{equation}
F_{\xi}(x) = 1 - \exp \left\{- \int_0^x n \sigma \mathrm{d}s \right\}.
\end{equation}
This is the required distribution function of $\xi$. In general the number density
$n$ depends on position, and the integral $I(x)=\int_0^x n \sigma \mathrm{d}s$ is
the \textit{optical length} of the interval $(0,x)$. Here we assume constant buffer
gas density and a cross section $\sigma$ that remains unchanged during each free flight.
Thus $F_{\xi}(x)=1-\mathrm{e}^{-n \sigma x}$. The \textit{mean free path} follows
immediately as $\langle \xi \rangle = 1 / (n \sigma)$.

The inverse transform method (Appendix~\ref{apdx:rand_sampling}) gives an explicit formula for sampling $\xi$,
\begin{equation}
\label{eq:calc_xi}
\xi = - [1/(n \sigma)] \mathrm{ln} \gamma,
\end{equation}
where $\gamma$ is uniformly distributed over $[0,1]$.

Equation~\eqref{eq:calc_xi} generalizes readily to a buffer gas containing $N_\mathrm{g}$ species,
\begin{equation}
\label{eq:calc_xi_common}
\xi = - \left[\left(\sum_{k=1}^{N_\mathrm{g}} n_k \sigma_k\right)^{-1}\right] \mathrm{ln} \gamma.
\end{equation}

MC-FEM-PIC uses the uniform random number generator \verb=ran1= (Section~7.1 of~\cite{NR2002}).
The \verb=move= method of the \verb=Particle= object samples free paths from~\eqref{eq:calc_xi_common}
(Figure~\ref{fig:class_diaram}).

\subsection{Sampling the interaction type}

At the end of its free path the particle collides with a buffer gas particle. Several
interactions are possible. As discussed at the end of Section~\ref{sec:mc}, we represent
the interaction type by a random variable $\zeta$. We index the interactions by $k$,
with $k = 1 \dots N_\mathrm{c}$, where $N_\mathrm{c}$ is their number. Thus $\zeta$
is discrete, with possible values $\left\{1, 2, \dots, N_\mathrm{c}\right\}$ and probability
distribution \{$P(\zeta=1), P(\zeta=2), \dots P(\zeta=N_x)$\}. Here $P(\zeta = k)$
is the probability that the collision at the end of the free path is of type $k$.
The integral cross section for interaction $k$ is called its partial cross section.
The sum of all partial cross sections, the integral cross section for any interaction,
is the total cross section. The probability $P(\zeta = k)$ equals the partial cross
section for type $k$ divided by the total cross section. Indeed, following the derivation
of~\eqref{eq:delta_W} with the partial cross section $\sigma_k$ in place of the integral
cross section gives the probability of a collision of type $k$ as
\begin{equation}
\Delta W_k = n \sigma_k \Delta x.
\end{equation}
Thus the probability that the collision at the end of the free path is of type $k$ among all possible types is
\begin{equation}
\frac{\Delta W_k} {\Delta W} = \frac{n \sigma_k \Delta x} {n \sigma \Delta x}
= \frac{\sigma_k}{\sigma}.
\end{equation}
Finally, we can write
\begin{equation}
P(\zeta=k) = \frac{\sigma_k}{\sigma}.
\end{equation}
From the probability distribution of $\zeta$ we obtain its cumulative distribution
function $F_\zeta(x)=P(\zeta<x)$. Since $\zeta$ is discrete,
\begin{equation}
\label{eq:zeta_distribution}
F_\zeta(x) = \left\{
  \begin{aligned}
    & 0,         & x < 1; \\ 
    & P(\zeta=1)=\sigma_1, & 1 \leqslant x < 2; \\
    &............................... \\
    & \sum_{j=1}^{k} P(\zeta=j)=\sum_{j=1}^{k} \sigma_j, & k \leqslant x < k+1; \\
    &............................... \\
    & \sum_{j=1}^{N_\mathrm{c}} P(\zeta=j) = \sum_{j=1}^{N_\mathrm{c}} \sigma_j = 1, & N_\mathrm{c}-1 \leqslant x < N_\mathrm{c}; \\	
  \end{aligned} \right..
\end{equation}

We sample $\zeta$ from distribution~\eqref{eq:zeta_distribution} using uniform random
numbers $\gamma$ and the rejection method (Appendix~\ref{apdx:rand_sampling}). We
find the reaction index $k$ for which
\begin{equation}
\label{eq:reaction_selection}
k: \sum_{j=1}^{k} \sigma_j \leqslant \gamma < \sum_{j=1}^{k+1} \sigma_j.
\end{equation}
The interval is unique because $F_\zeta(x)$ is monotonically nondecreasing.

The \verb=moveChargedPart= method of the \verb=Particle= object implements the sampling
step at the end of the free path using~\eqref{eq:reaction_selection} (Figure~\ref{fig:class_diaram}).

\subsection{Modeling the change in velocity in a collision}

At the end of its free path the particle undergoes an interaction that changes its
velocity while its position remains fixed. For elastic and inelastic collisions, except
ionization, the reaction uniquely determines the change in incident particle speed.
For every collision type the change in direction is random, with a distribution determined
by the differential scattering cross sections.

\subsubsection{Speed after an elastic collision}

An elastic collision conserves the particle's kinetic energy in the collision frame,
so its speed remains unchanged.

\subsubsection{Speed after an inelastic collision}

Conservation of energy relates the kinetic energies before ($\varepsilon_\mathrm{i}$)
and after ($\varepsilon_\mathrm{s}$) an inelastic collision by $\varepsilon_\mathrm{i} = \varepsilon_\mathrm{s} + \Delta \varepsilon$.
Here $\Delta \varepsilon$ is the energy lost ($\Delta \varepsilon > 0$) in inelastic
scattering or gained ($\Delta \varepsilon < 0$) in superelastic scattering. The speed
after the collision is
\begin{equation}
|\vec {v_\mathrm{s}}| = \sqrt{\frac{\varepsilon_\mathrm{i}+\Delta \varepsilon}{\varepsilon_\mathrm{i}}} |\vec{v_\mathrm{i}}|.
\end{equation}

\subsubsection{Speed after single ionization}
\label{sec:mc_pic_scattering_model}

An exact treatment of ionization requires the triply differential cross section. As
discussed below, the lack of such data leads us to determine how the electrons share
the energy from the differential ionization cross section $\mathrm{d} \sigma (\varepsilon_\mathrm{s}, \varepsilon)/\mathrm{d} \varepsilon_\mathrm{s}$
and then approximate the scattering and ejection angles. We sample the scattered electron
energy $\varepsilon_\mathrm{s}$. Conservation of energy gives the ejected electron
energy $\varepsilon_\mathrm{e}$ through $\varepsilon_\mathrm{e}=\varepsilon-I-\varepsilon_\mathrm{s}$,
where $\varepsilon$ is the incident electron energy and $I$ the ionization threshold.

A widely used empirical expression for the differential ionization cross section is due to Opal~\cite{opal1971},
\begin{equation}
\label{eq:opal}
\frac{\mathrm{d} \sigma}{\mathrm{d} \varepsilon_\mathrm{s}} (\varepsilon_\mathrm{s}, \varepsilon)=
\frac{C(\varepsilon)}{1+(\varepsilon_\mathrm{s}/\bar{E})^{2.1}},
\end{equation}
where
\begin{equation}
C(\varepsilon)=\frac{\sigma_\mathrm{i}(\varepsilon)}{\bar{E}\arctan[(\varepsilon-I)/2\bar{E})]}.
\end{equation}
Here $\bar{E}$ is a gas-specific constant tabulated in~\cite{opal1971}, and $\sigma_\mathrm{i} (\varepsilon)$
is the integral ionization cross section.

The distribution function of $\varepsilon_\mathrm{s}$ is $F_{\varepsilon_\mathrm{s}}(x)=P(\varepsilon_\mathrm{s}<x)$,
the probability that the ejected electron energy is less than $x$. Using~\eqref{eq:opal},
we obtain
\begin{equation}
F_{\varepsilon_\mathrm{s}}(x)=P(\varepsilon_\mathrm{s}<x)=
\frac{1}{\sigma_\mathrm{i}(\varepsilon)}\int_0^x \frac{C(\varepsilon)}
{1+(\varepsilon_\mathrm{s}/\bar{E})^{2.1}} \, \mathrm{d} \varepsilon_\mathrm{s}
\approx \frac{\arctan (x / \bar{E})} {\arctan[(\varepsilon-I)/2\bar{E})]}.
\end{equation}
This is the same approximation used in~\cite{opal1971} to calculate the normalization factor $C(\varepsilon)$.

The inverse transform method gives an explicit formula for $\varepsilon_\mathrm{s}$,
\begin{equation}
\varepsilon_\mathrm{s}=\bar{E} \tan \left\{ \gamma \arctan [(\varepsilon-I)/2\bar{E})] \right\}.
\end{equation}
where $\gamma$ is a uniform random number in $[0,1)$. The scattered and ejected electron
speeds follow directly from their energies.

\subsubsection{Sampling the scattering angle in a collision}

\begin{figure}[htp]
\centering
\includegraphics[width=14pc]{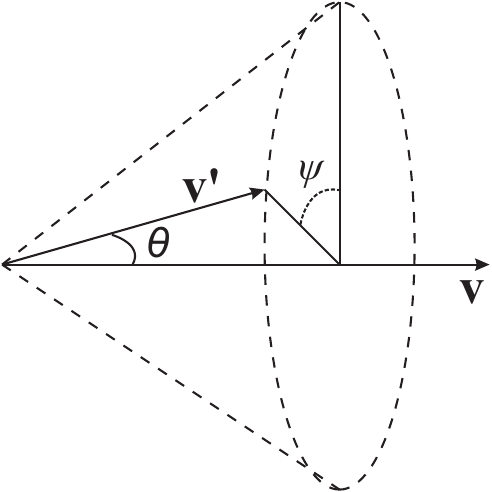}
\caption{Change in the velocity vector of a particle scattered by a target.}
\label{fig:velocity_change}
\end{figure}

The multidimensional random variable sampled in a collision is the scattering solid
angle $\Omega$, specified by $\theta$ and $\psi$ (Figure~\ref{fig:velocity_change}).

Here $\psi$ is the azimuthal angle through which the collision plane rotates relative
to a fixed plane containing the incident velocity vector. The angle $\theta$ is the
scattering angle in the collision plane.

The joint distribution function is $F_{\theta,\psi}(x,y)=P(\theta<x, \psi<y)$, where
$P(\theta<x, \psi<y)$ is the probability that scattering angles $\theta$ and $\psi$
are smaller than $x$ and $y$, respectively. By definition of the differential scattering
cross section (Section~\ref{sec:diff_cross_section}), the total number of particles
scattered into the interval $(\theta<x, \psi<y)$ per unit time is $\int_{\theta=0}^{x} \int_{\psi=0}^{y} (\mathrm{d}\sigma / \mathrm{d}\Omega) sin \theta \mathrm{d}\theta \mathrm{d}\psi$.
Hence
\begin{equation}
F_{\theta,\psi}(x,y)=P(\theta<x, \psi<y) = \frac
{\int_{\theta=0}^{x} 
 \int_{\psi=0}^{y} \frac{\mathrm{d}\sigma}{ \mathrm{d}\Omega}
 \sin \theta \mathrm{d}\theta \mathrm{d}\psi
}
{\int_{\theta=0}^{\pi} 
 \int_{\psi=0}^{2 \pi} \frac{\mathrm{d}\sigma}{ \mathrm{d}\Omega}
 \sin \theta \mathrm{d}\theta \mathrm{d}\psi
}.
\end{equation}
By~\eqref{eq:total_cross_section} the denominator equals the integral scattering cross
section. The joint distribution function of $\theta$ and $\psi$ therefore becomes
\begin{equation}
F_{\theta,\psi}(x,y)=
\frac{1}{\sigma (\varepsilon)}
\int_{\theta=0}^{x} 
 \int_{\psi=0}^{y} \frac{\mathrm{d}\sigma}{ \mathrm{d}\Omega} 
 (\varepsilon, \theta, \psi) \sin \theta \mathrm{d}\theta \mathrm{d}\psi.
\end{equation}
In general $F_{\theta,\psi}(x,y)$ is complicated, making $\theta$ and $\psi$ difficult
to sample. Here we consider only central forces, for which the azimuthal angle $\psi$
is isotropically distributed, so $\mathrm{d}\sigma / \mathrm{d}\Omega$ is independent
of $\psi$. Then
\begin{equation}
F_{\theta,\psi}(x,y)=
\frac{1}{\sigma (\varepsilon)}
\int_{\psi=0}^{y} \mathrm{d}\psi 
 \int_{\psi=0}^{x} \frac{\mathrm{d}\sigma}{ \mathrm{d}\Omega} 
 (\varepsilon, \theta) \sin \theta \mathrm{d}\theta.
\end{equation}
The last expression factors into probabilities $P(\theta<x)$ and $P(\psi<y)$, giving
$F_{\theta,\psi} (x,y )= P(\theta<x) P(\psi<y)$ or, equivalently, $F_{\theta, \psi} (x,y) = F_{\theta}(x) F_{\psi}(y)$.
Thus $\psi$ and $\theta$ are independent. With the normalization conditions $F_{\psi}(2 \pi) = 1$
and $F_{\theta}(\pi) = 1$, their respective distribution functions are
\begin{equation}
\label{eq:psi_distribution}
F_{\psi}(y)= \frac{1}{2 \pi}\int_{\psi=0}^{y} \mathrm{d}\psi = \frac{y}{2 \pi}
\end{equation}
\begin{equation}
\label{eq:chi_distribution}
F_{\theta}(x)=
\frac{2 \pi}{\sigma (\varepsilon)}
 \int_{\theta=0}^{x} \frac{\mathrm{d}\sigma}{ \mathrm{d}\Omega} 
 (\varepsilon, \theta) \sin \theta \mathrm{d}\theta.
\end{equation}

The inverse transform method (Appendix~\ref{apdx:rand_sampling}) gives an explicit expression for $\psi$,
\begin{equation}
\label{eq:calc_psi}
\psi = 2 \pi \gamma,
\end{equation}
where $\gamma$ is uniformly distributed over $[0,1)$.

It is convenient to introduce a differential scattering cross section normalized to unity,
\begin{equation}
I(\varepsilon,\theta)=\frac{1}{\sigma(\varepsilon)}\frac{\mathrm{d}\sigma}
{\mathrm{d}\Omega},
\end{equation}
which we also call the angular differential scattering cross section. Equation~\eqref{eq:chi_distribution}
then becomes
\begin{equation}
\label{eq:chi_distribution1}
F_{\theta}(x)=
2 \pi \int_{\theta=0}^{x} I(\varepsilon, \theta) \sin \theta \mathrm{d}\theta.
\end{equation}
Sampling the scattering angle from~\eqref{eq:chi_distribution1} remains difficult.
The general procedure is to choose a random variable transformation (Appendix~\ref{apdx:rand_sampling})
suited to the form of the differential cross section $I(\varepsilon,\theta)$. Several
approximations to $I(\varepsilon,\theta)$ permit inverse transform sampling of $\theta$.
Table~\ref{tab:scattering_aproximation} lists these approximations and the corresponding
expressions for $\theta$.

\begin{table}[ht]
\caption{\label{tab:scattering_aproximation}Approximations to the differential scattering
cross section and corresponding expressions for sampling the scattering angle $\theta$.}
\begin{center}
\footnotesize\renewcommand{\arraystretch}{2.4}\begin{tabular}{@{}l c c c@{}}
\hline
Approximation
&$\displaystyle I(\varepsilon, \theta)$
&$\displaystyle \theta(\gamma)$
&Reference
\\
\hline
Isotropic
&$\displaystyle \frac{1}{4 \pi}$
&$\displaystyle \arccos (1-2 \gamma)$
&--
\\
Born
&$\displaystyle \frac{\eta (\eta+1)}{\pi(2\eta+1-\cos(\theta)^2)}, \eta=\frac{10.9 Z^{2/3}}{\varepsilon}$
&$\displaystyle \arccos \left( \frac{\eta+1-(2\eta+1)\gamma}{\eta+1-\gamma} \right)$
&\cite{Mott1965}
\\
Surendra
&$\displaystyle \frac{\varepsilon}{4\pi(1+\varepsilon \sin^2(\theta/2)) \ln(1+\varepsilon)}$
&$\displaystyle \arccos \left( \frac{2+\varepsilon-2(1+\varepsilon^\gamma)}{\varepsilon}\right)$
&\cite{Surendra1990}
\\
Okhrimovskyy
&$\displaystyle \frac{1+8\eta}{4 \pi (1+4\eta-4\eta \cos \theta)^2}, \eta=\frac{\varepsilon}{27.21 eV}$
&$\displaystyle \arccos \left( 1-\frac{2\gamma}{1+8\eta(1-\gamma)} \right)$
&\cite{Okhrimovskyy2002}
\\
Kushner
&$\displaystyle \frac{\eta+2}{8\pi}\cos^\eta \frac{\theta}{2}, \eta=\eta(\varepsilon)$
&$\displaystyle 2 \arccos \left( (1-\gamma)^{\frac{1}{\eta+2}}\right)$
&\cite{kinder2001}
\\
\hline
\end{tabular}
\end{center}
\end{table}

\subsubsection{Sampling scattering angles in single ionization}

So far we have considered binary interactions that leave two particles after the collision.
Three outgoing particles, as in single ionization, complicate the description. In
general we sample
\begin{itemize}
\item the solid angle $\Omega^\mathrm{a}= (\theta^\mathrm{a},\psi^\mathrm{a})$ through
which the incident electron scatters,
\item the solid angle $\Omega^\mathrm{b}= (\theta^\mathrm{b},\psi^\mathrm{b})$ into
which the ejected electron emerges, and
\item the scattered electron energy $\varepsilon_\mathrm{s}^\mathrm{a}$ (the ejected
electron energy follows from energy conservation).
\end{itemize}
Their distributions require the triply differential ionization cross section
\[\displaystyle \frac{\mathrm{d}^3 \sigma}{\mathrm{d} \Omega^\mathrm{a} \mathrm{d} \Omega^\mathrm{b} \mathrm{d}\varepsilon_\mathrm{s}^\mathrm{a}}(\varepsilon_\mathrm{i}, \varepsilon_\mathrm{s}^\mathrm{a}, \Omega^\mathrm{a}, \Omega^\mathrm{b}),\]
which depends on the incident energy $\varepsilon_\mathrm{i}$, the scattered electron
energy $\varepsilon_\mathrm{s}^\mathrm{a}$ and both outgoing electron angles. Few
experimental data are available, and theoretical results exist only for simple atomic
systems.

Some authors~\cite{vahedi1995} compute the ejected and scattered electron energies
from Opal's empirical expressions~\eqref{eq:opal} and obtain the angles $\theta^{a,b}$
and $\psi^{a,b}$ from the Surendra approximation and equation~\eqref{eq:calc_psi},
respectively. We use this scheme for $\mathrm{Ar}$ as the buffer gas.

For $\mathrm{H}_2$ we use a similar approach, replacing the Surendra approximation
with published doubly differential ionization cross sections $\displaystyle \frac{\mathrm{d}^2 \sigma}{\mathrm{d} \theta \mathrm{d}\varepsilon_\mathrm{s}}(\varepsilon_\mathrm{i}, \varepsilon_\mathrm{s}, \theta)$~\cite{Shyn1981}.
We retain Opal's expressions for both energies because reference~\cite{Shyn1981} found
excellent agreement with the angular integral of the doubly differential cross sections.

\subsubsection{Transformation from the center-of-mass frame to the laboratory frame}

As noted at the end of Section~\ref{sec:diff_cross_section}, we simulate collisions
in the CM frame. We calculate the angle $\theta$ and the change in speed in that frame.
Since we track particles in the laboratory frame, we must obtain the scattering angles
$\theta_0$ and the change in speed in that frame as well.

For a target at rest in the laboratory frame, $\theta_0$ and $\theta$ are related by~\cite{landau1988}
\begin{equation}
\tan \theta_0=\frac{m_2 \sin \theta}{m_1+ m_2 \cos \theta}.
\end{equation}
We use simplified relations between $\theta_0$ and $\theta$ for two limiting values
of the ratio of projectile mass $m_1$ (electron or ion) to target mass $m_2$ (atom
or molecule),
\begin{equation}
\begin{aligned}
\theta_0=\theta, \; m_1 \ll m_2 \\
\theta_0=\frac{\theta}{2}, \;  m_1 = m_2.
\end{aligned}
\end{equation}
In the limit $m_1 \ll m_2$ we assume the heavy particle is stationary in the laboratory,
so the projectile speed is the same in both frames. For $m_1=m_2$ we consider only
elastic collisions and again assume a stationary target. The laboratory speed $v_1'$
is then related to the CM speed $v_1$ by~\cite{landau1988}
\begin{equation}
v_1'=\frac{\sqrt{m_1^2+m_2^2 + 2 m_1 m_2 \cos \theta }}{m_2^2}v_1.
\end{equation}

\section{Coupling the PIC and Monte Carlo modules}

After the PIC module integrates the equations of motion over a time step $\Delta t$,
the distance traveled during that step follows directly from the trajectory. In the
Monte Carlo scheme (Figure~\ref{fig:mc_algorithm}), once the accumulated distance
exceeds the sampled free path we simulate a collision with a buffer gas particle.
If the particle reaches a vessel wall first, we simulate its interaction with the
wall as described in Section~\ref{sec:mc_pic_wall_interaction}.

\begin{figure}[htp]
\centering
\EnglishFigure{36pc}{\includegraphics[width=550pt]{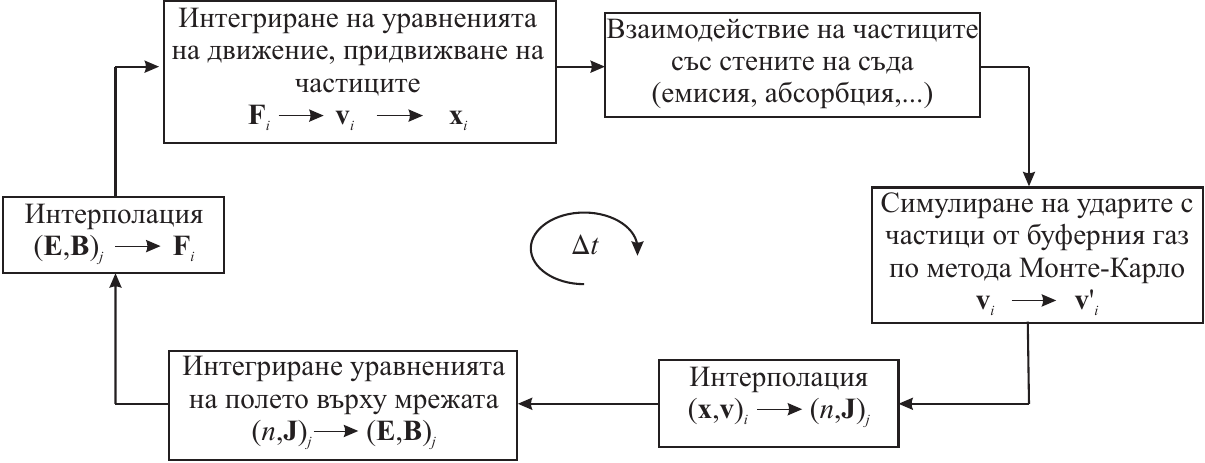}}{mc-pic}
\caption{Flowchart of the coupled PIC and Monte Carlo codes.}
\label{fig:mc_pic}
\end{figure}

This extends the standard PIC scheme in Figure~\ref{fig:pic}. Two modules are inserted
between integration of the equations of motion and charge interpolation onto mesh
nodes (cells). One handles wall interactions and the other simulates collisions with
buffer gas particles. Figure~\ref{fig:mc_pic} shows the extended scheme.
As indicated in the single-particle Monte Carlo flowchart (Figure~\ref{fig:mc_algorithm}),
a wall collision or a reaction in the vessel volume may destroy a particle. Its simulation
cycle then ends.

\section{Particle interactions with the vessel walls}
\label{sec:mc_pic_wall_interaction}

Particles tracked in the Monte Carlo model may strike the walls during free flight.
The physics of charged and neutral particle interactions with walls is complex~\cite{Bruining1954,Dekker1958,Hackenberg1959}.
We adopt a simplified model that retains the main features of these interactions.

\subsubsection{Electron collisions with the walls}

We model electron collisions with the cathode as elastic scattering. We neglect electron-induced
secondary emission because the electrons have too little energy to produce it.

\subsubsection{Ion-induced secondary electron emission from the cathode}

An ion striking the cathode ejects an electron with probability equal to the secondary
electron emission coefficient $\gamma_\mathrm{i}$. We set the electron energy equal
to the incident ion energy minus the work function of the metal and direct its velocity
normal to the wall.

\subsubsection{Photon-induced secondary electron emission from the cathode}

Electron collisions in the discharge volume produce many excited molecules. These
emit UV photons that can release photoelectrons from the cathode.\footnote{The role
of photons in secondary electron emission has long been recognized. R.~R. Newton~\cite{newton1948}
estimated delays in cathode electron emission due to ions, metastables and radiatively
excited atoms. For a 1~cm gap at 1~mbar, the mean time for molecular excitation, radiation
and subsequent electron release was $10^{-8}$~s. Emission due to ions and metastable
atoms was much slower, taking $10^{-6}$ and $10^{-3}$~s, respectively.} Section~\ref{sec:radiation_transport}
describes photon transport. The probability that a photon ejects an electron equals
the secondary photoelectron emission coefficient $\gamma_\mathrm{ph}$. Published data~\cite{dobretsov1966}
show that above 11~eV, $\gamma_\mathrm{ph}$ depends only weakly on photon energy and
ranges from 0.01 to 0.1 depending on the material. We therefore assign photons of
different energies the same probability of ejecting a photoelectron. Its energy equals
the photon energy minus the work function of the metal, and its velocity is normal
to the wall.

\subsubsection{Charged particle collisions with the dielectric}

Electron and ion impacts on the dielectric accumulate surface charge, which enters
the electric field boundary conditions~\eqref{eq:pic_mc_bcond}. We calculate this
charge on a fine, fixed, uniform one-dimensional grid of tens of thousands of nodes
along the dielectric. At each time step $\Delta t$ the wall interaction module interpolates
the charge onto edges of the unstructured mesh along the dielectric surface (Figure~\ref{fig:mc_pic}).
The result is a one-dimensional array \verb=surf_pic= with one entry per edge. The
value \verb=surf_pic(i)= gives the difference between electron and ion counts on edge
\verb=i=. The C++ code transfers this vector to the MATLAB workspace through the Engine
interface (Appendix~\ref{apdx:matlab_engine}).

\section{Emission and transport of resonance radiation}
\label{sec:radiation_transport}

To account for photon-induced cathode emission, we must model radiation from excited
particles within the vessel and its transport to the walls.

\subsubsection{Emission of resonance radiation}

Electron impacts create excited molecules that remain excited for their respective
lifetimes. When a molecule returns to the ground state, the energy difference between
the upper and lower levels determines the photon frequency. In the vessel frame the
frequency must also include the Doppler shift due to the emitter's velocity. A complete
emission model therefore requires tracking excited molecules and assigning an internal
clock to each newly excited particle. Implementing this model is a goal for future
development of MC-FEM-PIC.

We make several simplifying approximations. The breakdown simulations in the following
chapters use H$_2$ and Ar. As shown in Sections~\ref{sec:pf-1000-parameters} and~\ref{sec:model-device-parameters},
transitions from short-lived radiative states to the atomic or molecular ground state
emit resonance radiation capable of inducing photoemission. These lifetimes, below
one nanosecond for H$_2$ and about one nanosecond for Ar, are much shorter than the
breakdown time of several tens of nanoseconds. We therefore avoid tracking excited
molecules by assuming instantaneous emission.\footnote{In practice emission takes
place within about one simulation time step, from a few to several tens of picoseconds.}

\subsubsection{Transport of resonance radiation}

A further approximation concerns photon transport to the walls. Simulations of plasma
focus breakdown at low pressures (1--15~mbar) show a plasma layer forming within a
few millimeters of the short arm of the cathode (Sections~\ref{sec:pf-1000-results}
and~\ref{sec:model-device-results}). Photons from this layer originate very close
to the cathode. To avoid tracking them individually,\footnote{Following photon transport
is essentially equivalent to tracking excited particles that absorb photons and re-emit
them after a delay equal to their lifetime.} we generate a ray in a random spatial
direction from the point where electron impact excited the particle, which then decayed
immediately. We neglect absorption and re-emission because the pressure is low (a
few millibars) and the distance short (a few millimeters). Where the ray intersects
the cathode, a photoelectron is emitted with probability equal to the secondary photoelectron
emission coefficient $\gamma_{\mathrm{ph}}$.

\section{Renormalization}

PIC integrates the equation of motion of each particle numerically. For each particle
the code allocates six \verb=double= variables, three for position and three for velocity,
occupying 48~bytes of memory.\footnote{On most 32-bit architectures a double occupies
8~bytes and an integer 4~bytes.}

The optimized particle search also stores the index of the containing element (Section~\ref{sec:srch_alg_profile}),
requiring one \verb=int= variable, or 4 additional bytes.

The Monte Carlo algorithm for motion and collisions in the buffer gas (Figure~\ref{fig:mc_algorithm})
stores the path length of each particle in a \verb=double= variable, requiring 8~bytes.

Each particle thus requires 60~bytes. The calculations in this thesis used a 2.4~GHz
Pentium~4 with 1~GB of RAM. The operating system, MATLAB and electric field calculations
together occupied about 300~MB, leaving room to track approximately 10 million particles.

Intense ionization rapidly creates new particles. When the total exceeds the allowable
maximum, a renormalization procedure reduces the particle count by a preset factor
and increases each particle's statistical weight\footnote{The statistical weight is
the number of real particles represented by one computational particle.} by the same
factor. Rapid multiplication of charged particles by ionization generally requires
several renormalizations during a simulation.

After the first renormalization, the code tracks a smaller sample assumed to represent
the entire discharge population. Renormalization thus turns PIC from a microscopic
description of system dynamics into a statistical method for solving the Boltzmann
equation approximately~\cite{Longo2000}.

In the simulation shown in Figure~\ref{fig:electrons-number_ar}, the total electron
population reaches 10$^{13}$. The statistical weight of each particle thus reaches
10$^6$.

\section{Choice of time step}
\label{sec:mc_pic_time_step}

The simulations use an empirically determined time step given by
\begin{equation}
\Delta t = C \frac{1}{\nu},
\end{equation}
where $\nu$ is the electron collision frequency in the buffer gas. We chose the coefficient
$C$ empirically so that the results were insensitive to its value.

The mean electron collision frequency is proportional to gas pressure. Higher buffer
gas pressures therefore require smaller time steps.

\chapter{Modeling Electrical Breakdown in PF-1000}
The MC-FEM-PIC model described in Chapter~\ref{chap:mc-fem-pic} is independent of
geometry, working gas and dielectric material. In principle it can simulate breakdown
in any gas discharge device. Here we apply it to a particular plasma focus, PF-1000.

In recent years, one- and two-dimensional hydrodynamic models have been developed
to simulate plasma focus breakdown~\cite{potter1971,bazdenkov1975,scholz2000}. They
assume a Maxwellian electron energy distribution function (EEDF) and a substantial
initial charged particle density of $10^{5}$~cm$^{-3}$\,Torr$^{-1}$~\cite{scholz2000}.
In practice the initial density\footnote{Cosmic rays generate atmospheric electrons
at sea level at a rate of order 10~cm$^{-3}$\,s$^{-1}$. Nonelectronegative gases typically
contain 10 to 100 electrons per cm$^3$. In air, electrons immediately attach to oxygen
molecules, leaving the charge in the form of ions at densities of order $10^3$~cm$^{-3}$.}
is much lower, about 0.5~cm$^{-3}$\,Torr$^{-1}$~\cite{raizer1991}. For a typical volume
of 1500~cm$^3$ and pressures of 1--15~mbar, this corresponds to a few hundred to a
few thousand electrons in the entire device. Initially there are too few charged particles
to define a local density and hence to treat them as a fluid. Statistics are too poor
even to define an EEDF, let alone establish a Maxwellian distribution. An advantage
of our model is that until about 12~ns it is microscopic. Each computational particle
represents one real particle. This gives a more detailed account of early breakdown
than even kinetic models that solve the Boltzmann equation directly, particularly
before a well-defined EEDF exists. As shown below, the EEDF emerges several nanoseconds
after the field is switched on. It becomes Maxwellian only locally and only after
10~ns, once space charge screens the applied field. This is a substantial fraction
of the roughly 30~ns required for the discharge to reach the anode.

The inherent limitations of fluid models have left plasma focus breakdown inadequately
described. This chapter presents simulations using the microscopic stochastic model
of the previous chapter. We chose PF-1000, a 1~MJ Mather-type plasma focus at the
Institute of Plasma Physics and Laser Microfusion (IPPLM) in Warsaw~\cite{Sholz2001}.

\section{Model description and parameters}
\label{sec:pf-1000-parameters}

We simulated breakdown in PF-1000 with the general MC-FEM-PIC model of Chapter~\ref{chap:mc-fem-pic}.
Table~\ref{tab:pf_1000_parameters} lists the parameters, discussed individually below.
\begin{table}[ht]
\caption{\label{tab:pf_1000_parameters}Parameters of the PF-1000 breakdown model.}
\begin{center}
\begin{tabular}{ l c}
\hline
Parameter&Value\\
\hline
Outer cathode radius ($R_\mathrm{k}$)&7.5 cm
\\
Inner anode radius ($R_\mathrm{a}$)&5 cm
\\
Dielectric length ($Z_1$)&10 cm
\\
Dielectric thickness ($d$)&0.5 cm
\\
Exposed anode length ($R_\mathrm{a}$)&5 cm
\\
Buffer gas&H$_2$
\\
Pressure ($p$)&4 mbar
\\
Electrode material&Cu
\\
Ion-induced cathode emission coefficient ($\gamma_\mathrm{i}$)&0.15
\\
Photon-induced cathode emission coefficient ($\gamma_\mathrm{ph}$)&0 to 0.1
\\
Insulator material&Alumina (Al$_2$O$_3$)
\\
Relative permittivity of the insulator ($\varepsilon$)&10
\\
Voltage rise rate ($\mathrm{d}U/\mathrm{d}t$)&200 V\,ns$^{-1}$
\\
Initial charged particle count ($N_0$)&$2 \times 10^3$
\\
Time step ($\Delta t$), with mean electron collision frequency $\nu$&$0.1/\nu$
\\
Refinement threshold (maximum particles per cell)&200
\\
\hline
\end{tabular}
\end{center}
\end{table}

\subsubsection{Device geometry and dimensions}

\begin{figure}[ht]
\begin{center}
\EnglishFigure{34pc}{\includegraphics[width=500pt]{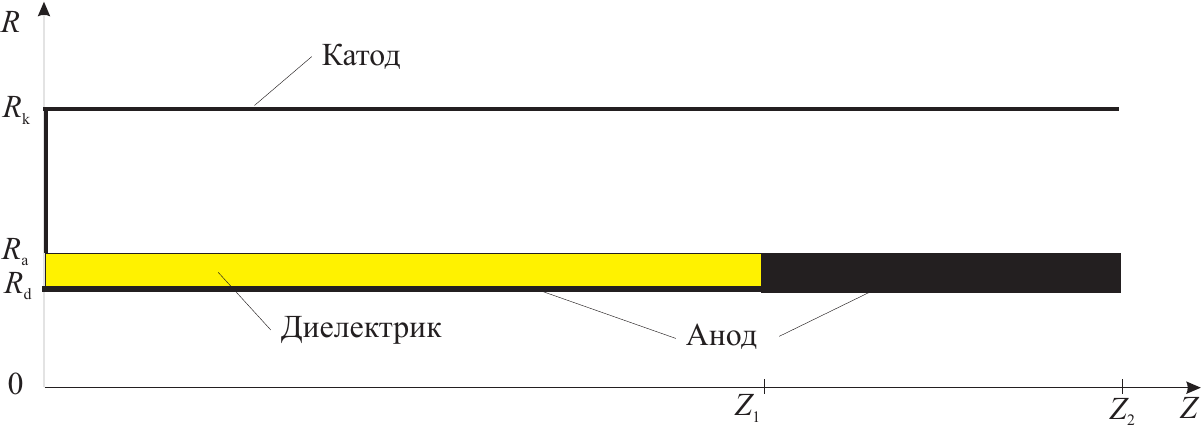}}{pf-coaxial-electrodes}
\end{center}
\caption{Coaxial electrodes of the plasma focus.}
\label{fig:pf-coaxial-electrodes}
\end{figure}

The PF-1000 electrodes are axially symmetric. We therefore solve the field equations
on a two-dimensional domain (Section~\ref{ch:efield_integration}) defined by the coaxial
electrodes, as shown in Figure~\ref{fig:pf-coaxial-electrodes}.

The outer electrode (cathode) has radius $R_\mathrm{k}=7.5$~cm and the inner electrode
(anode) radius $R_\mathrm{a}=5$~cm. The dielectric is $R_\mathrm{a}-R_\mathrm{d}=0.5$~cm
thick and $Z_1=10$~cm long. The exposed anode length is $Z_2-Z_1=5$~cm. Both PF-1000
electrodes are actually much longer, but only the region in Figure~\ref{fig:pf-coaxial-electrodes}
matters for breakdown. The end shown in Figure~\ref{fig:pf-coaxial-electrodes} is
therefore open at $z=Z_2$.

\subsubsection{Operating pressure}

The experimental device typically operates at 1--15~mbar. The results presented here
were obtained at 4~mbar, the optimum pressure for this device~\cite{Sholz2001}.

The corresponding number density is $n=p/kT=9.9 \times 10^{16}$~cm$^{-3}$. We assume
it is constant in space and time. It is a key parameter in calculating electron and
ion free paths from~\eqref{eq:calc_xi}.

\subsubsection{Time dependence of the applied voltage}

\begin{figure}[ht]
\begin{center}
\includegraphics[width=19pc]{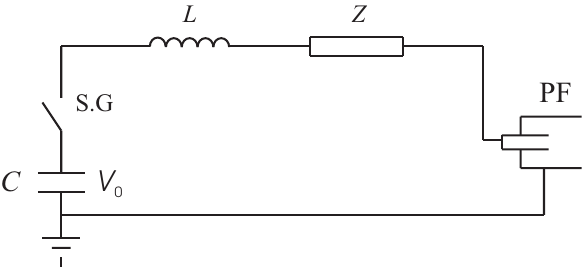}
\end{center}
\caption{Equivalent circuit of PF-1000.}
\label{fig:el_circuit_pf_1000}
\end{figure}

Figure~\ref{fig:el_circuit_pf_1000} shows the equivalent circuit of PF-1000. The circuit
parameters and initial conditions~\cite{scholz2000a} are
\begin{itemize}
\item capacitor charging voltage $V_0$ = 20 to 40~kV,
\item capacitance $C=1.332$~mF,
\item initial stored energy $E=266$ to 1064~kJ,
\item nominal inductance $L=8.9$~nH, and
\item characteristic impedance $Z=2.6$~m$\Omega$.

\end{itemize}

The voltage applied to the PF-1000 electrodes rises linearly during the first 100~ns.
The rise rate of 200~V\,ns$^{-1}$ was measured with high-voltage dividers at the optimum
operating voltage of 27~kV. Typical rates in plasma focus devices during the first
few tens of nanoseconds are 200--500~V\,ns$^{-1}$~\cite{bruzzone1993}.

\subsubsection{Working gas and reactions included in the model}

The simulation uses molecular hydrogen. When operated as a neutron source the device
uses deuterium, an isotope of hydrogen. Electron scattering cross sections for hydrogen
and deuterium molecules are practically identical. The mass difference has little
effect on motion during the first few tens of nanoseconds of breakdown, when even
hydrogen ions are virtually stationary. We therefore expect the hydrogen simulations
to give the same results as deuterium simulations.

Table~\ref{tab:H2_cross_sections} lists the reactions included in the model for collisions
between charged particles and neutral hydrogen molecules.

\begin{table}[ht]
\caption{\label{tab:H2_cross_sections}Reactions included in the model.}
\begin{center}
\small\begin{tabular}{@{}l p{4.7cm} l@{}}
\hline
Reaction&Description&Reference\\
\hline
$\mathrm{e} + \mathrm{H}_2 \longrightarrow \mathrm{e} + \mathrm{H}_2$
&Elastic scattering of $\mathrm{e}$&\cite{Tawara1990,SigloKinema}
\\
$\mathrm{H}_2^+ + \mathrm{H}_2 \longrightarrow p + \mathrm{H}_2$
&Elastic scattering of $\mathrm{H}_2^+$&\cite{Phelps1990}
\\
$\mathrm{e} + \mathrm{H}_2 \longrightarrow 2\mathrm{e} + \mathrm{H}_2^+$
&Impact ionization&\cite{Tawara1990,SigloKinema}
\\
$\mathrm{e} + \mathrm{H}_2(X^1\Sigma^+_\mathrm{g},J=0) \longrightarrow \mathrm{e} + \mathrm{H}_2(X^1\Sigma^+_\mathrm{g},J=2)$
&Rotational excitation\newline $(v=0)$&\cite{Tawara1990,SigloKinema}
\\
$\mathrm{e} + \mathrm{H}_2(X^1\Sigma^+_\mathrm{g},J=1) \longrightarrow \mathrm{e} + \mathrm{H}_2(X^1\Sigma^+_\mathrm{g},J=3)$
&Rotational excitation\newline $(v=0)$&\cite{Tawara1990,SigloKinema}
\\
$\mathrm{e} + \mathrm{H}_2(X^1\Sigma^+_\mathrm{g},v=0) \longrightarrow \mathrm{e} + \mathrm{H}_2(X^1\Sigma^+_\mathrm{g}(v=1,2,3))$
&Vibrational excitation&\cite{Tawara1990,SigloKinema}
\\
$\mathrm{e} + \mathrm{H}_2(X^1\Sigma^+_\mathrm{g},v=0) \longrightarrow \mathrm{e} + \mathrm{H}_2(b^3\Sigma^+_\mathrm{g},v=0)$
&Electronic excitation&\cite{Tawara1990,SigloKinema}
\\
$\mathrm{e} + \mathrm{H}_2(X^1\Sigma^+_\mathrm{g},v=0) \longrightarrow \mathrm{e} + \mathrm{H}_2(a^3\Sigma^+_\mathrm{g},v=0)$
&Electronic excitation&\cite{Tawara1990,SigloKinema}
\\
$\mathrm{e} + \mathrm{H}_2(X^1\Sigma^+_\mathrm{g},v=0) \longrightarrow \mathrm{e} + \mathrm{H}_2(d^3\Pi_\mathrm{u},v=0)$
&Electronic excitation&\cite{Tawara1990,SigloKinema}
\\
$\mathrm{e} + \mathrm{H}_2(X^1\Sigma^+_\mathrm{g},v=0) \longrightarrow \mathrm{e} + \mathrm{H}_2(B^1\Sigma^+_\mathrm{u},v=0)$
&Electronic excitation&\cite{Tawara1990,SigloKinema}
\\
$\mathrm{e} + \mathrm{H}_2(X^1\Sigma^+_\mathrm{g},v=0) \longrightarrow \mathrm{e} + \mathrm{H}_2(C^1\Pi_\mathrm{u},v=0)$
&Electronic excitation&\cite{Tawara1990,SigloKinema}
\\
$\mathrm{e} + \mathrm{H}_2(X^1\Sigma^+_\mathrm{g},v=0)) \longrightarrow \mathrm{e} + \mathrm{H}_2(c^3\Pi_\mathrm{u},v=0)$
&Electronic excitation&\cite{Tawara1990,SigloKinema}
\\
$\mathrm{e} + \mathrm{H}_2(X^1\Sigma^+_\mathrm{g},v=0)) \longrightarrow \mathrm{H} + \mathrm{H}$
&Dissociative excitation,\newline $n=2$&\cite{Tawara1990,SigloKinema}
\\
$\mathrm{e} + \mathrm{H}_2(X^1\Sigma^+_\mathrm{g},v=0) \longrightarrow \mathrm{e} + \mathrm{H}_2($Rydberg$)$
&Rydberg excitation&\cite{Tawara1990,SigloKinema}
\\
\hline
\end{tabular}
\end{center}
\end{table}

\begin{figure}[ht]
\begin{center}
\EnglishFigure{\linewidth}{\includegraphics[width=500pt]{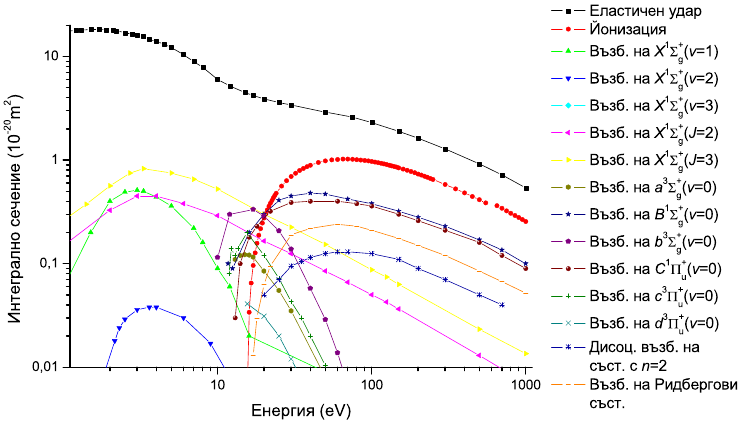}}{h2_cross_section}
\end{center}
\caption{Cross sections for elastic electron scattering by molecular hydrogen and
for electron-impact electronic excitation and ionization of ground-state hydrogen
molecules.}
\label{fig:h2_cross_sections}
\end{figure}

We collected and reviewed extensive tabulated and graphical data~\cite{opal1971,Shyn1981,Tawara1990,SigloKinema,Phelps1990,Brunger2002,bell1983,Natalense1996}
and interpolation functions~\cite{dose2000,Celiberto2001,Celiberto2002} for the total
cross sections of these reactions. We used primarily the cross sections in~\cite{SigloKinema},
which agree closely with the compilation in~\cite{Tawara1990}. Figure~\ref{fig:h2_cross_sections}
shows the cross sections.

We modeled electron scattering after inelastic collisions with hydrogen molecules
using Surendra's approximation~\cite{Surendra1990} (Table~\ref{tab:scattering_aproximation}).
For elastic collisions we assumed isotropic scattering (Table~\ref{tab:scattering_aproximation}).
As noted at the end of Section~\ref{sec:mc_pic_scattering_model}, we used the doubly
differential cross sections in~\cite{Shyn1981} for the electron scattering angle after
single ionization. For the speeds of the scattered and ejected electrons in single
ionization of H$_2$ we used the empirical differential ionization cross section~\eqref{eq:opal}
proposed by Opal~\cite{opal1971}.

\subsubsection{Secondary electron emission}

We included ion-induced secondary electron emission from the cathode as described
in Section~\ref{sec:mc_pic_wall_interaction}, assuming a constant coefficient $\gamma_\mathrm{i}=0.15$~\cite{Davies1973}.
Breakdown takes tens of nanoseconds. Ions and excited atoms move so slowly that very
few reach the cathode in that time. The contribution of this process is therefore
negligible.

Photon-induced secondary emission from the cathode was included as described in Section~\ref{sec:mc_pic_wall_interaction}.
This study found that it is crucial to breakdown. To determine how the photoelectric
effect influences the breakdown mechanism, we varied the photon-induced secondary
emission coefficient $\gamma_\mathrm{ph}=\{0, 0.01, 0.05, 0.1\}$.

\subsubsection{Emission and transport of resonance radiation}

\begin{figure}[ht]
\begin{center}
\includegraphics[width=32pc]{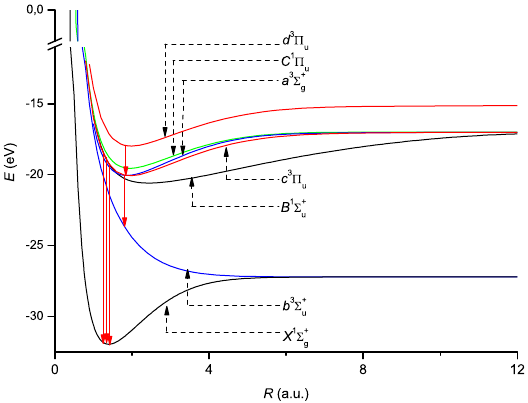}
\end{center}
\caption{Potential energy curves for selected electronic states of molecular hydrogen
in the model. Vertical lines indicate radiative transitions from the excited states
listed in Table~\ref{tab:H2_exc_energy}.}
\label{fig:h2_potentials}
\end{figure}

We modeled emission and transport of resonance radiation as described in Section~\ref{sec:radiation_transport}.
Figure~\ref{fig:h2_potentials} shows the possible transitions from the excited states
included in the model.

Table~\ref{tab:life_times} gives the lifetimes of excited H$_2$ states.
\begin{table}[ht]
\caption{\label{tab:life_times}Lifetimes of selected excited states of H$_2$.}
\begin{center}
\begin{tabular}{ l c l}
\hline
Transition&Lifetime&Reference\\
\hline
$B^1\Sigma^+_\mathrm{u}$&0.8 ns&\cite{hesser1968}\\
$C^1\Pi_\mathrm{u}$&0.6 ns&\cite{hesser1968}\\
$a^3\Sigma^+_\mathrm{g}$&11.1 ns&\cite{Imhof1971}\\
$d^3\Pi_\mathrm{u}$&68 ns&\cite{Cahill1969}\\
$c^3\Pi_\mathrm{u}$&1 ms&\cite{Johnson1972}\\
\hline
\end{tabular}
\end{center}
\end{table}
The monograph~\cite{kuzmenko1980} compiles these data and lifetime measurements by
other authors. As the table shows, $c^3\Pi_\mathrm{u}$ is metastable and therefore
contributes no photon emission during the first few tens of nanoseconds in which breakdown
occurs.

Table~\ref{tab:H2_exc_energy} lists the transitions producing resonance radiation and their photon energies.
\begin{table}[ht]
\caption{\label{tab:H2_exc_energy}Photon energies for the indicated transitions.}
\begin{center}
\begin{tabular}{ l c l}
\hline
Transition&Photon energy&Reference\\
\hline
$B^1\Sigma^+_\mathrm{u} \longrightarrow X^1\Sigma^+_\mathrm{g}(v=0)$&11.3 eV
&\cite{Tawara1990,SigloKinema}
\\
$C^1\Pi_\mathrm{u} \longrightarrow X^1\Sigma^+_\mathrm{g}(v=0)$&12.4 eV
&\cite{Tawara1990,SigloKinema}
\\
$a^3\Sigma^+_\mathrm{g} \longrightarrow b^3\Sigma^+_\mathrm{u}(v=0)$&0.53 eV
&\cite{Tawara1990,SigloKinema}
\\
$d^3\Pi_\mathrm{u} \longrightarrow a^3\Sigma^+_\mathrm{g}(v=0)$&2 eV
&\cite{Tawara1990,SigloKinema}
\\
$c^3\Pi_\mathrm{u} \longrightarrow X^1\Sigma^+_\mathrm{g}(v=0)$&11.75 eV
&\cite{Tawara1990,SigloKinema}
\\
\hline
\end{tabular}
\end{center}
\end{table}
Transitions in the triplet states $b^3\Sigma^+_\mathrm{u}$ and $a^3\Sigma^+_\mathrm{g}$
dissociate the hydrogen molecule and produce only low-energy photons incapable of
inducing cathode photoemission. Only transitions from excited states $B^1\Sigma^+_\mathrm{u}$
and $C^1\Pi_\mathrm{u}$ to the ground state $X^1\Sigma^+_\mathrm{g}$ produce photons
capable of ejecting photoelectrons from the cathode.

The lifetimes of $B^1\Sigma^+_\mathrm{u}$ and $C^1\Pi_\mathrm{u}$ are below one nanosecond,
short compared with the tens of nanoseconds required for breakdown. To avoid tracking
excited molecules we therefore use the simplified model of Section~\ref{sec:radiation_transport},
with instantaneous de-excitation.

\subsubsection{Cathode, anode and insulator materials}

Both electrodes are copper, as reflected in the secondary emission coefficients of
the cathode. The insulator is alumina, a ceramic consisting mainly of Al$_2$O$_3$,
with relative permittivity $\varepsilon=10$. This material constant enters Poisson's
equation~\eqref{eq:poisson} as a coefficient.

\subsubsection{Initial number of charged particles}

At atmospheric pressure there are typically 10 to 100 electrons per cm$^3$~\cite{raizer1991}.
We assumed 1000 initial electrons for the volume considered at the operating pressure
of $p=4$~mbar.

\subsubsection{Spatial resolution}

The mesh adaptation criterion in Section~\ref{sec:adaptive_mesh} determines the spatial
resolution. Here we allow at most 200 charged particles per cell.

\subsubsection{Time step}

Following the general procedure of Section~\ref{sec:mc_pic_time_step}, we set the time step to

\begin{equation}
\Delta t = C \frac{1}{\nu},
\end{equation}
where $\nu$ is the mean frequency of electron collisions with hydrogen molecules.
Tests showed that the simulation results were independent of $C$ for values below
0.1.

\section{Numerical results}
\label{sec:pf-1000-results}

\begin{figure}
  \centering
\subfloat[Total number of electrons]{
    \label{fig:electrons-number}
    \EnglishFigure{0.48\textwidth}{\includegraphics[width=500pt]{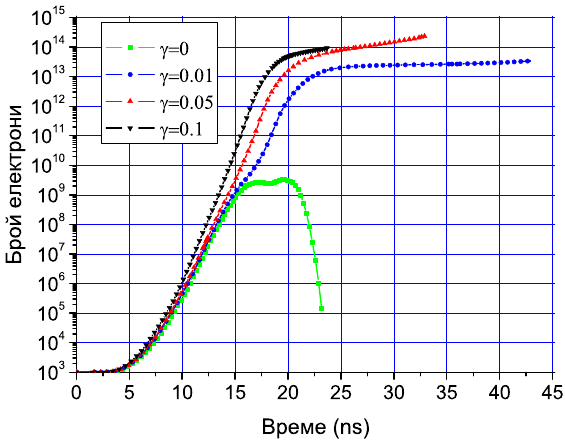}}{electrons-number}
  }
\subfloat[Mean electron energy]{
    \label{fig:avg-electron-energy}
    \EnglishFigure{0.48\textwidth}{\includegraphics[width=500pt]{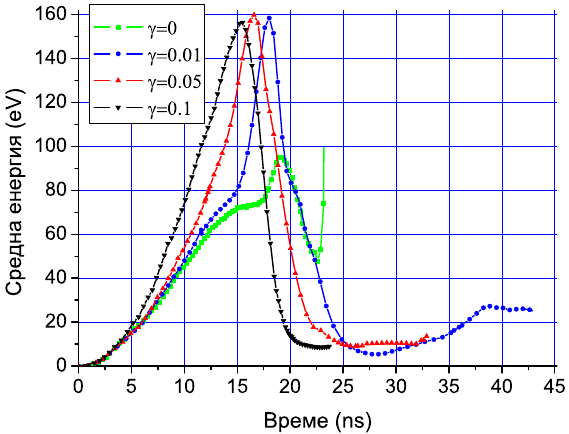}}{avg-electron-energy}
  }
\caption{Total electron number and mean electron energy for different quantum yields at $p = 4$~mbar.}
\end{figure}

Figure~\ref{fig:electrons-number} shows the total electron population in the vessel
as a function of time for different photoelectron emission coefficients $\gamma$.
At 4~mbar, the typical operating pressure of PF-1000, neglecting the photoelectric
effect ($\gamma=0$) leads to a sharp decline in electron number after about 22~ns.
The applied field sweeps all electrons to the walls. For nonzero $\gamma$ the charged
particle population grows despite a steep fall in mean electron energy (Figure~\ref{fig:avg-electron-energy}).
This striking difference confirms our expectations about the role of the photoelectric
effect in plasma focus breakdown. Figure~\ref{fig:electrons-number} also shows that
the time at which the slope changes depends on $\gamma$. The change occurs when space
and surface charges generate a field that screens the applied field. Higher $\gamma$
increases the rate of charged particle production, causing earlier local screening.

\begin{figure}[ht]
\begin{center}
\EnglishFigure{22pc}{\includegraphics[width=500pt]{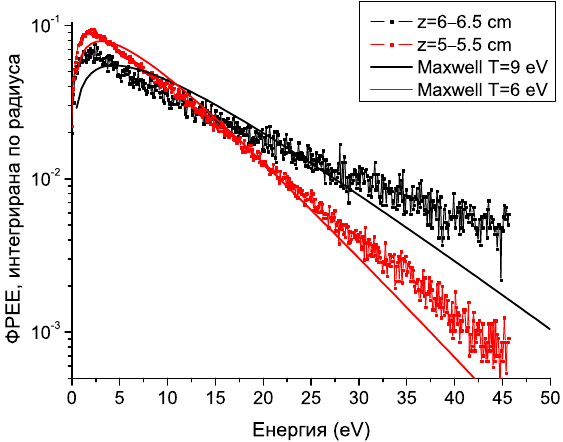}}{EEDF}
\end{center}
\caption{Radially integrated electron energy distribution functions at two axial positions
at $t = 26.2$~ns, quantum yield $\gamma = 0.05$ and pressure $p = 4$~mbar.}
\label{fig:EEDF}
\end{figure}

Figure~\ref{fig:avg-electron-energy} shows the mean electron energy for different
values of $\gamma$. All curves except that for $\gamma=0$ are similar. The energy
of the electron ensemble first rises, then starts falling at 15--20~ns as the net
electric field weakens where most charged particles are concentrated. By the time
the mean energy reaches a minimum at 20--25~ns, it is less informative about the ensemble
as a whole because electron energy distributions differ substantially across the domain
(Figure~\ref{fig:EEDF}).

\begin{figure}[ht]
\begin{center}
\includegraphics[width=34pc]{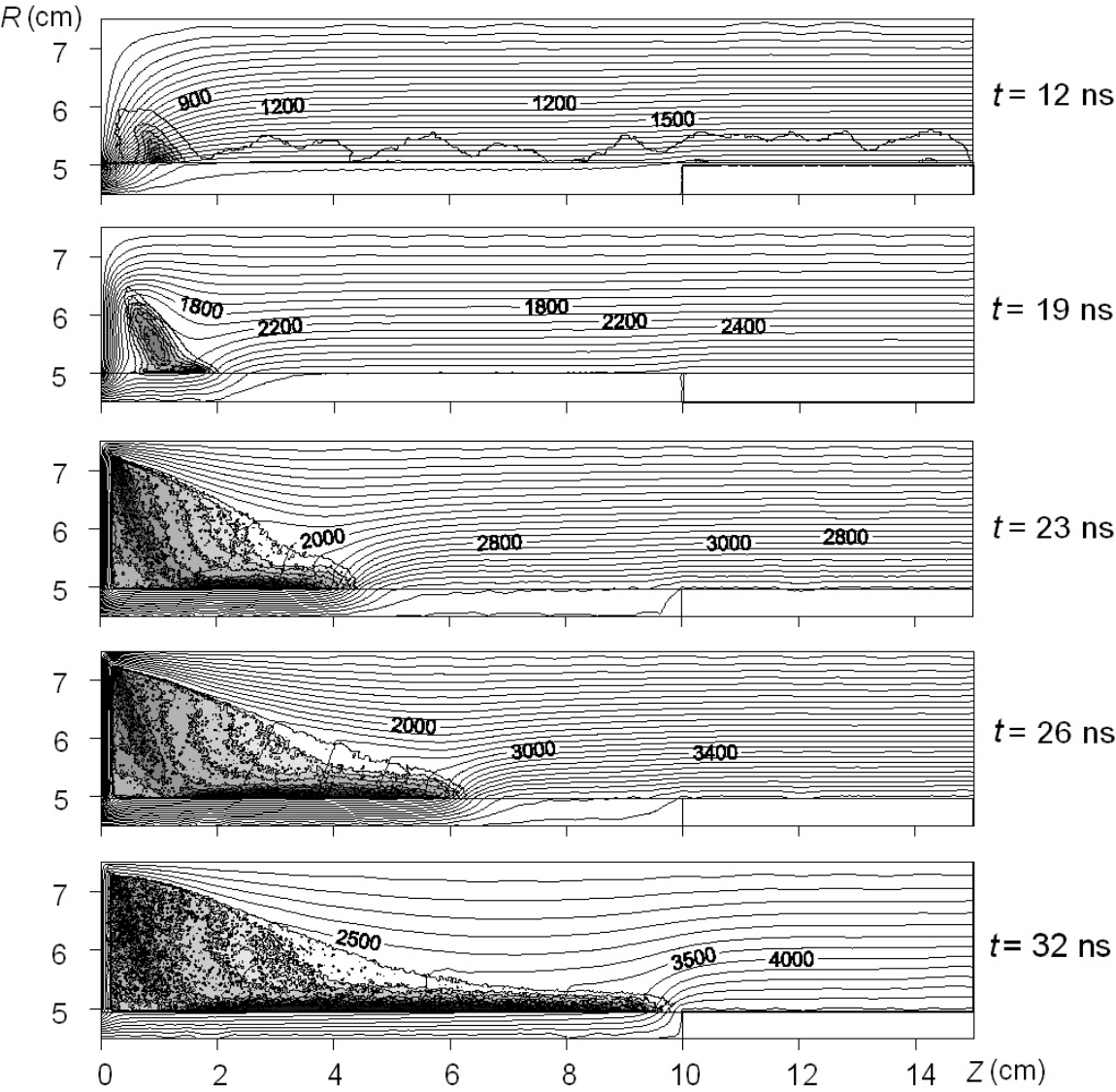}
\end{center}
\caption{Electron density and electric potential at quantum yield $\gamma = 0.05$
and pressure $p = 4$~mbar. Equipotential contours are labeled in volts.}
\label{fig:electron-density-potential}
\end{figure}

Figure~\ref{fig:electron-density-potential} shows the electric potential and electron
density for $\gamma=0.05$ and $p=4$~mbar. The plots reveal how the ionization wave
originates and develops above the dielectric surface.
By about 12~ns a substantial number of charged particles have formed between the electrodes,
though still too few to affect the applied field. At 18--19~ns the fields due to space
and surface charges become comparable to the applied field. Between 12 and 19~ns the
space charge takes on a triangular shape as photoelectrons from the short arm of the
cathode replenish it. Around 19~ns the electric field near the dielectric begins to
distort this triangle. A streamer head forms and advances toward the anode along the
dielectric surface into a region of weak field. This behavior is absent at zero $\gamma$
because no photoelectrons replenish the charge produced by volume ionization. For
nonzero $\gamma$, photoelectrons sustain space charge growth near the short arm of
the cathode, greatly amplifying the role of photoemission. By 23~ns a large potential
drop develops across a thin layer near the cathode. Beyond this layer the potential
is nearly constant over part of the discharge volume. Many equipotentials crowd into
the dielectric, leaving a very weak field in the region of substantial space and surface
charge. Interestingly, the plasma layer above the dielectric and the anode form the
two electrodes of a capacitor. The intense electric field in its dielectric stores
considerable energy.

A strong electric field develops at the streamer head and induces ionization in weakly
ionized regions. This field drives the surface streamer toward the exposed anode.
At about 32.8~ns the head reaches the anode, making the interelectrode gap conducting.

\begin{figure}
  \centering
  \subfloat[]{
    \label{fig:integral_eedf3_7}
    \EnglishFigure{0.48\textwidth}{\includegraphics[width=500pt]{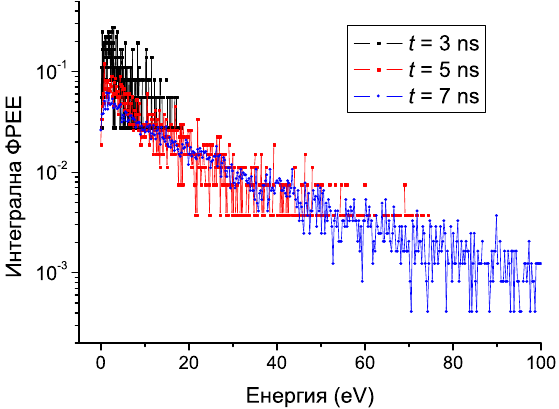}}{integral_eedf3_7}
  }
  \subfloat[]{
    \label{fig:integral_EEDF10_20}
    \EnglishFigure{0.48\textwidth}{\includegraphics[width=500pt]{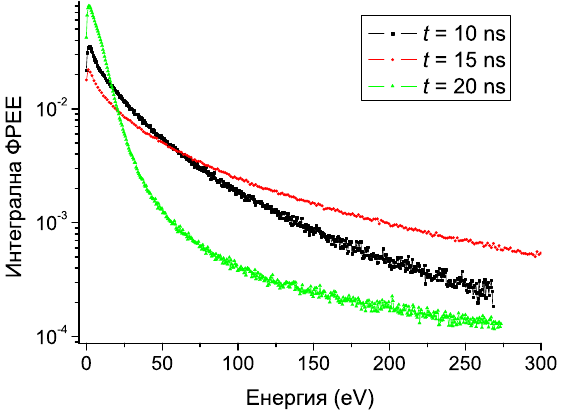}}{integral_eedf10_20}
  }
\caption{Spatially integrated electron energy distribution functions for $\gamma = 0.05$ at $p = 4$~mbar.}
  \label{fig:integral_eedf}
\end{figure}

During the first 0--5~ns there are few charged particles. Poor statistics produce
considerable noise in the EEDFs shown in Figure~\ref{fig:integral_eedf3_7}. Nevertheless,
the figure shows the emergence of the EEDF, which is better defined by 7~ns.

The EEDF subsequently becomes well defined (Figure~\ref{fig:integral_EEDF10_20}).
At 10--15~ns many electrons occupy a small region above the dielectric near the short
arm of the cathode (Figure~\ref{fig:electron-density-potential}). The integrated EEDFs
in Figure~\ref{fig:integral_EEDF10_20} at 10 and 15~ns therefore also reflect the
local distribution. Up to this time the EEDF differs markedly from a Maxwellian, indicating
nonequilibrium conditions in which electron temperature has no well-defined thermodynamic
meaning. Hydrodynamic models assuming a Maxwellian EEDF thus cannot describe early
breakdown adequately.

By 20~ns the electrons are more widely dispersed, so the EEDF in Figure~\ref{fig:integral_EEDF10_20}
no longer reveals the local distribution. Figure~\ref{fig:EEDF} shows radially integrated
EEDFs after streamer formation. They are nearly Maxwellian, with different temperatures
in the streamer body and head. The higher electron temperature in the head reflects
the stronger field there. Fast electrons and the field distribution are the main factors
driving the cylindrical ionization wave toward the anode along the dielectric surface.

\section{Conclusion}

The MC-FEM-PIC model developed here successfully simulated PF-1000 breakdown for the
first time. The early EEDF is non-Maxwellian, so hydrodynamic models assuming an equilibrium
energy distribution cannot describe breakdown well. The simulation revealed how the
ionization wave develops along the dielectric surface and showed that cathode photoemission
plays an important role in sustaining the growing streamer.

\chapter{Breakdown in a Device with Geometry Similar to a Plasma Focus}

he previous chapter presented one application of MC-FEM-PIC. At that stage we had only qualitative evidence from plasma focus experiments with which to judge its validity. A direct experimental test was needed. Conventional plasma focus designs generally prevent access to the region of greatest interest, just above the insulator, where breakdown starts. We therefore decided to build a device providing optical access to this region under breakdown conditions similar to those in a plasma focus. The device was designed in Sofia and built in collaboration with Professor van Veldhuizen's group studying elementary processes in gas discharges at Eindhoven University of Technology.

\section{Experimental setup}
\label{sec:model_device_experimental_setup}

\subsubsection{Design of the model device}

\begin{figure}[ht]
\begin{center}
\EnglishFigure{29pc}{\includegraphics[width=500pt]{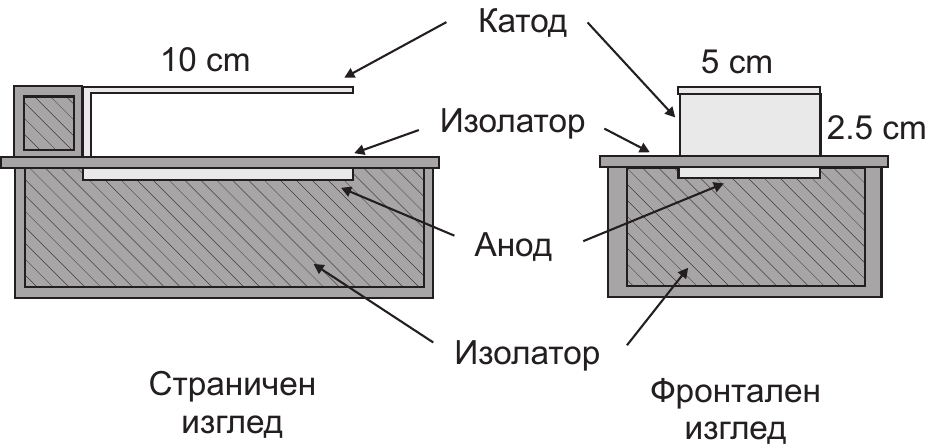}}{pf_model_device}
\end{center}
\caption{Arrangement and dimensions of the electrodes and dielectric in the device built to study plasma focus breakdown.}
\label{fig:pf_model_device}
\end{figure}

To observe the breakdown region, we needed a planar device whose cross section matched an axial section of the cylindrical plasma focus (Figure~\ref{fig:pf-coaxial-electrodes}). The two geometries would be topologically equivalent for infinitely wide electrodes. The finite width of the actual electrodes makes this equivalence approximate and introduces edge effects. In particular, we expect discharges wherever the field is strong in gas-filled regions. We constructed a three-dimensional electrostatic model of the potential to locate such regions.
\begin{figure}[ht]
\begin{center}
\includegraphics[width=36pc]{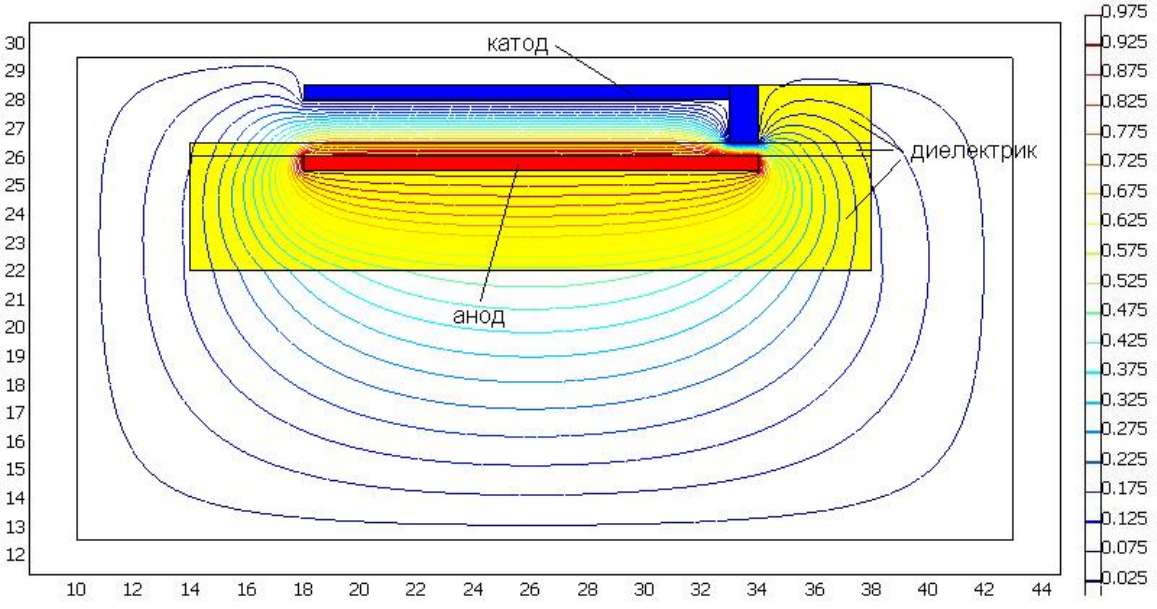}
\end{center}
\caption{Longitudinal section of the model electrode system showing the potential from the three-dimensional electrostatic model.}
\label{fig:pf_potential_side_view}
\end{figure}
\begin{figure}[ht]
\begin{center}
\includegraphics[width=36pc]{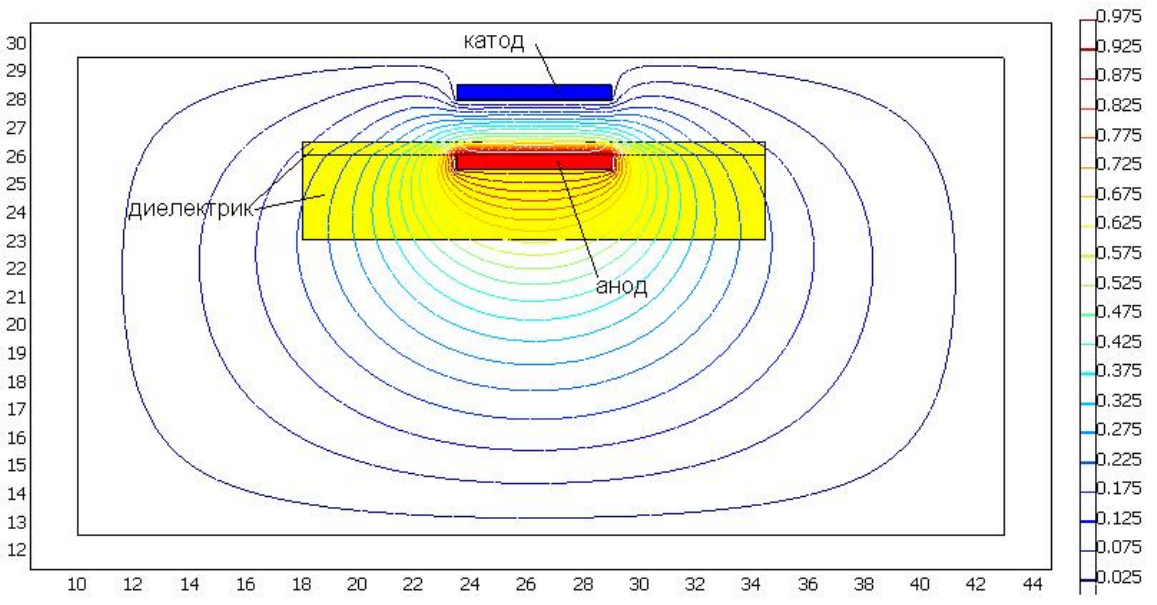}
\end{center}
\caption{Transverse section of the model electrode system showing the potential from the three-dimensional electrostatic model.}
\label{fig:pf_potential_front_view}
\end{figure}
Figures~\ref{fig:pf_potential_side_view} and~\ref{fig:pf_potential_front_view} show the results in two principal sections. Strong fields develop near the anode edges. To prevent unwanted discharges, we completely enclosed the anode in a material with a high breakdown voltage, as shown in the figures. We selected the insulation thickness experimentally to suppress lateral discharges at the anode edges, eliminating this consequence of finite electrode width. A second possible source of differences from a plasma focus is field nonuniformity near the cathode edges. Figure~\ref{fig:pf_potential_front_view} shows variations of about 10--20\%, too small to alter the results qualitatively. Wider electrodes reduce the quantitative differences because the optical system integrates over the entire width and the weaker-field regions contribute relatively little. The field nonuniformity at the open end of a plasma focus is the same as in the model device in Figure~\ref{fig:pf_potential_side_view}. Figure~\ref{fig:pf_model_device} shows the final design. We used aluminum plate electrodes separated by a 0.5~cm thick Plexiglas insulator.

The model device sits in a vacuum chamber that can be evacuated and filled with a controlled buffer gas. Large ports permit manipulation and optical observation over a wide solid angle.

\subsection{Electrical circuit and optical system}
\label{sec:el_circuit_optical_system}

\begin{figure}[ht]
\begin{center}
\EnglishFigure{29pc}{\includegraphics[width=550pt]{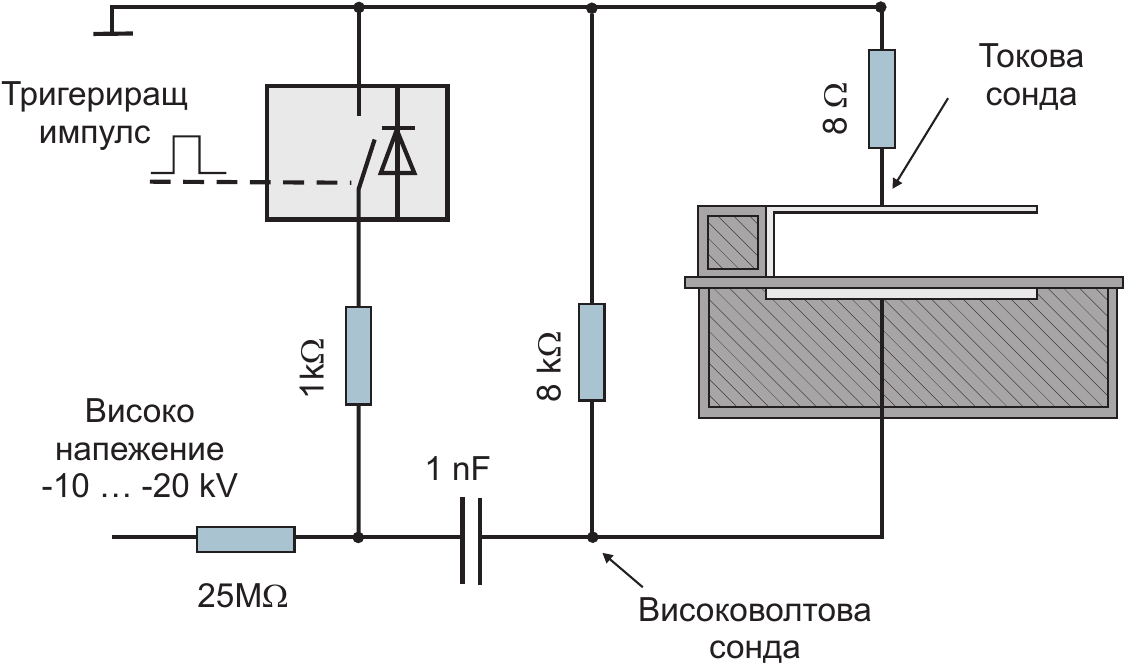}}{experiment-pf-like-device-el_circuit}
\end{center}
\caption{Electrical circuit of the experimental setup.}
\label{fig:el_circuit}
\end{figure}

Figure~\ref{fig:el_circuit} shows the experimental circuit. The capacitor charges through 25~M$\Omega$ and 8~k$\Omega$ resistors while the fast HTS-651 high-voltage switch (Behlke Power Electronics) is open.

The switch conducts a few tens of nanoseconds after receiving a trigger pulse. The capacitor voltage is then applied to the electrodes through a 1~k$\Omega$ resistor that limits the switch current. A fast PVM~3 high-voltage probe (North Star High Voltage, Inc.) measures the anode voltage. The voltage drop across an 8~$\Omega$ resistor gives the current through the device. A LeCroy 6100A oscilloscope records both signals. A 4 Quick E dig intensified CCD camera (Stanford Computer Optics, Inc.) records images at maximum sensitivity with a 2~ns exposure. The viewing direction is normal to the plane of the L-shaped cathode. The camera delay generator sets the delay ($\tau^{\mathrm{delay}}_\mathrm{C}$) of each exposure. Studying preionization requires relatively little energy compared with operating a plasma focus, so we used a 1~nF capacitor charged to 20~kV. A pulse generator in single-shot mode controls the device. Repetitive operation is also possible, but all optical measurements used single shots. We varied gas pressure, charging voltage, camera sensitivity and pulse repetition rate. The working gas was argon at 7.5--90~mbar.

\subsection{Synchronization of electrical and optical signals}
\label{sec:synchronization}

\begin{figure}[ht]
\begin{center}
\EnglishFigure{28pc}{\includegraphics[width=500pt]{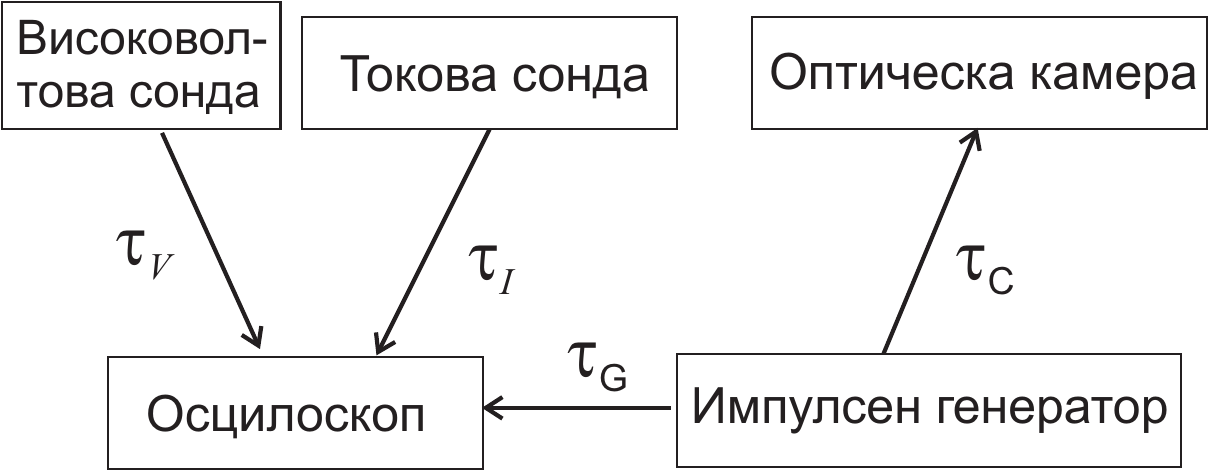}}{synchronization}
\end{center}
\caption{Synchronization of optical and electrical signals.}
\label{fig:synchronization}
\end{figure}

We synchronized the signals by measuring the propagation delays in the cables connecting the oscilloscope to the high-voltage probe ($\tau_V$), current probe ($\tau_I$) and master generator ($\tau_\mathrm{G}$), and the master generator to the camera ($\tau_\mathrm{C}$), as shown in Figure~\ref{fig:synchronization}. These delays are of order tens of nanoseconds. The arrows in Figure~\ref{fig:synchronization} indicate the direction of signal propagation.

We shifted the voltage and current signals by $\tau_\mathrm{G}-\tau_V$ and $\tau_\mathrm{G}-\tau_I$, respectively, setting the origin of each time scale to the rising edge of the master generator pulse. The camera specifications supplied the trigger delay ($\tau_\mathrm{C}^\mathrm{tr}$). The optical recording time is $\tau_\mathrm{C}+\tau_\mathrm{C}^\mathrm{tr}$+$\tau^\mathrm{delay}_\mathrm{C}$.

\section{Experimental results}

\subsection{Electrical measurements}
\label{sec:electric_measurments}

\begin{figure}[ht]
\begin{center}
\EnglishFigure{30pc}{\includegraphics[width=500pt]{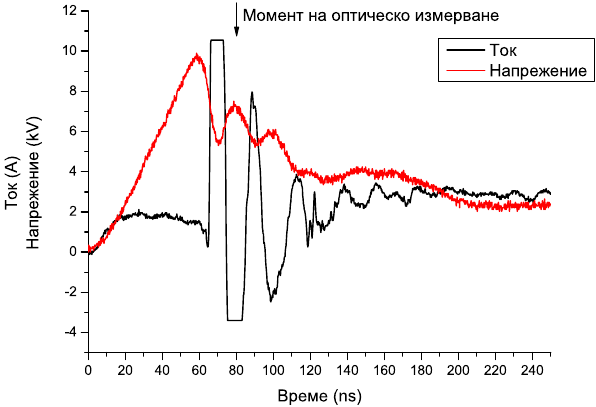}}{voltage_current}
\caption{Voltage and current traces of the discharge.}
\label{fig:el_measure}
\end{center}
\end{figure}

Figure~\ref{fig:el_measure} shows typical measured current and voltage traces corrected for their relative delay ($\tau_V-\tau_I$). The voltage rise rate ($\mathrm{d}U/\mathrm{d}t$) derived from the voltage trace lies in the range $(1$--$2)\times 10^{11}$~V\,s$^{-1}$, typical of plasma focus devices. Capacitive current in the circuit produces the oscillations between 0 and 70~ns. They appear on every trace, whether or not breakdown occurs.
The steep current rise at about 70~ns indicates breakdown. Peak current is about 10--20~A. Because the anode is fully insulated, the current is nonohmic and smaller than it would be for direct breakdown between anode and cathode.

\subsubsection{Dependence of breakdown time on the pulse repetition period}

\begin{figure}[ht]
\begin{center}
\EnglishFigure{25pc}{\includegraphics[width=500pt]{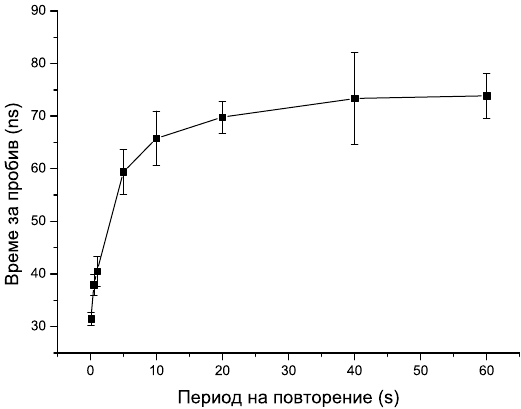}}{breakdown_time}
\caption{Mean breakdown time as a function of pulse repetition period.}
\label{fig:breakdown_time}
\end{center}
\end{figure}

A delay separates voltage application from breakdown. It is a random variable, varying from shot to shot under identical conditions. Its mean and standard deviation depend strongly on charging voltage, gas pressure and pulse repetition period. Figure~\ref{fig:breakdown_time} plots both statistics against repetition period at fixed pressure and voltage.

For periods below 10~s the breakdown time depends strongly on the repetition period. Residual charge on the dielectric probably alters the breakdown conditions. For periods above 60~s the breakdown time is practically independent of repetition period. We obtained all subsequent results with long intervals between pulses so that previous discharges would not influence individual shots.

This dependence is important for repetitively pulsed plasma focus devices~\cite{moreno2002,frignani2006,Hassan2006}. They can operate at combinations of pressure and voltage inaccessible to single-shot devices.

\subsection{Optical measurements}

\begin{figure}[ht]
\begin{center}
\includegraphics[width=22pc]{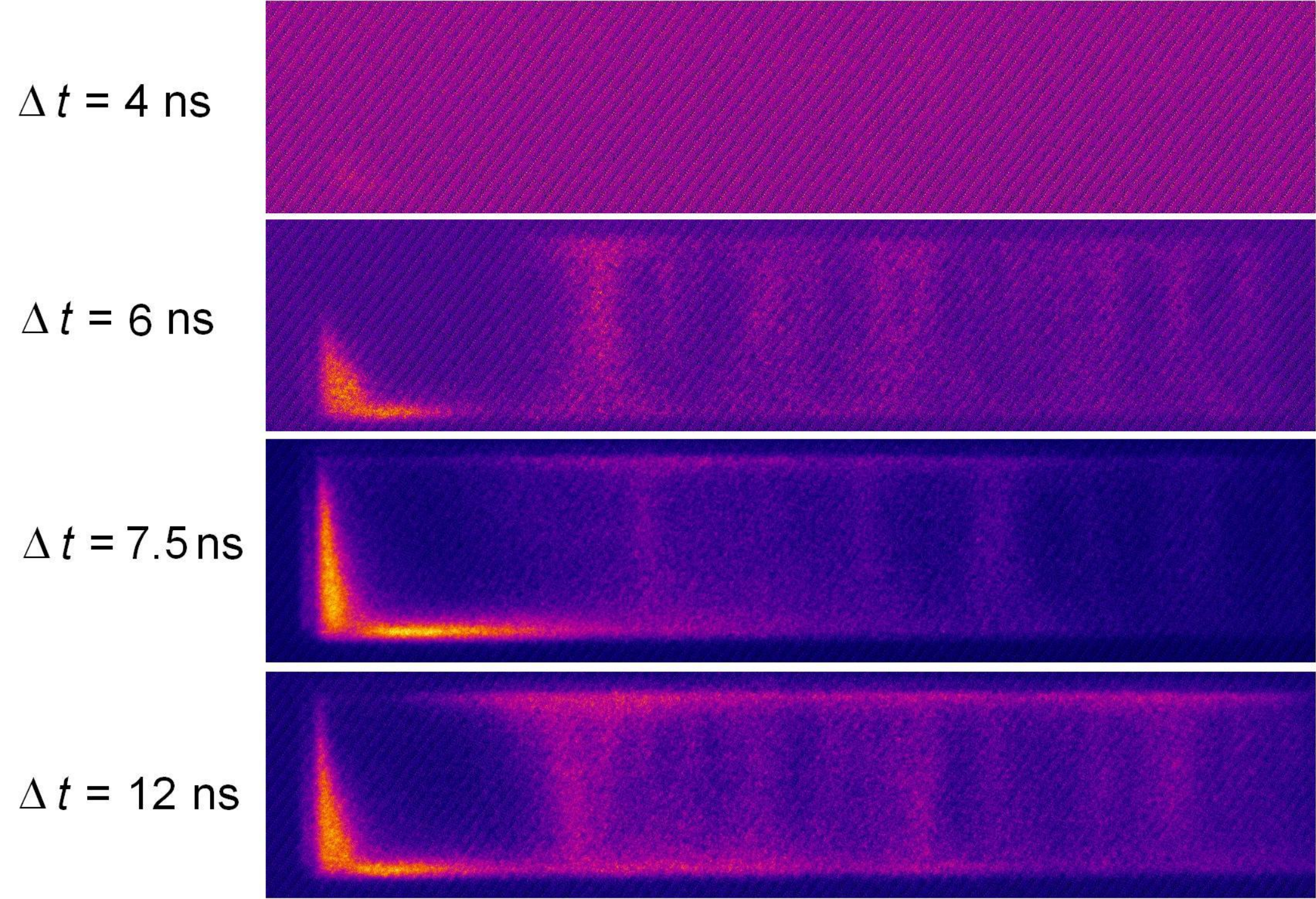}
\caption{Fast ICCD images of the discharge in argon at $p=7.5$~mbar and $\mathrm{d}U/\mathrm{d}t=2 \times 10^{11}$~V\,s$^{-1}$. Each frame covers $3\times 10$~cm.}
\label{fig:photo_7.5mbar}
\end{center}
\end{figure}

\begin{figure}[ht]
\begin{center}
\includegraphics[width=22pc]{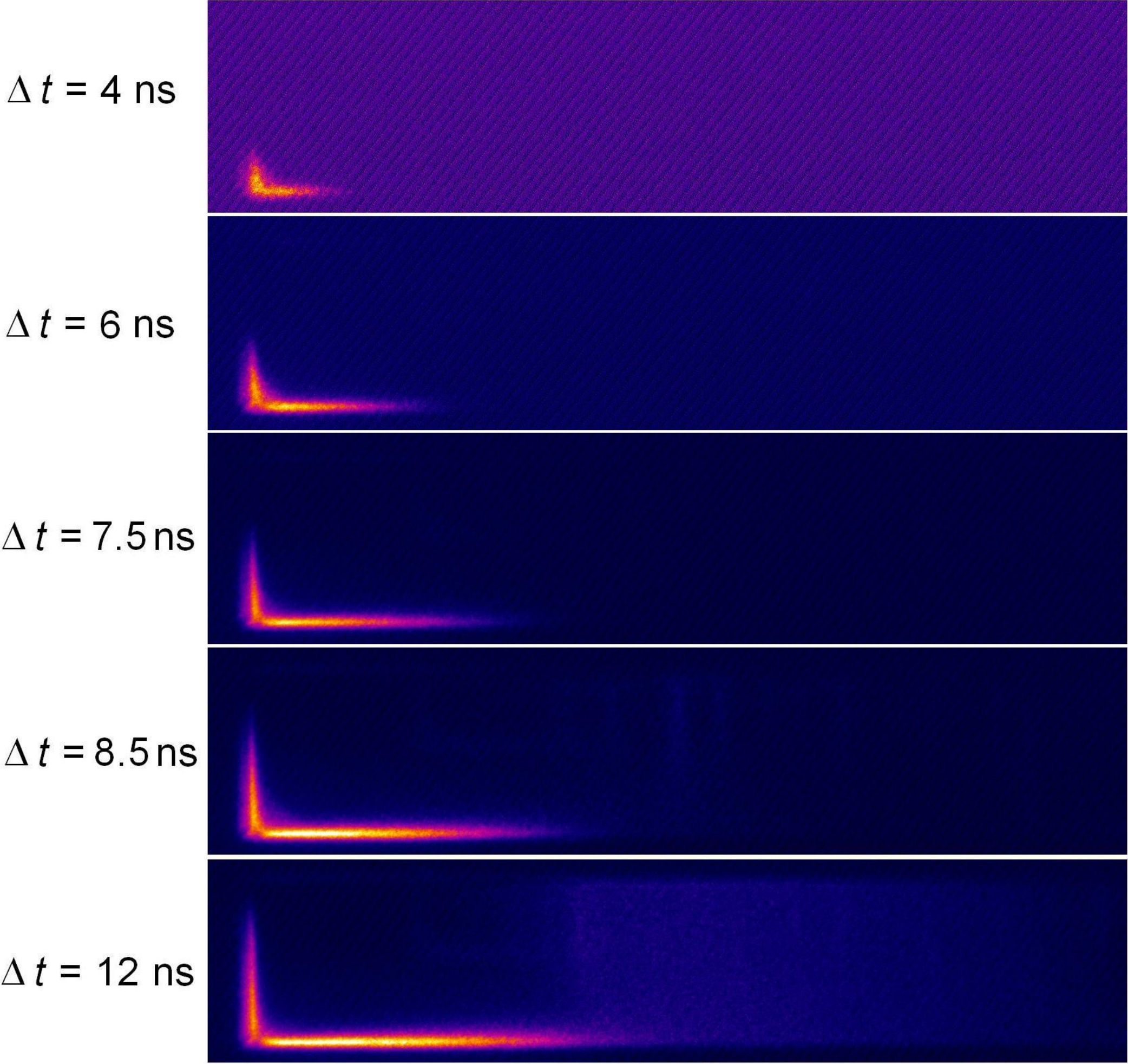}
\end{center}
\caption{Fast ICCD images of the discharge in argon at $p=15$~mbar and $\mathrm{d}U/\mathrm{d}t=2 \times 10^{11}$~V\,s$^{-1}$. Each frame covers $3\times 10$~cm.}
\label{fig:photo_15mbar}
\end{figure}

\begin{figure}[ht]
\begin{center}
\includegraphics[width=22pc]{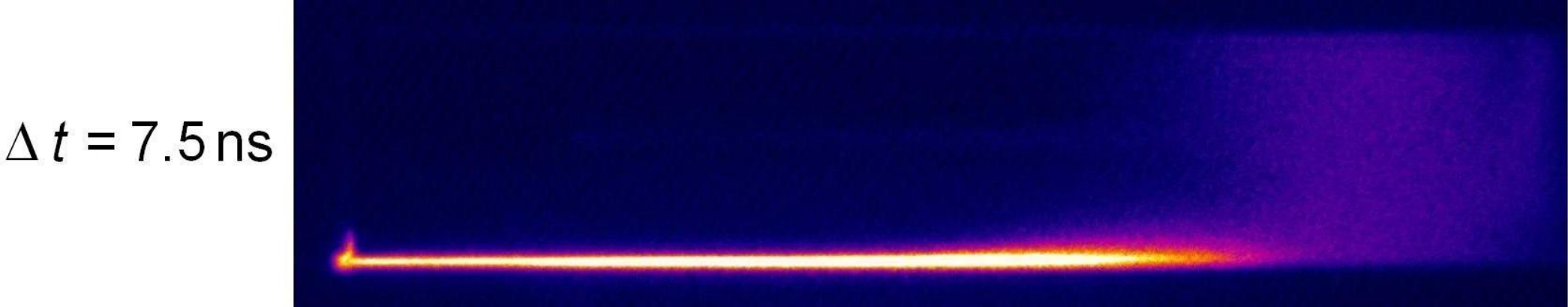}
\end{center}
\caption{Fast ICCD images of the discharge in argon at $p=90$~mbar and $\mathrm{d}U/\mathrm{d}t=2 \times 10^{11}$~V\,s$^{-1}$. Each frame covers $3\times 10$~cm.
}
\label{fig:photo_90mbar}
\end{figure}

Figure~\ref{fig:photo_7.5mbar} shows images of the ionization wave at 7.5~mbar. At this low pressure a thin plasma layer appears above the insulator and lengthens with time. A second layer appears in front of the short arm of the cathode. As pressure increases, the layer in front of the cathode shrinks (Figure~\ref{fig:photo_15mbar}) and disappears entirely at 90~mbar (Figure~\ref{fig:photo_90mbar}). The maximum length of the ionization wave above the dielectric increases with pressure.

The pressure dependence of the plasma layer lengths above the dielectric and in front of the cathode indicates that the mechanisms of wave development vary with pressure. At several tens of millibars, volume processes dominate ionization (Figure~\ref{fig:photo_90mbar}). At 7.5~mbar, typical of plasma focus operation, secondary emission from the cathode walls plays a substantial role alongside direct ionization.

In a conventional gas discharge, ion bombardment releases electrons from the cathode. Metastable atoms striking the cathode may also contribute. Ion-induced emission, however, takes microseconds and metastable-induced emission is slower still. Here the photoelectric effect is therefore the only possible mechanism for cathode electron release. In the first few nanoseconds after voltage application we observe a small number of electrons near the cathode edge in contact with the dielectric. These electrons both ionize and excite buffer gas atoms. The emitted UV photons reach the short arm of the cathode and eject new electrons into a region of strong field. These secondary electrons start fresh avalanches that sustain the ionization wave. Without them, electron loss by drift would halt ionization.

At the lowest pressures weak transverse discharges appear between the horizontal arm of the cathode and the insulator surface (Figure~\ref{fig:photo_7.5mbar}). Fewer appear above 15~mbar. The traces probably arise from individual avalanches. Optimum PF operation requires avoiding such avalanches, which favors higher pressures. Experiments, however, show that lower pressures favor plasma sheath acceleration and the pinch phase~\cite{scholz2000a}.

\subsection{Determination of the ionization wave velocity}

We used both electrical and optical measurements to determine the wave speed. The arrow in Figure~\ref{fig:el_measure} marks the optical recording time, calculated by synchronizing the signals as described in Section~\ref{sec:synchronization}. Subtracting the breakdown time from the recording time gives the elapsed propagation time. We measured the wave length in every image in Figures~\ref{fig:photo_90mbar}, \ref{fig:photo_15mbar} and~\ref{fig:photo_7.5mbar} and in many additional images. Dividing the distance traveled by the elapsed time gives an estimated speed of (2.5--4.5)$\times 10^6$~m\,s$^{-1}$. Within the limited accuracy of this estimate we detected no dependence on voltage (10--20~kV) or pressure (10--100~mbar). Later experiments in the same laboratory with a different geometry and higher pressures (100--1000~mbar) showed that surface streamer speed depends on pressure. The mean discharge speed decreases as pressure rises and voltage falls~\cite{sobota2009}.

An alternative method uses electrical measurements alone~\cite{borisov1983}. It assumes that the anode, dielectric and plasma layer above the dielectric form a capacitor whose capacitance is proportional to the plasma layer length. The permittivity is assumed independent of field strength. The capacitor current is $I=\mathrm{d}Q/\mathrm{d}t= \mathrm{d}(CU)/\mathrm{d}t=C\mathrm{d}U/\mathrm{d}t+U\mathrm{d}C/\mathrm{d}t$. Solving this differential equation gives
\begin{equation}
\label{eq:capacitance}
C(t)=C_0+\frac{1}{U(t)}\int_0^t I(t') \, \mathrm{d}t'.
\end{equation}

\begin{figure}[ht]
\begin{center}
\EnglishFigure{28pc}{\includegraphics[width=500pt]{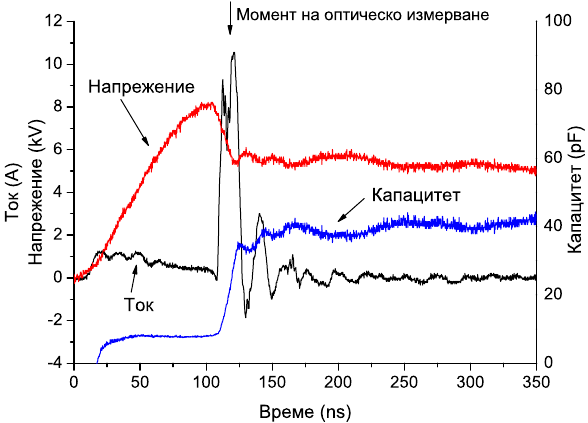}}{capacitance}
\end{center}
\caption{\label{fig:capacitance}Current, voltage and capacitance calculated from~\ref{eq:capacitance} for an initial capacitor voltage of $U=10$~kV.}
\end{figure}

Figure~\ref{fig:capacitance} shows the calculated capacitance as a function of time $C(t)$. We set the initial capacitance to zero ($C_0=0$).
Before 20~ns the expression is unreliable because the applied voltage is close to zero and $1/U(t)$ tends to infinity. Between 20 and 110~ns, before breakdown, the capacitance remains constant at its value in the absence of a discharge. From 110 to 125~ns it rises linearly, indicating constant streamer speed over the dielectric. After 125~ns the plasma layer reaches its maximum length and the capacitance becomes independent of time.

We calculated the ionization wave speed using the parallel-plate capacitor formula,
\begin{equation}
v=L'(t)=\frac{C'(t)d}{\varepsilon_0 \varepsilon D},
\end{equation}
where $L$ is the plasma layer length, $D$ the anode width, $d$ the dielectric thickness and $\varepsilon$ its relative permittivity. Table~\ref{tab:streamer_speed} lists the streamer speeds calculated at $U$ = 10~kV and pressures from 10 to 50~mbar. The uncertainty of this method has not been determined.

\begin{table}[ht]
\caption{\label{tab:streamer_speed}Streamer speeds calculated for $U$ = 10~kV.}
\begin{center}
\begin{tabular}{lll}
\hline
Pressure (mbar)&$C'$ (pF/ns)&$V$ (mm\,ns$^{-1}$)\\
\hline
10&2&10\\
20&1.7&8.5\\
50&1&5\\
\hline
\end{tabular}
\end{center}
\end{table}

The speed derived from both optical and electrical signals is lower than that derived from electrical data alone. Without an uncertainty estimate for the second method we cannot assess whether the results agree.

The ionization wave speed provides an important quantitative measure for comparing experiment with simulation in the following section.

\section{Simulating breakdown in the model device}

\subsection{Model description}
\label{sec:model-device-parameters}

We simulated breakdown in the model device using the general MC-FEM-PIC model of Chapter~\ref{chap:mc-fem-pic}.
Table~\ref{tab:pf_model_device_parameters} lists the parameters discussed below.
\begin{table}[ht]
\caption{\label{tab:pf_model_device_parameters}Breakdown simulation parameters for
the model device. Figure~\ref{fig:el_circuit} shows the device in the experimental
circuit.}
\begin{center}
\begin{tabular}{ l c}
\hline
Parameter&Value\\
\hline
Length of short cathode arm ($l$)&2.5 cm
\\
Length of long cathode arm and anode ($L$)&10 cm
\\
Dielectric thickness ($d$)&0.5 cm
\\
Buffer gas&Ar
\\
Pressure ($p$)&7.5 mbar
\\
Electrode material&Al
\\
Ion-induced cathode emission coefficient ($\gamma_\mathrm{i}$)&0.15
\\
Photon-induced cathode emission coefficient ($\gamma_\mathrm{ph}$)&0 to 0.1
\\
Insulator material&Plexiglas
\\
Relative permittivity of the insulator ($\varepsilon$)&2
\\
Voltage rise rate ($\mathrm{d}U/\mathrm{d}t$)&200 V\,ns$^{-1}$
\\
Initial charged particle count ($N_0$)&$2 \times 10^3$
\\
Time step ($\Delta t$), with mean electron collision frequency $\nu$&$0.1/\nu$
\\
Refinement threshold (maximum particles per cell)&200
\\
\hline
\end{tabular}
\end{center}
\end{table}

\subsubsection{Device geometry and dimensions}

Neglecting edge effects due to finite electrode width (Section~\ref{sec:model_device_experimental_setup})
reduces the domain for Poisson's equation from three dimensions to two. We make a
further approximation concerning finite electrode length. As Figure~\ref{fig:pf_potential_side_view}
shows, field nonuniformity at the open end is small enough to neglect. The absence
of observed discharges there also supports this approximation. We can thus restrict
the domain to that in Figure~\ref{fig:pf-coaxial-electrodes} without modeling the
complex geometry of the surrounding chamber. In the finite element formulation of
the scalar potential equation~\eqref{eq:poisson}, the open boundary condition leaves
the potential unconstrained at mesh nodes for which $x=L$.

The short cathode arm, spanning the gap from the long arm to the dielectric, is $l=2.5$~cm
long. The long arm and anode are each $L=10$~cm long. The dielectric is $d=0.5$~cm
thick.
\begin{figure}[ht]
\begin{center}
\EnglishFigure{26pc}{\includegraphics[width=500pt]{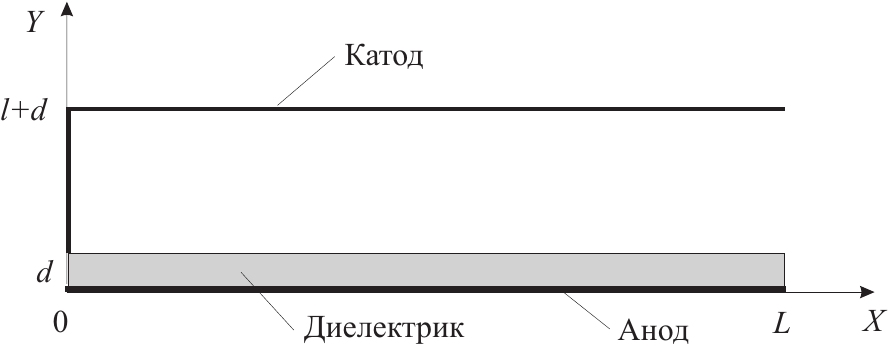}}{pf-model-device-geom}
\end{center}
\caption{Computational domain for the electric field equation.}
\label{fig:model-device-coaxial-electrodes}
\end{figure}

\subsubsection{Operating pressure}

We chose 7.5~mbar because it is typical of plasma focus operation. Computing time
also scales with buffer gas pressure (Section~\ref{sec:mc_pic_time_step}), and simulating
breakdown at 7.5~mbar already takes about four weeks.

\subsubsection{Time dependence of the applied voltage}

We measured the electrode voltage with a high-voltage probe (Section~\ref{sec:el_circuit_optical_system})
at the chosen gas pressure and capacitor charging voltage. Figure~\ref{fig:el_measure}
shows an almost linear initial rise at $2\times 10^{11}$~V\,s$^{-1}$. We used this
rate in the boundary conditions for Poisson's equation.

\subsubsection{Working gas and reactions included in the model}

\begin{figure}[ht]
\begin{center}
\EnglishFigure{\linewidth}{\includegraphics[width=500pt]{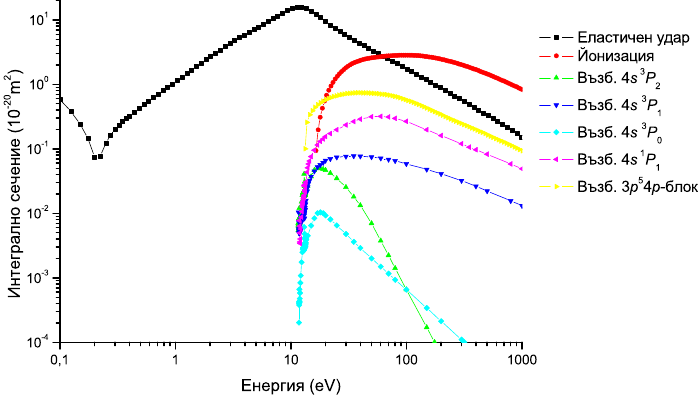}}{Ar_cross_section}
\end{center}
\caption{Momentum-transfer cross section for elastic electron scattering by argon
and cross sections for electron-impact excitation and ionization of ground-state argon.}
\label{fig:Ar_cross_section}
\end{figure}

The simulation uses argon. Table~\ref{tab:Ar_cross_sections} lists the reactions included
for collisions between charged particles and neutral argon atoms. Figure~\ref{fig:Ar_cross_section}
shows cross sections for elastic electron scattering, electronic excitation and ionization
of ground-state argon.

\begin{table}[ht]
\caption{\label{tab:Ar_cross_sections}Reactions included in the model.}
\begin{center}
\small\begin{tabular}{@{}l p{6cm} l@{}}
\hline
Reaction&Description&Reference\\
\hline
$\mathrm{e} + \mathrm{Ar} \longrightarrow \mathrm{e} + \mathrm{Ar}$&Elastic scattering of $\mathrm{e}$&\cite{Phe1999:1}\\
$\mathrm{e} + \mathrm{Ar} \longrightarrow \mathrm{e} + \mathrm{Ar}(4s$ $^1P_1)$&Excitation to $4s$ $^1P_1$&\cite{hayashi2003,Surendra1990}\\
$\mathrm{e} + \mathrm{Ar} \longrightarrow \mathrm{e} + \mathrm{Ar}(4s$ $^3P_0)$&Excitation to $4s$ $^3P_0$&\cite{hayashi2003,Surendra1990}\\
$\mathrm{e} + \mathrm{Ar} \longrightarrow \mathrm{e} + \mathrm{Ar}(4s$ $^3P_1)$&Excitation to $4s$ $^3P_1$&\cite{hayashi2003,Surendra1990}\\
$\mathrm{e} + \mathrm{Ar} \longrightarrow \mathrm{e} + \mathrm{Ar}(4s$ $^3P_2)$&Excitation to $4s$ $^3P_2$&\cite{hayashi2003,Surendra1990}\\
$\mathrm{e} + \mathrm{Ar} \longrightarrow \mathrm{e} + \mathrm{Ar}(4p)$&Excitation to the $3p^5 4p$ block&~\cite{hayashi2003,Surendra1990}\\
$\mathrm{e} + \mathrm{Ar} \longrightarrow 2\mathrm{e} + \mathrm{Ar}^+$&Impact ionization&\cite{Phe1999:1,opal1971}\\
$\mathrm{Ar}(4s$ $^3P_0) + \mathrm{Ar}(4s$ $^3P_0) \longrightarrow \mathrm{Ar}^+ + \mathrm{Ar} + \mathrm{e}$&Penning ionization&\cite{okada1992}\\
$\mathrm{Ar}(4s$ $^3P_2) + \mathrm{Ar}(4s$ $^3P_2) \longrightarrow \mathrm{Ar}^+ + \mathrm{Ar} + \mathrm{e}$&Penning ionization&\cite{blagoev1979}\\
\hline
\end{tabular}
\end{center}
\end{table}

We used Surendra's approximation~\cite{Surendra1990} (Table~\ref{tab:scattering_aproximation})
for electron scattering after inelastic collisions with argon and isotropic scattering
for elastic collisions (Table~\ref{tab:scattering_aproximation}). As discussed at
the end of Section~\ref{sec:mc_pic_scattering_model}, we used Surendra's approximation
and equation~\eqref{eq:calc_psi} for the scattering angles after single ionization
of argon. The speeds of the scattered and ejected electrons were obtained from the
empirical differential ionization cross section~\eqref{eq:opal} proposed by Opal~\cite{opal1971}.

Penning ionization is an important electron source. We count metastable Ar$(^3P_2)$
and Ar$(^3P_0)$ atoms in each cell of a fine rectangular mesh as electron impacts
on ground-state atoms produce them. The calculated excited atom densities and rate
constants in Table~\ref{tab:Ar_penning_ionization} give the number of Penning ionization
events per cell during each time step.
\begin{table}[ht]
\caption{\label{tab:Ar_penning_ionization}Rate constants for Penning ionization reactions in the model.}
\begin{center}
\begin{tabular}{ l c c}
\hline
Reaction&Rate constant&Reference\\
\hline
$\mathrm{Ar}(4s$ $^3P_0) + \mathrm{Ar}(4s$ $^3P_0) \longrightarrow \mathrm{Ar}^+ + \mathrm{Ar} + \mathrm{e}$&1.5$\times 10^{-15}$ m$^3$\,s$^{-1}$&\cite{okada1992}\\
$\mathrm{Ar}(4s$ $^3P_2) + \mathrm{Ar}(4s$ $^3P_2) \longrightarrow \mathrm{Ar}^+ + \mathrm{Ar} + \mathrm{e}$&1.5$\times 10^{-15}$ m$^3$\,s$^{-1}$&\cite{blagoev1979}\\
\hline
\end{tabular}
\end{center}
\end{table}

The Monte Carlo module introduces each electron and ion produced by Penning ionization
at random coordinates within the cell where the reaction occurred. The excited argon
atom count in that cell is reduced accordingly.

\subsubsection{Secondary electron emission}

We treat ion-induced cathode emission as in the PF-1000 model (Section~\ref{sec:pf-1000-parameters}),
again assuming a constant coefficient $\gamma_\mathrm{i}=0.1$. This process contributes
negligibly to breakdown.

We model photon-induced cathode emission as described in Section~\ref{sec:mc_pic_wall_interaction},
assuming a constant coefficient $\gamma_\mathrm{ph}=0.05$.

\subsubsection{Emission and transport of resonance radiation}

\begin{figure}[ht]
\begin{center}
\includegraphics[width=22pc]{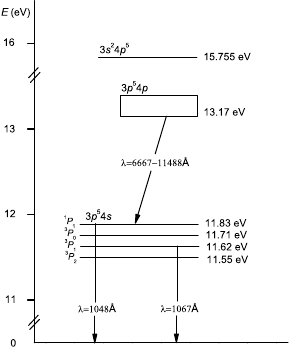}
\end{center}
\caption{Energy levels of the argon atom used in the model.}
\label{fig:Ar_levels}
\end{figure}

Emission and transport of resonance radiation follow the model in Section~\ref{sec:radiation_transport}.
Figure~\ref{fig:Ar_levels} shows the argon energy levels used.

Table~\ref{tab:Ar_life_times} gives the lifetimes of the excited argon states.
\begin{table}[ht]
\caption{\label{tab:Ar_life_times}Lifetimes of excited Ar levels.}
\begin{center}
\begin{tabular}{ l c l}
\hline
State&Lifetime&Reference\\
\hline
Ar$(4s$ $^1P_1$)&2 ns&\cite{Gruzdev1975,Lawrence1968}\\
Ar$(4s$ $^3P_1$)&8.6 ns&\cite{Lawrence1968}\\
\hline
\end{tabular}
\end{center}
\end{table}

Table~\ref{tab:Ar_exc_energy} lists the transitions producing resonance radiation
(Figure~\ref{fig:Ar_levels}) and the associated energies.
\begin{table}[ht]
\caption{\label{tab:Ar_exc_energy}Photon energies for the indicated transitions.}
\begin{center}
\begin{tabular}{ l c l}
\hline
Transition&Photon energy&Reference\\
\hline
Ar$(4s$ $^1P_1)\longrightarrow $ Ar&11.83 eV
&\cite{hayashi2003}
\\
Ar$(4s$ $^3P_1) \longrightarrow $ Ar&11.62 eV
&\cite{hayashi2003}
\\
\hline
\end{tabular}
\end{center}
\end{table}

Transitions from Ar$(4s$ $^1P_1)$ and Ar$(4s$ $^3P_1)$ to the ground state produce
photons capable of ejecting photoelectrons from the cathode.

The lifetimes of Ar$(4s$ $^1P_1)$ and Ar$(4s$ $^3P_1)$ are shorter than the breakdown
time of tens of nanoseconds. To avoid tracking excited particles, we use the simplified
model in Section~\ref{sec:radiation_transport}, which assumes instantaneous de-excitation.

\subsubsection{Cathode, anode and insulator materials}

The cathode and anode are aluminum, as reflected in the secondary emission coefficients.
The Plexiglas insulator has relative permittivity $\varepsilon_\mathrm{r}=2$. This
material constant enters Poisson's equation~\eqref{eq:poisson} as a coefficient.

\subsubsection{Initial number of charged particles}

At atmospheric pressure there are typically 10 to 100 electrons per cm$^3$~\cite{raizer1991}.
We assumed 1000 initial electrons at $p=4$~mbar in the volume shown in Figure~\ref{fig:model-device-coaxial-electrodes}.

\subsubsection{Spatial resolution}

The mesh adaptation criterion in Section~\ref{sec:adaptive_mesh} determines the spatial
resolution. Here we allow at most 200 charged particles per cell.

\subsubsection{Time step}

Following the general procedure of Section~\ref{sec:mc_pic_time_step}, we set the time step to

\begin{equation}
\Delta t = C \frac{1}{\nu},
\end{equation}
where $\nu$ is the mean frequency of electron collisions with argon atoms. Tests showed
that the simulation results were independent of $C$ for values below 0.1.

\subsection{Numerical results}
\label{sec:model-device-results}

\begin{figure}[ht]
\begin{center}
\EnglishFigure{26pc}{\includegraphics[width=348pt]{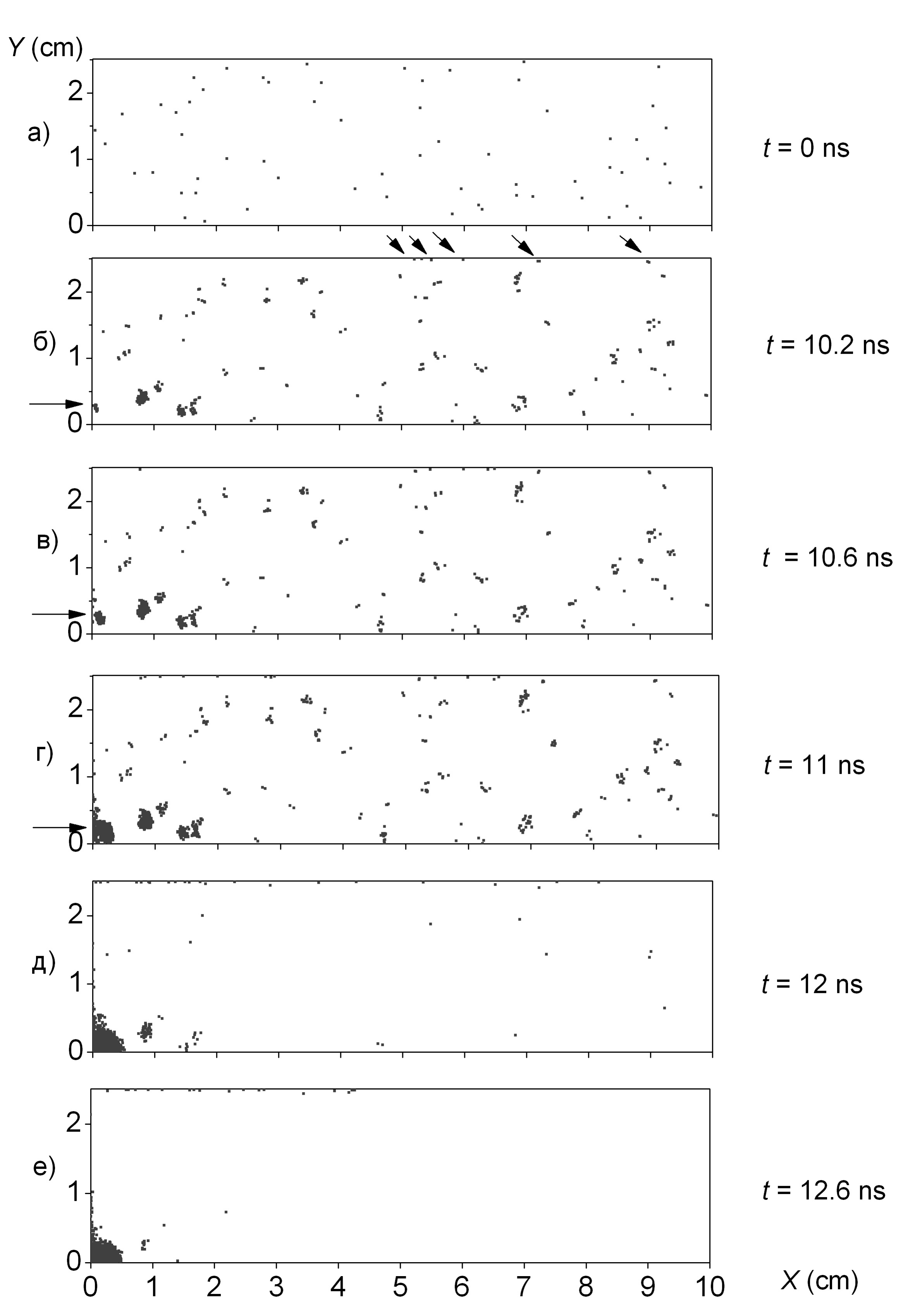}}{breakdown_reason}
\end{center}
\caption{Electron distribution in the vessel at $p=10.5$~mbar and $\gamma=5$\%.}
\label{fig:breakdown_reason}
\end{figure}

During the first few nanoseconds after field application, the few free electrons randomly
distributed throughout the vessel (Figure~\ref{fig:breakdown_reason}(a)) begin to
accelerate slowly. The field is still too weak for these initial electrons to produce
large avalanches.

\begin{figure}
  \centering
\subfloat[Total number of electrons]{
    \label{fig:electrons-number_ar}
    \EnglishFigure{0.48\textwidth}{\includegraphics[width=500pt]{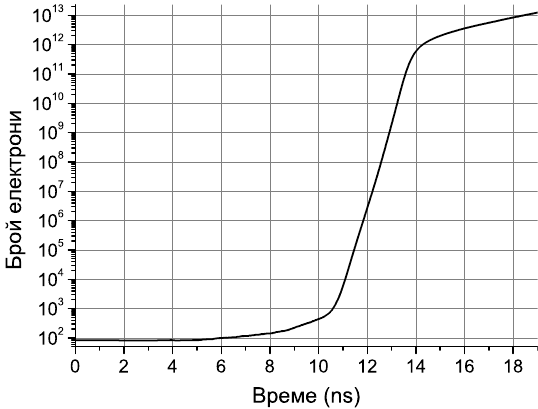}}{el_number}
  }
\subfloat[Mean electron energy]{
    \label{fig:avg-electron-energy_ar}
    \EnglishFigure{0.48\textwidth}{\includegraphics[width=500pt]{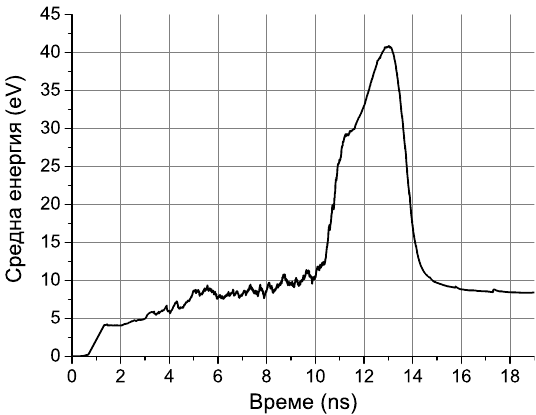}}{el_energy}
  }
\caption{Total electron number and mean electron energy versus time at $p = 10.5$~mbar.}
\end{figure}

\begin{figure}[ht]
\begin{center}
\EnglishFigure{\linewidth}{\includegraphics[width=500pt]{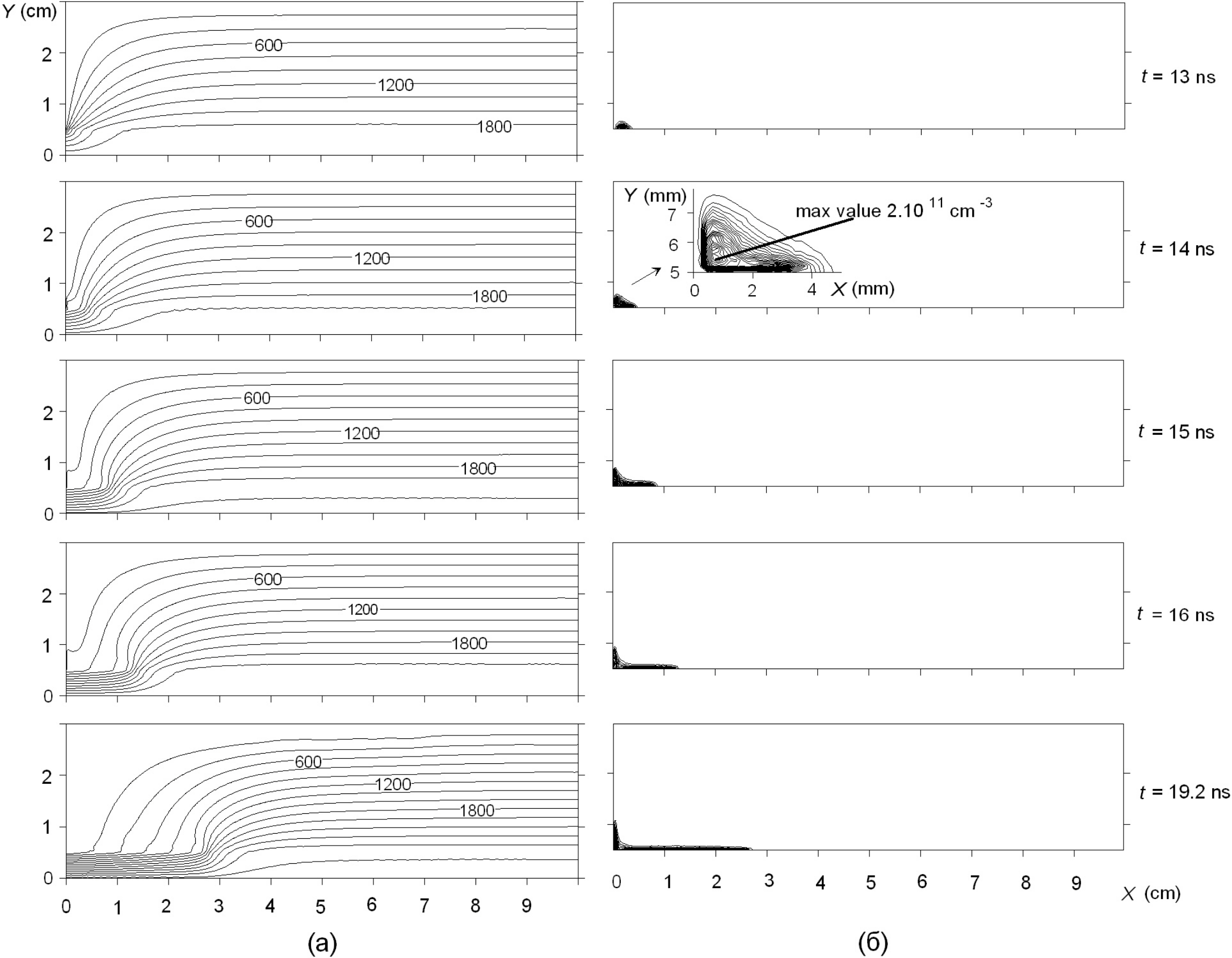}}{pot_el_density}
\end{center}
\caption{Computed (a) electric potential in volts and (b) electron density. Argon
pressure $p=7.5$~mbar, $\mathrm{d}U/\mathrm{d}t=1.5\times 10^{11}$~V\,s$^{-1}$.}
\label{fig:pot_el_density}
\end{figure}

During the first 10~ns the mean electron energy (Figure~\ref{fig:avg-electron-energy_ar})
is about 5--10~eV, below the excitation and ionization thresholds of argon. Only the
fastest electrons can excite or ionize atoms. The electrode voltage initially rises
almost linearly at about 200~V\,ns$^{-1}$, and the field strength increases correspondingly
throughout the vessel. Up to 13~ns the equipotentials resemble those at 13~ns in Figure~\ref{fig:pot_el_density}(a).
Space and surface charges are still too small to affect the field. The first row of
Figure~\ref{fig:pot_el_density}(a) shows the steepest potential gradient in the corner
between cathode and dielectric, where we expect the discharge to begin.

As the field grows during the first 10~ns (Figure~\ref{fig:avg-electron-energy_ar}),
the mean electron energy rises, producing more excited particles. In the model, photons
emitted by decaying atoms reach the walls instantly and eject the photoelectrons marked
by arrows in Figure~\ref{fig:breakdown_reason}(b). Photoelectrons released where the
cathode lies closest to the anode enter a strong field and quickly produce small avalanches
(Figure~\ref{fig:breakdown_reason}(c)). Excited atoms in these avalanches also radiate,
now closer to the high-field region. By about 11~ns many electrons occupy the region
of maximum field, indicated by the arrow in Figure~\ref{fig:breakdown_reason}(d).

Tracking individual electrons in the first few nanoseconds revealed that photoemission
supplies the initial electrons in the region of maximum field. As we shall see, these
electrons initiate the ionization avalanche along the dielectric surface.

At first there are too few electrons to define a spatial density distribution. After
11~ns the electrons in the high-field region begin to produce large avalanches. These
generate many excited argon atoms as well as ions. UV photons from the excited atoms
eject further photoelectrons from the cathode into the strong field. Numerous chains
of electron multiplication and photoemission follow. By 13~ns a large electron population
has accumulated here (Figures~\ref{fig:breakdown_reason}(e) and~\ref{fig:breakdown_reason}(f)).
These panels show a sample of 10,000 electrons from the tens of millions in the vessel.
The electron density between cathode and dielectric is so much higher than in the
small avalanches elsewhere that the latter are invisible in the plots. The total electron
count in Figure~\ref{fig:electrons-number_ar} also shows the sharp acceleration of
multiplication just before 13~ns. The mean energy rises abruptly too (Figure~\ref{fig:avg-electron-energy_ar}),
since many electrons now occupy the high-field region. By 13~ns the electron density
distribution is well defined (Figure~\ref{fig:pot_el_density}(b)).

About one nanosecond later the charged particle density reaches approximately $2 \times 10^{11}$~cm$^{-3}$.
Space charge and surface charge accumulated on the dielectric generate a field that
screens the applied field locally (second row of Figure~\ref{fig:pot_el_density}(a)).
The streamer head forms at this point. The reduced field where the space charge is
concentrated markedly changes the electron multiplication rate after 14~ns (Figure~\ref{fig:electrons-number_ar}).
The mean energy also falls substantially because many electrons in the emerging streamer
experience a weaker field. Subsequent rows of Figure~\ref{fig:pot_el_density}(a) show
the streamer developing along the dielectric surface. Its propagation mechanism is
discussed below.

Later the model shows an appreciable electron density in front of the short cathode
arm due to photoemission. Cathode photoemission again proves to be an important electron
source. Accelerated by the strong field in front of the cathode, these electrons feed
the streamer tail and maintain a conducting plasma between cathode and streamer head.

\begin{figure}[ht]
\begin{center}
\EnglishFigure{32pc}{\includegraphics[width=500pt]{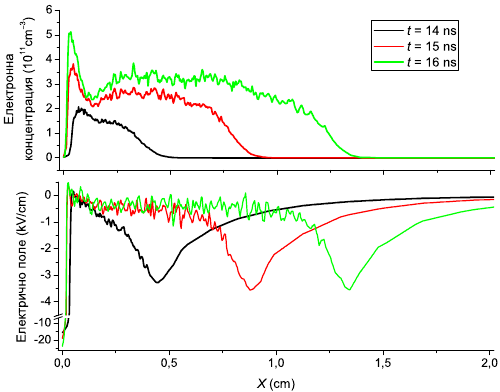}}{el_density_field}
\end{center}
\caption{Electron density and the $x$ component of the electric field 0.03~cm above the dielectric.}
\label{fig:el_density_field}
\end{figure}

Figure~\ref{fig:el_density_field} reveals how the ionization wave propagates. It plots
electron density and the $x$ component of the field along the streamer just above
the dielectric. The strong field at the leading edge of the streamer head drives the
wave along the dielectric toward the open end. In the streamer body the field remains
weak because space and surface charges screen the applied field.

The streamer reaches its maximum length at about 19.2~ns (Figure~\ref{fig:pot_el_density}(b)).
The $y$ component of the field limits its length by pressing it against the dielectric.

\subsubsection{Comparison of simulation and experiment}

\begin{figure}[ht]
\begin{center}
\includegraphics[width=\linewidth]{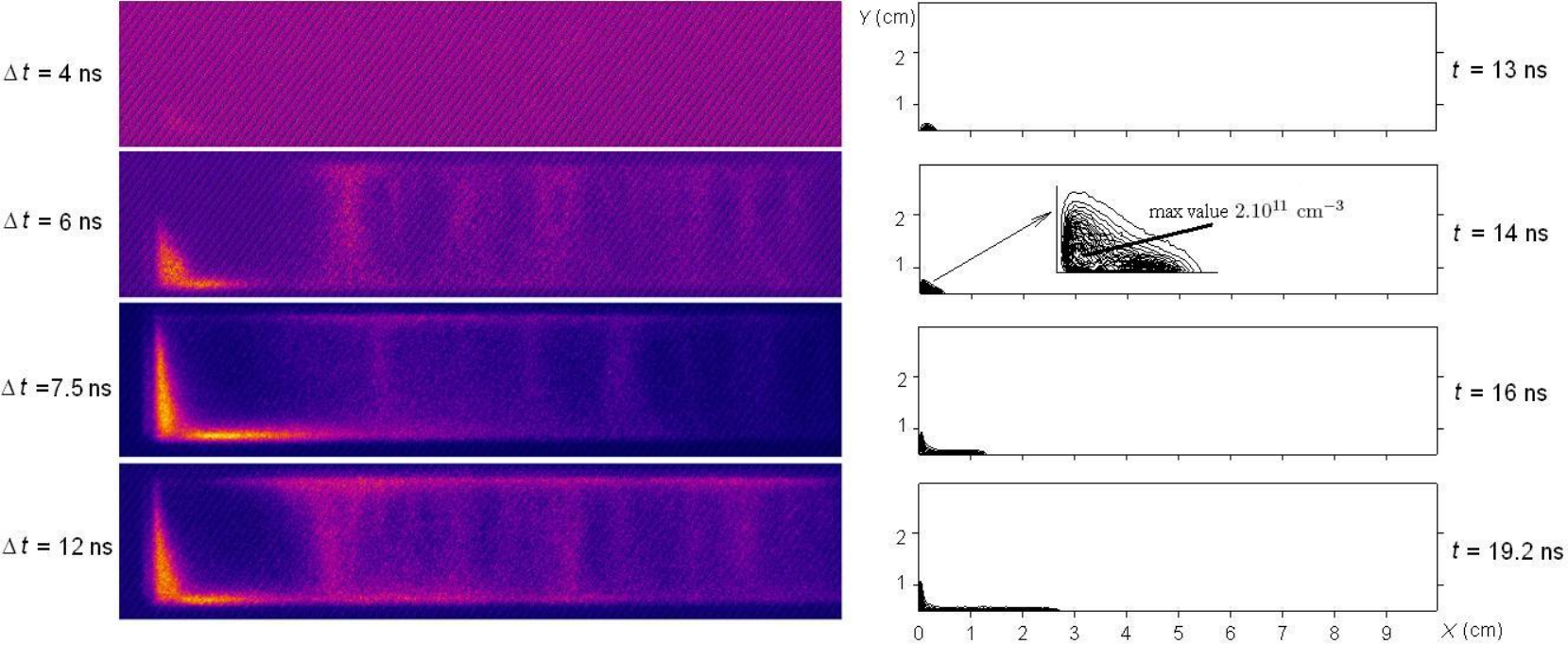}
\end{center}
\caption{Simulated electron densities compared with optical images. Image times are
relative to breakdown onset. Argon pressure $p$=7.5~mbar, d$U$/d$t$=200~V\,ns$^{-1}$.}
\label{fig:el_density_vs_photo}
\end{figure}

We can compare the discharge images in Figure~\ref{fig:photo_7.5mbar} with the simulation
by assuming that light emission in each region is proportional to local electron density.
Figure~\ref{fig:el_density_vs_photo} places the optical images on the left and simulated
electron densities at the same pressure and applied voltage on the right. The model
reproduces the onset and development of the ionization wave along the dielectric surface.

The electron densities in Figure~\ref{fig:el_density_vs_photo}(b) give a wave speed
of order $3.8 \times 10^6$~m\,s$^{-1}$. This is close to the experimental value of
(2.5--4.5)$\times 10^6$~m\,s$^{-1}$, supporting the validity of the simulation.

The plasma layer in front of the cathode is larger in the experiment than in the simulation.
We attribute this to a greater contribution of photoemission to plasma formation.

The times on the optical images in Figure~\ref{fig:el_density_vs_photo} are measured
from breakdown onset. Breakdown itself occurs about 60~ns after voltage application
in the experiment, compared with about 13~ns in the simulation. We attribute this
discrepancy to the approximate treatment of resonance radiation transport, which plays
an important role in supplying the first electrons in the region of steep potential
gradient. A more accurate treatment of radiation transport from excited atoms in the
discharge volume is an important goal for further development. The early onset of
simulated breakdown also explains why the transverse discharges observed experimentally
are absent from the simulation. The small avalanches in the discharge volume have
too little time to develop.

\subsection{Conclusion}

The simulation of breakdown in a device with plasma focus geometry reproduces the
onset and growth of the surface streamer during early breakdown. Tracking individual
electrons revealed the origin of the first electrons in the corner between the cathode
and dielectric. The density and field distributions revealed how the ionization wave
propagates along the dielectric. The optical images agree well with the simulated
electron densities, and the model reproduces the surface streamer speed. Reproducing
the observed breakdown delay and transverse discharges will require accounting for
the transport of resonance radiation from excited atoms in the discharge volume.

\chapter{Future Research on the Plasma Focus}
\section{Experimental research}

Alongside the theoretical and experimental studies presented in this thesis, we have
spent much of the past two years building a small plasma focus at the Faculty of Physics
of Sofia University. The project serves both research and teaching. This chapter presents
the device parameters and the principal electrical measurements made so far, then
outlines future experiments.

\subsection{Design and parameters of the plasma focus}

\subsubsection{Electrode system}

\begin{figure}[ht]
\begin{center}
\includegraphics[width=20pc]{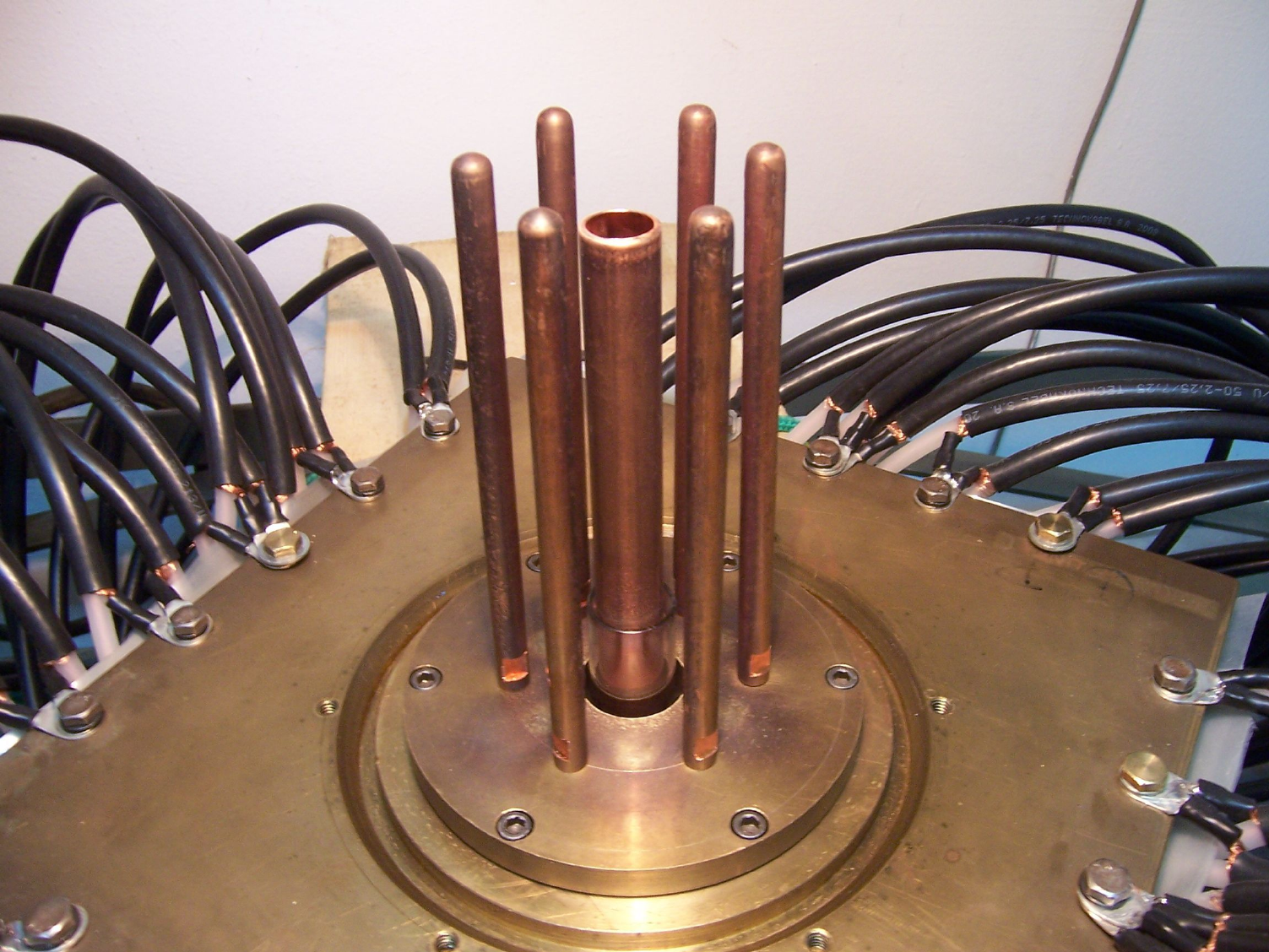}
\end{center}
\caption{Electrode system of the plasma focus.}
\label{fig:pf-electrodes}
\end{figure}

The device has Mather-type geometry and copper electrodes. The anode is 2~cm in diameter
and extends 14~cm into the evacuated chamber. The cathode consists of six copper cylinders,
each 16~cm long and 1~cm in diameter. Its inner diameter is 6~cm. The dielectric separating
anode and cathode is 2.5~cm in diameter and 3~cm long. Figure~\ref{fig:pf-electrodes}
shows the electrode arrangement.

The vacuum chamber has two optical measurement ports. The vacuum system allows evacuation
and control of the buffer gas.

\subsubsection{Electrical circuit parameters}

The capacitor bank consists of four low-inductance capacitors with a combined capacitance
of 20~$\mu$F. Each capacitor has the following specifications.

\begin{itemize}
\item Capacitance of $C=5$~$\mu$F
\item Inductance of $L=40$~nH
\item Maximum charging voltage of $U_\mathrm{max}=40$~kV
\end{itemize}

Although the capacitors can be charged to 40~kV, the preferred operating voltage is
about 15~kV. At this voltage the system stores about 2.5~kJ.

The Institute of Plasma Physics and Laser Microfusion (IPPLM) in Warsaw supplied six
of these capacitors to the Department of Optics and Spectroscopy under a cooperation
agreement with Sofia University. The limited power rating of the available high-voltage
spark gaps currently restricts us to four capacitors.

Another important component is the high-voltage switch that transfers energy from
the capacitor bank to the discharge chamber. We purchased a fast high-voltage spark
gap operating at low pressure and special transmission lines connecting it to the
electrodes. The total inductance of the capacitors, lines, spark gap and chamber is
about 100~nH.

The capacitor bank charger supplies up to 25~kV and 100~mA. We plan to build a more
powerful supply for operation at high repetition rates.

\begin{figure}[ht]
\begin{center}
\includegraphics[width=26pc]{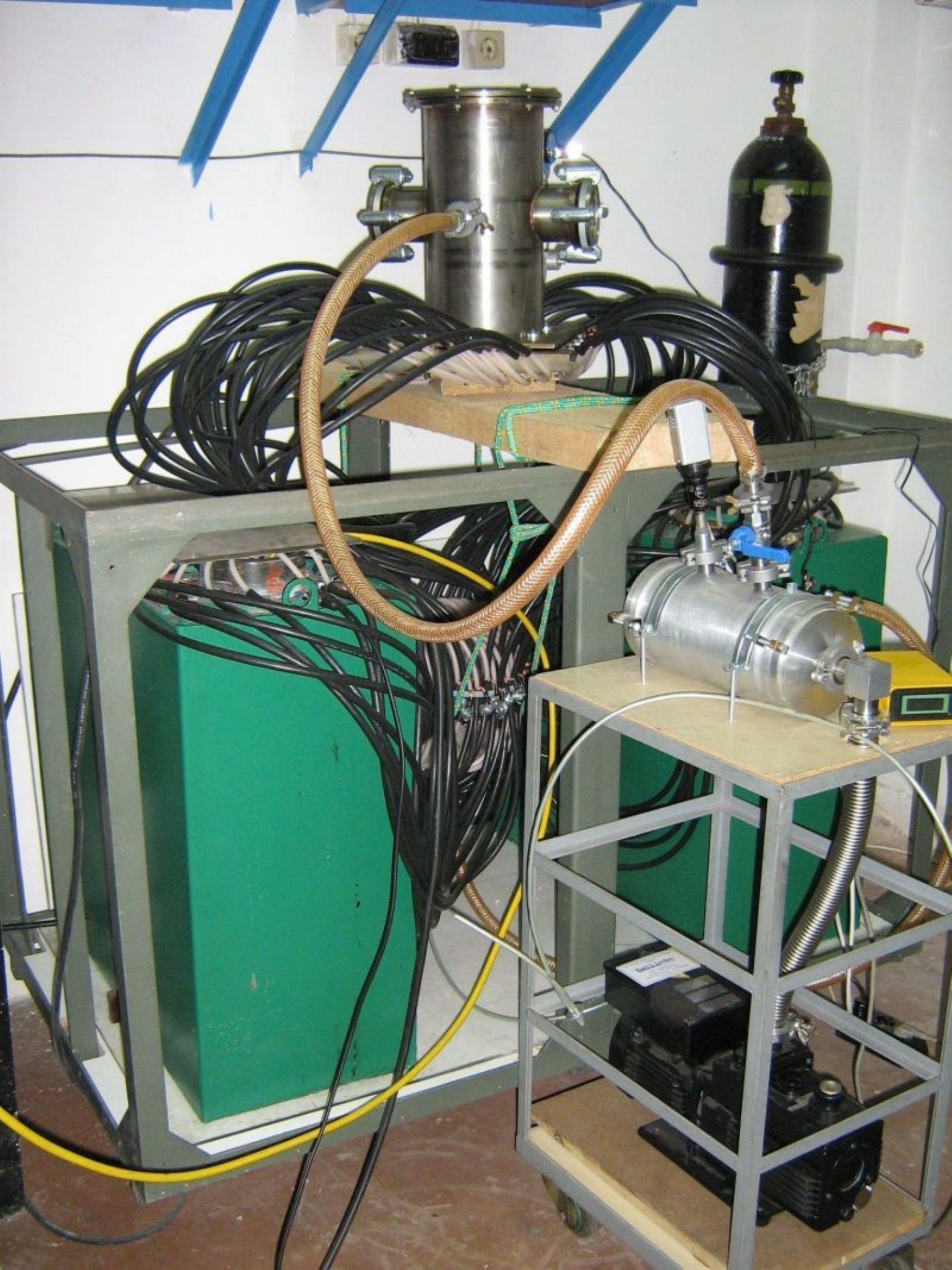}
\end{center}
\caption{Plasma focus built at the Faculty of Physics of Sofia University.}
\label{fig:pf-sofia}
\end{figure}

Figure~\ref{fig:pf-sofia} shows the complete system apart from the charger.

\subsubsection{Measurements of current and its time derivative}

\begin{figure}
  \centering
  \subfloat[]{
    \label{fig:pf-current}
    \includegraphics[width=0.47\textwidth]{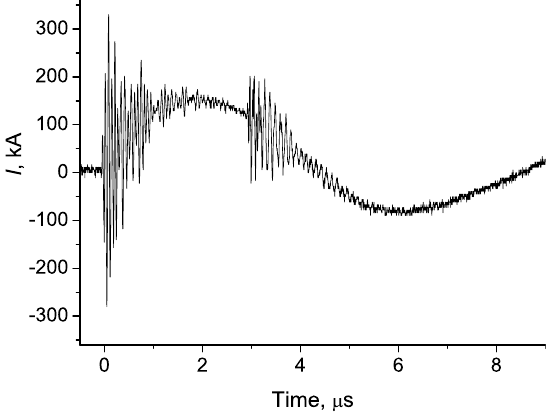}
  }
  \subfloat[]{
    \label{fig:pf-current-derevative}
    \includegraphics[width=0.47\textwidth]{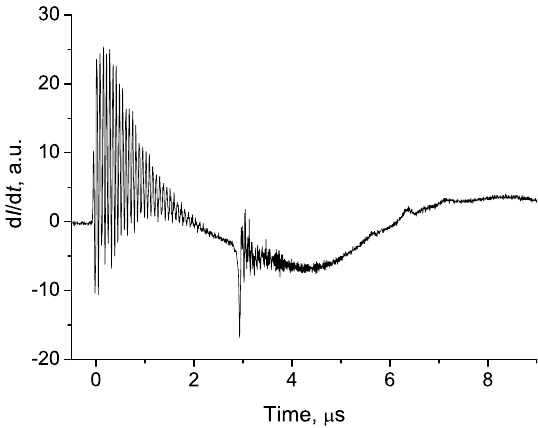}
  }
\caption{Current (a) and its time derivative (b) during a single plasma focus shot
at pressure $p = 4$~mbar and voltage $U=15$~kV.}
  \label{fig:pf-current-and-current-derevative}
\end{figure}

At this stage we monitored operation by measuring the discharge current and its time
derivative. For the current we used a 580-turn Rogowski coil with a 0.1~$\Omega$ load.
A single loop 1~cm in diameter near one of the conductors measured the derivative.
A TDS2024B digital oscilloscope recorded both signals. Because the oscilloscope lacked
noise shielding, all current and voltage traces showed strong interference, particularly
at discharge onset. After the first 30 shots, distinctive features appeared in the
current and derivative traces about 3~$\mu$s after the start of the discharge (Figure~\ref{fig:pf-current-and-current-derevative}).
A pronounced dip in the current derivative indicates compression and the formation
of hot spots of high-temperature plasma (a pinch).

\subsection{Objectives of future plasma focus experiments}

We plan spectroscopic studies of the discharge in the visible and ultraviolet regions
and in the soft and hard X-ray ranges. Such studies are crucial for high-temperature
plasmas because they underpin plasma diagnostics.

We will apply the diagnostic methods developed on the small Sofia device to determine
the principal parameters of the high-temperature plasma in PF-1000 at IPPLM, with
which Sofia University has a cooperation agreement.

Alongside studies of discharge physics, we plan chemical and biological experiments
over the next three years with colleagues from the Faculties of Chemistry and Biology
at Sofia University. These experiments will use soft X-rays emitted by the high-temperature
plasma.

\section{Theoretical research}

All simulations in this thesis used the Monte Carlo code described in Chapter~\ref{chap:mc-fem-pic}.
Changing the geometry or buffer gas requires editing the source code. Only specialists
can make such changes, and maintaining multiple versions is difficult. Yet plasma
focus efficiency depends strongly on geometry, gas species, applied field, dielectric
material and other parameters. We therefore need a flexible code that reads device
parameters at run time from external configuration files. Once compiled, the program
will allow users without programming experience to construct different models.

This section briefly describes the main modules of the new MC-FEM-PIC version, now
undergoing testing, and outlines the planned breakdown simulations.

\subsubsection{Monte Carlo code}

Dr.~Jan van Dijk and Dr.~Wouter Brok of the EPG group at Eindhoven University of Technology
developed the Monte Carlo module used in the new MC-FEM-PIC version. It is part of
Plasimo, a larger environment developed by the same group that integrates several
plasma simulation codes.

I thank the group's lead programmer, Dr.~Jan van Dijk, for making the code available
and for helping me develop the new version of MC-FEM-PIC.

The principal advantage of the new Monte Carlo code is its configurability. Files
specify model parameters such as particle species and the reactions in which they
participate. A well-defined programming interface simplified integration with the
existing FEM and PIC modules.

Collaboration with Dr.~Jan van Dijk and development of a parallel version led to substantial
changes in the original Monte Carlo code used by Dr.~Wouter Brok in his dissertation~\cite{Brok2005}.

\subsubsection{Particle-in-cell method (PIC)}

The PIC implementation uses the model and algorithms described in Section~\ref{sec:pic},
with a new FEM module replacing the original Poisson solver.

\subsubsection{Finite element method (FEM)}

Many available FEM programs require paid licenses. Integrating such programs with
external software like the Monte Carlo code is also difficult. We therefore developed
a new FEM solver for Poisson's equation with an interface designed for easy integration
with MC and PIC. The discretization follows a NAG technical report~\cite{NAG_NP3615}
and is implemented entirely in C++. The LinSys~\cite{linsys} and TBCI~\cite{TBCI}
libraries solve the resulting equations numerically.

\subsubsection{User interfaces}

The new version of MC-FEM-PIC uses Plasimo's console, graphical and web interfaces
for configuring and running plasma simulations. We developed the web interface with
Dr.~Jan van Dijk and Anna Malinova of the Technical University in Plovdiv. A fully
functional version is available at \url{http://optics.phys.uni-sofia.bg:8082/webplasimo/}.
The interfaces and simulations run on several versions of Windows and Linux. The console
interface reads simulation parameters from configuration files. The graphical and
web interfaces allow users to edit parameters and visualize the results directly.

\subsubsection{Future modeling tasks}

Once we have tested the new modules, we will run simulations to confirm the numerical results reported here.

A principal task for further development is to implement radiation transport so that
the simulations can reproduce the model-device experiments in detail.

Once the model and code are complete, we plan a series of simulations to optimize specific plasma focus devices.

\chapter*{Principal Contributions of the Thesis}
\addcontentsline{toc}{chapter}{Principal Contributions of the Thesis}
\begin{itemize}
\item A model and numerical code were developed to simulate breakdown in plasma focus
devices. They can be used to design and optimize these devices for maximum radiation
yield.
\item For the first time, the development of an ionization wave along the dielectric
surface of an actual device, PF-1000, was simulated at its optimum operating pressure
and voltage, with deuterium as the working gas.
\item The study identified the mechanism of ionization wave propagation and established
the role of the photoelectric effect in sustaining ionization. The photoelectric effect
was shown to play an important part in the onset of the discharge and the formation
of the ionization wave.
\item The electron energy distribution functions obtained from the simulations show
that only a kinetic approach can correctly describe the initial stage of breakdown.
\item A device was designed specifically for experimental studies of the breakdown
phase and used to validate the results of the computer simulations.
\end{itemize}

\begingroup
\renewcommand{\bibname}{Publications by the Author Used in This Thesis}

\endgroup

\appendix
\chapter{The Finite Element Method}
\label{apdx:fem}

The finite element method (FEM) is widely used to solve partial differential equations
(PDEs). Here we use it to solve Poisson's equation, an elliptic equation of the form
\begin{equation}
\nabla \cdot (c \nabla u) + a u = f.
\end{equation}
The equation is defined on a domain $\Omega$ with boundary $\delta \Omega$. The coefficients
$c, a, f$ and unknown solution $u$ are real-valued (in general complex-valued) functions
on $\Omega$. The coefficient $c$ is a real function on $\Omega$ and may more generally
be a $2 \times 2$ matrix-valued function. Boundary conditions specify a combination
of the solution $u$ and its normal derivative.
\begin{itemize}
\item \textit{Dirichlet conditions} prescribe $h u = r$ on $\delta \Omega$.
\item \textit{Generalized Neumann conditions} prescribe $hat{n} \cdot (c \nabla u) + q u = g$ on $\delta \Omega$.
\item \textit{Mixed conditions} apply only to systems and combine Dirichlet and generalized Neumann conditions.
\end{itemize}
Here $\hat{n}$ is the unit normal pointing out of $\Omega$. The functions $g,q,h,$
and $r$ are defined on the boundary $\delta \Omega$.

This terminology differs from traditional PDE theory, where Neumann conditions usually
refer to the case $q=0$ and our generalized Neumann conditions are called mixed. In
the calculus of variations, Dirichlet conditions are also called essential boundary
conditions because they restrict the trial function space. Neumann conditions are
called natural boundary conditions because they arise as necessary conditions for
solving the PDE.

The approximate solution of an elliptic equation involves four steps.
\begin{enumerate}
\item Describe the domain geometry and specify the PDE coefficients and boundary conditions.
\item Construct a triangular mesh over $\Omega$. Three matrices of prescribed format
describe the nodes, boundary segments and node connectivity defining the triangles.
\item Discretize the PDE and boundary conditions to obtain a linear system $K u = F$.
The unknown vector $u$ contains the approximate nodal solution values. The matrix
$K$ is assembled from the coefficients $c, a, h$ and $q$. The right-hand side $F$
contains the average of $f$ around each node and the contribution from $g$. As shown
below, the nodal average of $f$ can be replaced by the average of $f$ over each element.
\item Solve the linear system $K u = F$.
\end{enumerate}

The finite element method \textit{projects the weak form of the differential equation
onto a finite-dimensional function space}. The rest of this appendix explains this
statement.

\textit{Weak form of the differential equation.} Without loss of generality, assume
generalized Neumann conditions on the entire boundary. Dirichlet conditions can be
approximated when $h$ is unity (in general, the identity matrix). Setting $g = q r$
and taking $q \rightarrow \infty$ gives the Dirichlet conditions because division
by very large $q$ eliminates the normal derivative term. The more complicated mixed
conditions are unnecessary here and will not be considered.

Suppose $u$ solves the differential equation. Multiply the equation by an arbitrary
test function $v$ and integrate over $\Omega$ to obtain
\begin{equation}
\int_\Omega \left[-(\nabla \cdot c \nabla u) v + a u v \right] \, \mathrm{d}x = \int_\Omega f v \,\mathrm{d}x.
\end{equation}

Integration by parts gives
\begin{equation}
\int_\Omega \left[(c \nabla u) \cdot \nabla v + a u v\right] \,\mathrm{d}x 
- \int_{\delta \Omega} \hat{n} \cdot (c \nabla u) v \,\mathrm{d}s = 
\int_\Omega f v \,\mathrm{d}x.
\end{equation}

Substituting the boundary conditions into the boundary integral gives
\begin{equation}
\int_\Omega \left[(c \nabla u) \cdot \nabla v + a u v \right] \,\mathrm{d}x 
- \int_{\delta \Omega} (- q u + g) v \,\mathrm{d}s = 
\int_\Omega f v \,\mathrm{d}x.
\end{equation}

We replace the original problem of solving the PDE for $u$ with that of finding a function $u$ such that
\begin{equation}
\int_\Omega \left[(c \nabla u) \cdot \nabla v + a u v - f v\right] \,\mathrm{d}x 
- \int_{\delta \Omega} (- q u + g) v \,\mathrm{d}s = 0, \forall v.
\end{equation}

This is the variational or weak form of the differential equation. Every classical
solution also solves the variational problem. The converse holds under certain restrictions
on the domain and coefficients. A solution of the variational problem is called a
weak solution of the differential equation.

The solution $u$ and test function $v$ belong to a function space $V$, generally of
infinite dimension. We next choose an $N_\mathrm{p}$-dimensional subspace $V_{N_\mathrm{p}} \subset V$.
\textit{Projection of the weak form onto a finite-dimensional function space} means
restricting $u$ and $v$ to $V_{N_\mathrm{p}}$ within $V$. The finite-dimensional solution
is then the element of $V_{N_\mathrm{p}}$ closest to the weak solution, with distance
in $V_N$ measured by the energy form defined below. Convergence is guaranteed if $V_{N_\mathrm{p}}$
approaches $V_N$ as $N_\mathrm{p} \rightarrow \infty$. By linearity of the differential
operator, it suffices to impose the variational equation on $N_\mathrm{p}$ test functions
$\Phi \in V_{N_\mathrm{p}}$ forming a basis,
\begin{equation}
\int_\Omega \left[(c \nabla u) \cdot \nabla \phi_i + a u \phi_i - f \phi_i \right]
\,\mathrm{d}x
- \int_{\delta \Omega} (- q u + g) \phi_i \,\mathrm{d}s = 0, \quad i=1, \ldots, N_\mathrm{p}.
\end{equation}

Expanding $u$ in the same basis of $V_{N_\mathrm{p}}$,
\begin{equation}
u(x) = \sum_{j=1}^{N_\mathrm{p}} U_j \phi_j(x),
\end{equation}
we obtain the linear system
\begin{equation}
\sum_{j=1}^{N_\mathrm{p}} (\int_\Omega \left[(c \nabla \phi_j) \cdot \nabla \phi_i 
+ a \phi_j \phi_i \right] \, \mathrm{d}x + \int_{\delta \Omega} q \phi_j 
\phi_i \,\mathrm{d}s) U_j = 
\int_\Omega f \phi_i \,\mathrm{d}x + \int_{\delta \Omega} g \phi_i \,\mathrm{d}s,
\end{equation}
where $i=1, \ldots, N_\mathrm{p}$.

Introducing the notation
\begin{equation}
K_{i,j} = \int_\Omega (c \nabla \phi_i) \cdot \nabla \phi_i \,\mathrm{d}x
\end{equation}

\begin{equation}
M_{i,j} = \int_\Omega a \phi_j \phi_i \,\mathrm{d}x
\end{equation}

\begin{equation}
Q_{i,j} = \int_{\delta \Omega} q \phi_j \phi_i \,\mathrm{d}s
\end{equation}

\begin{equation}
F_i = \int_\Omega f \phi_i \,\mathrm{d}x
\end{equation}

\begin{equation}
G_i = \int_{\delta \Omega} g \phi_i \,\mathrm{d}s,
\end{equation}
we can write the system as $(K + M + Q)U = F + G$.

Here $K, M,$ and $Q$ are $N_\mathrm{p} \times N_\mathrm{p}$ matrices, and $F$ and
$G$ are vectors of length $N_\mathrm{p}$.

For scalar equations, $K, M,$ and $Q$ are symmetric. If $c(x) \geq \delta > 0, a(x) \geq 0$
and $q(x) \geq 0$ on some part of $\delta \Omega$, then
\begin{equation}
U^T(K + M + Q) U = \int_\Omega c |\nabla u|^2 + a u^2 \,\mathrm{d}x +
\int_{\delta \Omega} q u^2 \, \mathrm{d}s > 0, U \neq 0.
\end{equation}

$U T (K + M + Q) U$ is the \textit{energy norm}. Many test function spaces are possible. The usual choice is the space of continuous functions that are linear on each triangle. Piecewise linearity ensures the existence of the integrals defining the stiffness matrix $K$. Projection onto $V_{N_\mathrm{p}}$ amounts to linear interpolation, so the nodal values determine the solution inside each triangle.

A convenient basis for $V_{N_\mathrm{p}}$ consists of the hat functions $\Phi_i$.
Each is linear on every triangle and vanishes at all nodes $x_j$ except node $x_i$.
Imposing $\Phi_j(x_i) = 1$ gives the useful property
\begin{equation}
u(x_i) = \sum_{j=1}^{N_\mathrm{p}} U_j \Phi_j(x_i) = U_i.
\end{equation}

Thus solving the linear system gives the nodal values of the approximate solution.
The basis functions $\Phi_i$ vanish on all triangles that do not contain node $x_i$.
Consequently, the integrals in $K_{i,j}, M_{i,j}, Q_{i,j}, F_i$ and $G_i$ need only
be evaluated over triangles containing node $x_i$. Furthermore, $K_{i,j}, M_{i,j}$
vanish for indices $i,j$ such that $x_i$ and $x_j$ do not belong to a common triangle.
Hence $K_{i,j}, M_{i,j}$ are sparse matrices with very few nonzero entries. The sparsity
pattern depends on the ordering of the nodes.

We evaluate the integrals in the FEM matrices by adding the contribution of each triangle
to the corresponding coefficient. This process is called \textit{assembly}.

Assembly routines traverse all triangles. For each triangle they compute a local matrix
and add its entries at the appropriate positions in the sparse matrix or vector. The
local $3 \times 3$ matrices contain integrals over the current triangle alone. We
may treat coefficients as constant on each triangle and evaluate them only at its
centroid. We use the midpoint rule for integration. This approximation is optimal
in the sense that it has the same order of accuracy as piecewise linear interpolation.

\begin{figure}[ht]
\begin{center}
\includegraphics[width=14pc]{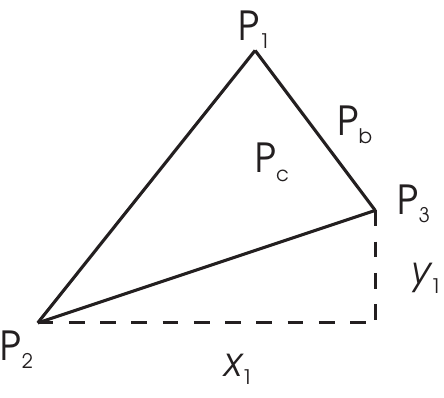}
\end{center}
\caption{Local triangle $P_1 P_2 P_3$.}
\label{fig:fem_triangle}
\end{figure}

Consider the triangle with vertices $P_1, P_2,$ and $P_3$ in Figure~\ref{fig:fem_triangle}.

The simplest local matrix to compute is $m$,
\begin{equation}
m_{i,j} = \int_{\Delta P_1 P_2 P_3} a(P_\mathrm{c}) \Phi_i(x) \Phi_j(x) \,\mathrm{d}x =
a(P_\mathrm{c}) \frac{\mathrm{area}(\Delta P_1 P_2 P_3)}{12}(1 + \delta_{i,j}),
\end{equation}
where $P_\mathrm{c}$ is the centroid of triangle $\Delta P_1 P_2 P_3$, given by
\begin{equation}
P_\mathrm{c} = \frac{P_1 + P_2 + P_3} {3}.
\end{equation}

The contribution to the right-hand side $F$ is simply
\begin{equation}
\label{eq:fem_rhs_discr}
f_i = f(P_\mathrm{c})\frac{\mathrm{area}(\Delta P_1 P_2 P_3)} {3}.
\end{equation}

For the local stiffness matrices we need the gradients of the basis functions that
do not vanish on $\Delta P_1 P_2 P_3$. Since they are linear on $\Delta P_1 P_2 P_3$,
their gradients are constant. Denote the basis functions by $\Phi_1, \Phi_2$ and $\Phi_3$
such that $\Phi(P_1) = 1$. If $P_1 - P_2 = [x_1, y_1]^T$, then
\begin{equation}
	\nabla \Phi_1 = \frac{1}{2 \mathrm{area}(\Delta P_1 P_2 P_3)}
	\left[ 
	  \begin{array}{c}
		y_1 \\
		-x_1
	  \end{array}
	\right],
\end{equation}
and integration, treating $c$ as a constant or, more generally, a constant matrix over the triangle, gives
\begin{equation}
	k_{i,j} = \frac{1}{4 \mathrm{area}(\Delta P_1 P_2 P_3)}
	[y_j, -x_j] c(P_\mathrm{c})
	\left[ 
	  \begin{array}{c}
		y_1 \\
		-x_1
	  \end{array}
	\right].
\end{equation}

If two vertices lie on the boundary $\delta \Omega$, they contribute to the line integrals
associated with the boundary conditions. For boundary points $P_1$ and $P_2$ we have
\begin{equation}
Q_{i,j} = q(P_b) \frac{||P_1 - P_2||}{6}(1 + \delta_{i,j}), \quad i,j=1,2
\end{equation}
and
\begin{equation}
\label{eq:fem_bc_discr}
G_i = g(P_b) \frac{||P_1 - P_2||}{2}, \quad i,j=1,2,
\end{equation}
where $P_b$ is the midpoint of $P_1 P_2$.

For each triangle the local vertices $P_m$ correspond to mesh node indices $i_m$.
We add the contributions of individual triangles to the matrices according to
\begin{equation}
K_{i_m,i_n} t \leftarrow K_{i_m,i_n}+k_{m,n}, \quad m,n = 1,2,3.
\end{equation}

Dirichlet conditions require a different treatment. Eliminating them from the system
produces a symmetric reduced system.

\chapter{Sparse Matrices}
\label{apdx:sparse_matrix}

A matrix is sparse if only a small fraction of its entries are nonzero. Its fill ratio
is the number of nonzero entries divided by the total number of entries. Specialized
storage and processing algorithms exploit sparsity to save memory and reduce the number
of operations.

We use compressed sparse column (CSC) format, also known as compressed column storage
(CCS) or the Harwell--Boeing sparse matrix format~\cite{duff1989}. Packages such as
NAG, MATLAB and TBCI also use this format extensively. Since this work requires only
two operations, matrix construction and element access, I developed the C implementation
presented below. This code inspired Jan van Dijk, one of the authors of TBCI, to rewrite
the \verb=TBCI::CSCMatrix= class in C++ using STL algorithms~\cite{Meyers2001}.

{\linespread{1.05}\small\begin{verbatim}
#include <stdio.h>
#include <stdlib.h>
typedef struct {
  int row_ind;
  int col_ind;
  double val;
} sparseElement ;
int compare( const void *arg1, const void *arg2 )
{
  int col1 = (( sparseElement* ) arg1)->col_ind;
  int col2 = (( sparseElement* ) arg2)->col_ind;
  int row1 = (( sparseElement* ) arg1)->row_ind;
  int row2 = (( sparseElement* ) arg2)->row_ind;
  if (col1 < col2) return -1;
  else if ((col1 == col2) && (row1 <row2)) return -1;
  else if ((col1 == col2) && (row1 == row2)) return 0;
  return 1;
}
void sparse(sparseElement *sp, int nnz, int *ir, int *jc, double *pr,
            int n, int m){
  int i,j;
  qsort( (void *) sp, (size_t)nnz, sizeof( sparseElement), compare );
  for (i=0;i<nnz;i++) {
    ir[i] = sp[i].row_ind-1;
    pr[i] = sp[i].val;
  }
  j = 0;
  for (i=0;i<nnz;i++) {
  while (j < sp[i].col_ind ){
    jc[j++] = i;
    if (j>m) printf("error in sparse j=%d "
                    "could not be greater than m=%d",j,m);
  }
  }
  while (j<=m) jc[j++] = i;
}
\end{verbatim}
}
Matrix construction uses the standard \verb=qsort= function from \verb=stdlib.h=.
The average time complexity\footnote{Time complexity gives the number of algorithm
steps as a function of input size.} is $O(n \log(n))$ and the average space complexity\footnote{Space
complexity gives the memory required during execution as a function of input size.}
is $O(\log(n))$.

Three one-dimensional arrays represent a sparse matrix, \verb=int *ir=, \verb=int *jc=
and \verb=double *pr=. To construct the matrix, the function \verb=sparse= takes a
one-dimensional array of \verb=sparseElement= entries specifying the positions and
values of the nonzero elements.

Consider, for example, the following sparse matrix with three nonzero entries.
\begin{equation*}
\left( 
  \begin{array}{cccc}
    0 & 3 & 0 & 0 \\
    1 & 0 & 0 & 0 \\
    0 & 2 & 0 & 0 \\
  \end{array}
   \right)
\end{equation*}
The following C++ code constructs this matrix.
{\linespread{1.05}\small\begin{verbatim}
int nnz = 3; // number of nonzero entries
int n = 3;   // number of rows
int m = 4;   // number of columns
sparseElement *sp = new sparseElement[nnz];
// Set the first nonzero entry
sp[0].row_ind = 1; 
sp[0].col_ind = 2; 
sp[0].val = 3; 
// Set the second nonzero entry
sp[1].row_ind = 2; 
sp[1].col_ind = 1; 
sp[1].val = 1; 
// Set the third nonzero entry
sp[2].row_ind = 3; 
sp[2].col_ind = 2; 
sp[2].val = 2; 

int *ir = new int[nnz];
int *jc = new int[m+1];
double *pr = new double[nnz];
// Construct the sparse matrix
sparse(sp, nnz, ir, jc, pr, n, m);
\end{verbatim}
}

The resulting CSC representation is
{\linespread{1.05}\small\begin{verbatim}
  pr = {1,3,2}
  ir = {1,0,2}
  jc = {0,1,3,3,3}
\end{verbatim}
}

The value \verb=jc[c]= is the offset of the first entry in column \verb=c= in the \verb=pr= and \verb=ir= arrays.

CSC is particularly well suited to unstructured sparse matrices. It requires storage
for \verb=m + 2 * nnz + 1= entries.

\chapter{Calling MATLAB from C Programs}
\label{apdx:matlab_engine}

The MATLAB Engine library lets external programs use MATLAB as a computational engine.
Engine programs written in C or Fortran communicate with a separate MATLAB process
through pipes on UNIX systems or the Microsoft Component Object Model (COM) interface
on Windows. The library provides functions to start and stop MATLAB, exchange data
and submit commands for execution. The following C routines control the MATLAB engine.

\begin{center}
\small\begin{tabular}{ l l}
\verb=engOpen= & Start the MATLAB engine \\
\verb=engClose= & Stop the MATLAB engine \\
\verb=engGetVariable= & Retrieve an array from MATLAB \\
\verb=engPutVariable= & Send an array to MATLAB \\
\verb=engEvalString= & Execute a MATLAB command \\
\verb=engOutputBuffer= & Create a buffer for MATLAB text output \\
\verb=engOpenSingleUse= & Start a private MATLAB session \\
\verb=engGetVisible= & Query the visibility of the MATLAB session \\
\verb=engSetVisible= & Show or hide the MATLAB session \\
\end{tabular}
\end{center}

Engine programs also use the \verb=mx= interface, which provides C data structures
such as \verb=mxArray= and \verb=mxReal= to represent MATLAB data in C programs. It
also provides many functions for manipulating these structures. The principal functions
used here are listed below.

\begin{center}
\small\begin{tabular}{ l l}
\verb=mxCreateDoubleMatrix= & Create a two-dimensional double \verb=mxArray= \\
\verb=mxCreateString= & Create a two-dimensional character \verb=mxArray= \\
\verb=mxDestroyArray= & Free memory allocated by \verb=mxCreate= \\
\verb=mxGetN= & Return the column count of an \verb=mxArray= \\
\verb=mxGetM= & Return the row count of an \verb=mxArray= \\
\verb=mxGetPr= & Access the real elements of an \verb=mxArray= \\
\end{tabular}
\end{center}

\section{Example C program calling MATLAB}

To illustrate how a C program can use MATLAB as a computational engine, we construct
a matrix in C and use MATLAB to find its eigenvalues.
{\linespread{1.05}\small\begin{verbatim}
#include "engine.h"
#include <stdio.h>
int main(int argc, const char* argv[])
{
  Engine *ep;
  char buffer[512];
  // Start the MATLAB engine
  if (!(ep = engOpen("\0"))) 
  {
    fprintf(stderr, "\nCan't start MATLAB engine\n");
    return 0;
  }
  // Create a buffer for MATLAB text output
  engOutputBuffer(ep, buffer, 512);
  // Create an empty two-dimensional mxArray
  mxArray *mx_A = mxCreateDoubleMatrix(3, 3, mxREAL);
  // Get a pointer to the real data in the mxArray
  double *A = mxGetPr(mx_A);
  // Number of columns in the mxArray
  int N = mxGetN(mx_A);
  int i=0; // Initialize the first column of A
  A[0+i]=3; A[1+i]=3; A[2+i]=4;
  i += N; // Initialize the second column of A
  A[0+i]=4; A[1+i]=4; A[2+i]=2;
  i += N; // Initialize the third column of A
  A[0+i]=5; A[1+i]=3; A[2+i]=2;
  // Send the array to MATLAB
  engPutVariable(ep, "A", mx_A);
  // Ask MATLAB to calculate the eigenvalues of A
  engEvalString(ep, "eig_vals = eig(A);");printf("%s", buffer);
  // Retrieve the array containing the eigenvalues of A
  // from the MATLAB engine
  mxArray *mx_eig_vals = engGetVariable(ep,"eig_vals");
  // Get a pointer to the real data in the eigenvalue array
  double *eig_vals = mxGetPr(mx_eig_vals);
  int M = mxGetM(mx_eig_vals);   // Number of rows in eig_vals
  // Print the eigenvalues of A
  for (i=0; i<M; i++) printf("%f \n",eig_vals[i]);
  // Free dynamically allocated memory
  mxDestroyArray(mx_eig_vals);
  mxDestroyArray(mx_A);
  // Stop the MATLAB engine
  engClose(ep);
  return 1;
}
\end{verbatim}
}
Before compiling and running the example, set the following environment variables.
{\linespread{1.05}\small\begin{verbatim}
export MATLAB_ROOT=/usr/local/matlab/
export ARCH=glnxa64/
export LD_LIBRARY_PATH=/usr/lib:$MATLAB_ROOT/bin/$ARCH
\end{verbatim}
}
Here \verb=MATLAB_ROOT= specifies the MATLAB installation directory.

The following Makefile can be used to compile the program.
{\linespread{1.05}\small\begin{verbatim}
CC=gcc
RPATH=-Wl,--rpath-link,${MATLAB_ROOT}/bin/${ARCH}
MFLAGS=-I${MATLAB_ROOT}/extern/include
MLIBS=-L${MATLAB_ROOT}/bin/${ARCH} -leng -lmx
CFLAGS=${MFLAGS} -ansi -D_GNU_SOURCE -fexceptions
CLIBS=${RPATH} ${MLIBS} -lm -lstdc++
PROGS   = eval_eig 
OBJDIR = build
OBJPROG = $(addprefix $(OBJDIR)/, $(PROGS))
OBJECTS = eval_eig.o 
all: ${OBJDIR} ${OBJPROG}
$(OBJDIR) :
	+@[ -d $@ ] || mkdir -p $@
$(OBJPROG): $(addprefix $(OBJDIR)/, $(OBJECTS))
	$(CC) $(CLIBS) -o $@ $^ 
clean:
	rm -f $(OBJDIR)/*.o
${OBJDIR}/eval_eig.o: eval_eig.c
	${CC} ${CFLAGS} -c eval_eig.c -o $@
\end{verbatim}
}

\chapter{Transformations of Random Variables}
\label{apdx:rand_sampling}

This appendix describes transformations that use random numbers $\gamma$ to generate
values of an arbitrary random variable $\xi$ with distribution function $F_\xi=P(\xi<x)$.
This procedure is also called \textit{simulation}, \textit{realization} or \textit{sampling}
of $\xi$.

\section{Inverse transform method}

Let $\gamma$ be uniformly distributed on $(0,1)$, so that $F_\gamma(x)=P(\gamma<x)=x$.
Suppose also that $F_\xi(x)$ is invertible, with inverse $G(y)=F^{-1}(y)$. The random
variable
\begin{equation}
\xi=G(\gamma)
\end{equation}
has distribution function $F_\xi(x)$.

Indeed, $P(\xi<x)=P(G(\gamma)<x)=P(\gamma<F_\xi(x))=F_\xi(x)$.

For example, consider $\xi$ with distribution function $F_{\xi}(x)=1-\mathrm{e}^{- x/\lambda}$.
Its inverse is $G(y)=-\lambda \mathrm{ln} (1-y)$. Hence $\xi=-\lambda \mathrm{ln} (1-\gamma)$.

\section{Rejection method}

Consider a random variable $\xi$ on a finite interval $a<x<b$ with bounded probability
density $F'_\xi(x)=p_\xi (x) \leqslant c$. Let $\gamma_1$ and $\gamma_2$ be independent
random numbers uniformly distributed on $(0,1)$. Setting $\xi'=a+\gamma_1 (b-a)$ and
$\eta'=c \gamma_2$ gives uniform random variables $\xi'$ and $\eta'$ on $(a,b)$ and
$(0,c)$, respectively. The random variable $\xi$ defined by the acceptance condition
\begin{equation}
\xi=\xi', \quad \text{if} \quad \eta'<p_\xi(\xi'),
\end{equation}
has probability density $p_\xi(x)$.

To prove this, note that the point $(\xi',\eta')$ is uniformly distributed in the
rectangle $a<x<b, 0<y<c$. Consider the conditional probability
\begin{equation}
P(\xi<z)=P(\xi'<z|\eta'<p_\xi(\xi'))=\frac{P(\xi'<z,\eta'<p_\xi(\xi'))}
{P(\eta'<p_\xi(\xi'))}.
\end{equation}

The denominator is the probability that $(\xi',\eta')$ lies below the curve $y=p_\xi(x)$.
Since the density of $(\xi',\eta')$ is constant and equal to $[c(b-a)]^{-1}$, we have
\begin{equation}
P(\eta'<p_\xi(\xi'))=\int_a^b \, \mathrm{d}x \int_0^{p_\xi(x)} 
[c(b-a)]^{-1} \, \mathrm{d} y = [c(b-a)]^{-1}.
\end{equation}

The numerator is the probability that $(\xi',\eta')$ lies below $y=p_\xi(x)$ and that
$\xi'<z$ holds simultaneously,
\begin{equation}
P(\xi'<z, \eta'<p_\xi(\xi'))=\int_a^z \, \mathrm{d}x \int_0^{p_\xi(x)} 
[c(b-a)]^{-1} \, \mathrm{d} y = [c(b-a)]^{-1} \int_a^z p_\xi(x)\, \mathrm{d}x.
\end{equation} 

We thus obtain
\begin{equation}
P(\xi<z)= \int_a^z p_\xi(x)\, \mathrm{d}x,
\end{equation} 
which proves the assertion.

The efficiency of the method is the probability that $(\xi',\eta')$ falls below $y=p_\xi(x)$,
equal to $P(\eta'<p_\xi(\xi)) = [c(b-a)]^{-1}$. Efficiency is therefore highest for
the smallest possible value of $c$, namely $c=\sup_{a<x<b} p_\xi(x)$.

\end{document}